\documentclass[10pt,letterpaper]{article}
\usepackage[margin=1in]{geometry}
\usepackage{amsmath,amsthm}
\usepackage{enumitem}
\usepackage{needspace}
\usepackage[title]{appendix}
\usepackage{fontspec}
\usepackage{unicode-math}
\usepackage{microtype}
\usepackage{natbib}
\setcitestyle{authoryear,round,semicolon,aysep={,},yysep={,}}
\usepackage{booktabs,array,tabularx,ragged2e}
\usepackage{tikz}
\usetikzlibrary{arrows.meta}
\usepackage[font=small,labelfont=bf,labelsep=period]{caption}
\definecolor{TPink}{HTML}{16384F}
\definecolor{TPteal}{HTML}{09685E}
\definecolor{TPlight}{HTML}{E3EAF0}
\definecolor{TPrust}{HTML}{A23F22}
\definecolor{TPgrey}{HTML}{516370}
\newcolumntype{L}[1]{>{\RaggedRight\arraybackslash}p{#1}}
\newcolumntype{C}[1]{>{\centering\arraybackslash}p{#1}}
\newcolumntype{Y}{>{\RaggedRight\arraybackslash}X}
\newcolumntype{Z}{>{\centering\arraybackslash}X}
\usepackage[colorlinks=true,linkcolor=blue!60!black,citecolor=blue!60!black,urlcolor=blue!60!black]{hyperref}

\hypersetup{pdftitle={Optimal Multi-Item Auctions with I.I.D. Values: The Three-Point Barrier},pdfauthor={Boyu Liu, Zhengyang Liu, Zihe Wang}}

\title{Optimal Multi-Item Auctions with I.I.D.\ Values:\\The Three-Point Barrier}
\author{Boyu Liu\thanks{Renmin University of China. Email: \texttt{liuboyu03@ruc.edu.cn}}
\and Zhengyang Liu\thanks{Beijing Institute of Technology. Email: \texttt{zhengyang@bit.edu.cn}}
\and Zihe Wang\thanks{Renmin University of China. Email: \texttt{wang.zihe@ruc.edu.cn}}}
\date{}

\numberwithin{equation}{section}
\newtheoremstyle{paper}{7pt}{7pt}{\normalfont}{}{\bfseries}{.}{.5em}%
  {\thmname{#1}\thmnumber{ #2}\thmnote{ (#3)}}
\theoremstyle{paper}
\newtheorem{theorem}{Theorem}[section]
\newtheorem{corollary}[theorem]{Corollary}
\newtheorem{lemma}[theorem]{Lemma}
\newtheorem{proposition}[theorem]{Proposition}

\begin{document}
\maketitle
\thispagestyle{empty}

\begin{abstract}
\normalsize
We study revenue-maximizing multi-item auctions for additive buyers whose values are drawn independently from a common finite distribution. The seller optimizes over randomized mechanisms satisfying dominant-strategy incentive compatibility and ex-post individual rationality. For two-point distributions and any numbers of buyers and items, an explicit deterministic auction is optimal and its revenue is computable in polynomial time. We show that for every fixed support size \(K \geq 3\), computing the optimal expected revenue is \(\#\mathrm{P}\)-hard. Evaluating an allocation probability and evaluating an expected payment at a reported profile are each \(\#\mathrm{P}\)-hard for any chosen optimal mechanism. In all three tasks, an additive error tolerance is given as part of the input. All three results hold even when the prior has \(K\) positive support points in \((0, 1]\) and all values and probabilities have finite binary expansions.

Our reductions add a rare, very high value to a two-point prior, creating information rent whenever an item is allocated to lower reports. This rent offsets nearly all base revenue, reducing optimal auction design to supply competition across simple buyer menus. Although a symmetric prior cannot plant a graph into distinct item distributions, varying the high-value probability shifts returns on items with slack supply. After rescaling, optimal revenue closely tracks a piecewise-linear function whose slope changes let two queries isolate a perfect-matching count. For mechanism evaluation, the queried reports encode the graph, while optimal mechanisms may break symmetry. Nearly binding supply constraints let polynomially many queries estimate averages over buyer permutations, and comparing two report families recovers the count.

\end{abstract}

\setlength{\parskip}{2.1pt plus .25pt minus .2pt}
\section{Introduction}\label{sec:intro}

Designing an auction that maximizes expected revenue across multiple items is a central problem in mechanism design. For a single item, \citet{Mye81} characterizes optimal screening through virtual values. When buyers draw values independently from a common continuous regular distribution, the optimum simplifies to a second-price auction with one reserve. With multiple items, bundling and randomized lotteries link incentives across items even for a single additive buyer. Once item distributions may differ across items, finding and efficiently implementing an optimal auction becomes intractable even for two-point item values \citep{DDT14}.

Those two-point hardness results for a single additive buyer rely on item heterogeneity. Assigning distinct distributions to different items lets the prior itself encode a combinatorial instance. In economic theory, symmetry across items and buyers isolates multidimensional screening friction from market heterogeneity. Because removing distributional asymmetry can overturn intractability, we study how far tractability extends when every buyer-item value is drawn from one common prior.

Specifically, a seller offers one copy of each of \(m\) items to \(n\) additive buyers. All \(nm\) item values are independent and identically distributed, or i.i.d., draws from a finite distribution \(F\) with \(K\) support points. The seller maximizes expected revenue over randomized mechanisms satisfying dominant-strategy incentive compatibility, or DSIC, and ex-post individual rationality, or IR. Truthful reporting must maximize each buyer's expected utility and yield nonnegative expected utility at every opponent report profile.

For two-point priors, \citet{LLW26} construct an explicit deterministic auction that is optimal among randomized mechanisms for any \(n\) and \(m\). Its expected revenue can also be computed in polynomial time. When \(K\) grows with the input, by contrast, computing optimal revenue and constructing an optimal mechanism are both \(\#\mathrm{P}\)-hard, even for one buyer or two items. Because those reductions let the support size grow with the input instance, they leave open every fixed support size \(K \geq 3\) when both \(n\) and \(m\) can grow. Are two-point priors exceptional, or does every fixed support size admit a polynomial-time solution?

\subsection{Main Results}\label{sec:main-results}

Two-point priors are exceptional: three support points already suffice for hardness. For every fixed integer \(K \geq 3\), computing the optimal expected revenue is \(\#\mathrm{P}\)-hard. Because a symmetric market can admit multiple optimal mechanisms, an evaluation algorithm may choose any exact optimal mechanism for each market. It must then answer all queries to that market consistently with its chosen mechanism. Even with this freedom, evaluating one allocation probability at a given report profile and evaluating one buyer's expected payment are each \(\#\mathrm{P}\)-hard. Consequently, no polynomial-time algorithm can output an optimal mechanism in a form that supports polynomial-time evaluation of allocations or expected payments, unless \(\mathrm{FP} = \#\mathrm{P}\).

In all three tasks, the input specifies \(n\) and \(m\) in unary, while the support points, probabilities, and rational additive error tolerance \(e > 0\) are given in binary. Running time is measured in \(n\), \(m\), and these bit lengths. Under the paired-bit encoding of Appendix~\ref{app:conventions}, exact revenue computation and exact evaluation of any rational-valued optimum fixed per market are also \(\#\mathrm{P}\)-hard, and binary search shows the same for deciding whether optimal expected revenue meets a given threshold.

All three hardness results hold even when \(F\) is supported on \(K\) positive values in \((0, 1]\) and every value and probability has a finite binary expansion. To build these instances, we rescale a three-point core prior into \((0, 1]\), add \(K - 3\) positive values with tiny probability mass, and round onto a power-of-two grid.

Table~\ref{tab:complexity} summarizes the complexity classification for additive buyers with i.i.d. item values under DSIC and ex-post IR. When \(K\) is fixed and either \(n\) or \(m\) is held constant, buyer or item symmetries compress the auction linear program to polynomial size \citep{DW12}. Together with the two-point theorem of \citet{LLW26}, Theorem~\ref{thm:main} establishes a complexity dichotomy between \(K \leq 2\) and \(K \geq 3\) when both \(n\) and \(m\) can grow.

\begin{table}[htbp]
\hyphenpenalty=10000
\centering
\caption{Complexity of exact revenue computation and evaluation of an optimal mechanism for additive buyers with i.i.d. item values under DSIC and ex-post IR.}\label{tab:complexity}
\small
\setlength{\tabcolsep}{6pt}
\renewcommand{\arraystretch}{1.19}
\begin{tabularx}{\linewidth}{@{}L{.224\linewidth}YY@{}}
\toprule
\textbf{Market dimensions} & \textbf{\(K \leq 2\)} & \textbf{Fixed \(K \geq 3\)} \\
\midrule
Fixed \(n\), arbitrary \(m\) & Polynomial time \citep{DW12,LLW26} & Polynomial time \citep{DW12} \\
Fixed \(m\), arbitrary \(n\) & Polynomial time \citep{DW12,LLW26} & Polynomial time \citep{DW12} \\
Arbitrary \(n\) and \(m\) & Explicit deterministic optimum and polynomial-time revenue \citep{LLW26} & \textbf{\(\#\mathrm{P}\)-hard} for optimal revenue, allocation evaluation, and payment evaluation, Theorem~\ref{thm:main} and Corollary~\ref{cor:consequences} \\
\bottomrule
\end{tabularx}
\end{table}

Optimal revenue computation and mechanism evaluation require separate hardness arguments. Computing expected revenue directly from individual payments sums over exponentially many report profiles, so an efficient payment evaluator does not by itself yield an efficient revenue algorithm. Conversely, knowing the optimal expected revenue does not determine individual allocations or payments. A symmetric market can admit multiple optimal mechanisms that break buyer and item symmetries in different ways.

\subsection{Technical Overview}\label{sec:overview}

Under a fixed-support i.i.d. prior, every buyer-item value comes from the same \(K\)-point distribution, so the prior cannot distinguish individual items or buyers. Because \(K\) is fixed, the prior also cannot grow with the problem to store an input instance across extra support points. Moreover, for \(K = 2\) optimal revenue is computable in polynomial time for any \(n\) and \(m\) \citep{LLW26}. Proving hardness at \(K = 3\) therefore requires using the third support value while overcoming opposite obstacles in our two tasks. In optimal revenue computation, no report profile is queried, and the algorithm returns one number averaged symmetrically over all profiles. In our revenue reduction, the input graph enters through the market dimensions and one probability parameter of the common prior. In mechanism evaluation, we encode the graph directly into the queried report profiles, but the oracle may select a non-anonymous optimal mechanism that treats different buyers differently. We must therefore constrain every optimal mechanism tightly enough that polynomial-time queries still recover the target count.

Despite these opposite obstacles, we run both reductions on one shared family of markets. Both start from counting perfect matchings in a bipartite graph, equivalently computing a zero-one permanent, which is \(\#\mathrm{P}\)-complete \citep{Val79}. In Section~\ref{sec:complement-pm}, an elementary graph transformation reduces this problem to counting perfect matchings in the complement \(\overline{D}\), whose edges are the non-edges of \(D\), for an even-order simple graph \(D\) of maximum degree at most three. We denote this count by \(\mathrm{PM}(\overline{D})\) and recover \(\mathrm{PM}(\overline{D})\) in both reductions.

Before introducing notation, we outline how our shared market family works. Under DSIC, fixing the reports of a buyer's \(n - 1\) opponents leaves her facing a single menu of allocation probabilities and payments for her own report. Across all \(n\) buyers, total allocation probability on each item cannot exceed \(1\). Without further structure, an optimal mechanism could offer irregular lotteries that vary across items and opponent profiles. To gain control, our core prior uses two ordinary values, called low and high, together with a much larger third value drawn with tiny probability. Whenever a menu offers high allocation probabilities to low-value and high-value reports, a buyer who draws the rare third value can misreport those lower values and keep a large information rent. Balancing the probability of this third value against its size makes offering allocation probability to lower values nearly break-even. On low-value and high-value reports, every optimal mechanism must then stay close to a simple, explicit family of menus.

Across \(n\) buyers, different buyers report high values on different subsets of items, so some items run tight on supply while other items still have leftover supply. Within our menu family, DSIC links how much a buyer can receive across all \(m\) items to the most supply-constrained items in her menu. Starting from equal capacities at maximum all-high utility, raising allocation probabilities on less constrained items increases profit only when a single item stays at the minimum level. Whenever two or more items stay tied at that minimum, raising the rest lowers profit. Comparing multi-buyer competition for supply against an idealized rule that treats all \(m\) items equally yields our \hyperref[thm:stability]{\emph{pointwise stability theorem}} and splits into our two reductions. In the revenue reduction, we allow a single item to be tightest at key profiles. Small raises on the other \(m - 1\) items then create extra expected revenue that depends on the graph structure of buyers' reports, so two revenue queries recover \(\mathrm{PM}(\overline{D})\). In the mechanism reduction, we add a duplicate copy of every item so at least two items always tie as tightest. Together with a local menu comparison, that tie keeps outcomes averaged over buyer permutations close to the equal-item rule and lets polynomial-time profile queries recover \(\mathrm{PM}(\overline{D})\) from any optimal mechanism.

\smallskip
\noindent \textbf{Pricing item capacities with a rare high value.} Fix one buyer and her opponents' reports so she faces a single conditional menu. Our three-point core prior places positive probability on a low value \(1\), a high value \(1 + \Delta\) with \(\Delta > 0\), and a much larger third value \(H\) drawn with small probability. We call a buyer's report a \emph{base report} when every item value in it is either \(1\) or \(1 + \Delta\). For each item \(j \in \{1, \dots, m\}\), we define the \emph{capacity} \(y_j\) of item \(j\) in this menu as the largest allocation probability offered for item \(j\) across all base reports. Under DSIC, offering a high capacity \(y_j\) on base reports forces the seller to leave a large information rent when the buyer draws \(H\) on item \(j\). Specifically, when the buyer draws \(H\) on item \(j\) and \(1\) or \(1 + \Delta\) on every other item, she can misreport a base report attaining \(y_j\) and pay a base price bounded independently of \(H\). Truthful reporting must give her at least that misreporting utility, which grows as \(H y_j\) minus a bounded base payment. What the seller can collect from her is therefore at most \(H(1 - y_j)\) plus a bounded term.

Offering one unit of capacity \(y_j\) on base reports thus costs roughly \(H\) times the probability of \(H\) in expected revenue on draws of \(H\). Following \citet{LLW26}, we set the probability of \(H\) proportional to \(1/H\) so this expected rent cost nearly offsets the base revenue a unit of capacity can earn. Because so little net return remains per unit of capacity, departing from a structured family of base menus loses more on base reports than redistributing capacity across buyers can recover. On base reports, every optimal mechanism therefore stays close to a feasible collection of menus from this family.

\smallskip
\noindent \textbf{Critical-layer menus and unequal item capacities.} We call a buyer who values every item at \(1 + \Delta\) an \emph{all-high buyer}. Each menu in our target family is specified by its item capacities \(y_1, \dots, y_m\) together with the utility of an all-high buyer. In a multi-buyer market, buyers compete for one unit of supply on each item, so deducting other buyers' demands leaves tight supply on heavily contested items and slack on less contested items. Both reductions rely on how a menu in this family behaves when we start from equal capacities and keep all-high utility at its feasible maximum. If two or more items stay at that initial capacity, raising the remaining items lowers net menu profit relative to the initial menu. If only one unique item stays at the initial capacity, raising the other \(m - 1\) items together by the same amount earns a small positive gain.

Base-report screening produces this property through the trade-off between selling and withholding low-valued items. Allocating a buyer her high-valued items is always worthwhile. For her low-valued items, including them in a discounted bundle collects extra sales revenue, whereas withholding them prevents buyers with more high values from claiming that discount. We set the probability of the low value \(1\) very small, so types with more low values become rapidly rarer. Selling low items at the layer of \(\ell\) low values earns revenue only from that rare layer, while the induced information-rent cost propagates across the much larger cumulative probability of all layers with fewer than \(\ell\) low values. As \(\ell\) grows, that rent cost overtakes the sales gain. Choosing \(\Delta\) to match this probability ratio at an integer cutoff \(r\) with \(1 < r < m\) makes selling low items profitable below \(r\) and unprofitable above \(r\). Buyers with fewer than \(r\) low values form the \emph{bundle class} and receive full capacity \(y_j\) on all \(m\) items. Buyers with more than \(r\) low values receive \(y_j\) on their high items and zero on their low items. At \(r\) low values, called the \emph{critical layer}, selling a low item still leaves a tiny positive margin over its rent cost, so the seller allocates as much on those \(r\) low items as DSIC allows.

Because the rent cost from \(H\) offsets nearly all base revenue, raising capacities pays off only when critical-layer allocations stay close to capacity. If DSIC forces too much rationing at the critical layer, the raise loses money. To see how tied minimum capacities govern this rationing, consider \(r = 2\) and write the truthful utility of an all-high buyer in the menu as \(\Delta\eta\), where \(\eta \geq 0\) measures utility in units of \(\Delta\). For any two distinct items \(j\) and \(k\), let \(x_j\) denote the allocation probability of item \(j\) when the buyer reports low on \(j\) and \(k\) alone. In our menu family, a buyer with low values on \(j\) and \(k\) alone earns zero utility. She values the full-capacity bundle at \(\Delta(y_j + y_k)\) less than an all-high buyer. Meanwhile, a buyer with a low value on item \(k\) alone belongs to the bundle class and earns \(\Delta(\eta - y_k)\). Misreporting item \(j\) low as well gives her utility \(\Delta x_j\). Ruling out both deviations requires
\[
  \eta \leq y_j + y_k, \qquad x_j \leq \eta - y_k
\]
for every pair of distinct items \(j\) and \(k\). Thus \(\eta\) cannot exceed the sum of the two smallest capacities in the menu, and our menus set \(x_j = \eta - y_k\) at the critical layer.

For example, consider a menu on \(m = 6\) items with cutoff \(r = 2\), and set \(\eta\) to the largest value allowed by the first inequality. Compare starting from equal capacities of \(0.30\) with raising either four or five items to \(0.40\):

\par\nobreak\smallskip\nobreak
\noindent\begin{minipage}{\linewidth}
\centering
\captionsetup{type=table,position=above,skip=4pt}
\caption{Critical-layer allocations and net menu profit for six items with cutoff \(r=2\).}\label{tab:six-capacities}
\small
\setlength{\tabcolsep}{4pt}
\renewcommand{\arraystretch}{1.19}
\begin{tabularx}{\linewidth}{@{}L{.262\linewidth}C{.16\linewidth}ZL{.205\linewidth}@{}}
\toprule
\textbf{Six item capacities} & \textbf{Largest feasible \(\eta\)} & \textbf{Allocation \(x_j\) when two \(0.40\) items are low} & \textbf{Net menu profit} \\
\midrule
Six items at \(0.30\) & \(0.60\) & No \(0.40\) items & Initial profit \\
Two at \(0.30\), four at \(0.40\) & \(0.60\) & \(0.60 - 0.40 = 0.20\) & Below initial profit \\
One at \(0.30\), five at \(0.40\) & \(0.70\) & \(0.70 - 0.40 = 0.30\) & Above initial profit \\
\bottomrule
\end{tabularx}
\end{minipage}\par\smallskip

\noindent In the first row of Table~\ref{tab:six-capacities}, every low item at the cutoff receives \(0.60 - 0.30 = 0.30\), leaving zero shortfall. In the second row, two tied minimum-capacity items at \(0.30\) keep the two-smallest sum at \(0.60\). Whenever two \(0.40\) items are reported low, each receives only \(0.20\). Once four raised items pay the rent cost from \(H\), this large shortfall outweighs the base gain. In the third row, leaving one minimum-capacity item at \(0.30\) lifts the two-smallest sum to \(0.70\). Pairs containing the \(0.30\) item now have zero shortfall, and pairs of \(0.40\) items receive \(0.30\) apiece. Average shortfall drops by half, so the extra sales exceed the rent cost from \(H\).

The same difference between unique and tied minimum capacities holds for any cutoff \(r\) with \(1 < r < m\), where \(\eta\) cannot exceed the sum of the \(r\) smallest capacities. For any menu in this family, let \(y_0\) denote its smallest item capacity, and let \(d \geq 0\) denote the gap between its second-smallest and smallest capacities. Measure net menu profit \(\Pi\), after deducting the rent cost from \(H\), in units where a uniform menu of capacity \(y_0\) at maximum \(\eta\) earns \(\Pi = y_0\). Tuning the probability of \(H\) yields a small marginal return \(0 < \theta < 1/4\) such that each menu in this family satisfies
\[
  \Pi \leq y_0 + \theta d.
\]
Equality holds when the other \(m - 1\) items all take capacity \(y_0 + d\) at maximum \(\eta\). Introducing any third tier above \(y_0 + d\) reduces \(\Pi\) relative to this two-level menu.

\smallskip
\noindent \textbf{Supply competition across buyers and pointwise stability.} Moving from one menu to \(n\) buyers, unit supply on each item couples all buyers' menus across base report profiles. We control optimal mechanisms by comparing them with an idealized equal-capacity rule in which bundle buyers receive one \emph{common share} across all \(m\) items. Because DSIC links one buyer's menu across all of her possible reports, we can bound the revenue effect of departing from this equal-capacity rule. With Alice's opponents fixed, raising \(m - 1\) capacities by \(d\) at maximum all-high utility increases her menu's normalized expected net profit by \(\theta d\). That same raise, however, increases what Alice takes on those raised items whenever she reports them high while reporting more than \(r\) low values overall. Her extra demand then leaves less supply for other buyers at more congested profiles.

To define this common share recursively in the equal-capacity setting, we call buyers with fewer than \(r\) low values bundle buyers and buyers with \(r\) or more low values selective buyers. Because low values are rare, typical profiles retain many bundle buyers. When all \(n\) buyers are bundle buyers, the common share is \(1/n\). At a profile with selective buyers, we keep the market size at \(n\). Switching one selective buyer's report into the bundle class with all other reports fixed produces a simpler profile with one fewer selective buyer, and assigns her the common share from that simpler profile. On her actual report, she takes that share on every item when she has \(r\) low values, and on her high items alone when she has more than \(r\) low values. After deducting these selective demands from \(1\) on each item, the item with the least remaining supply sets the common share split equally among the remaining bundle buyers. In each reduction, we apply this rule on profiles where bundle buyers remain and selective demands stay within \(1\) even as selective buyers switch into the bundle class.

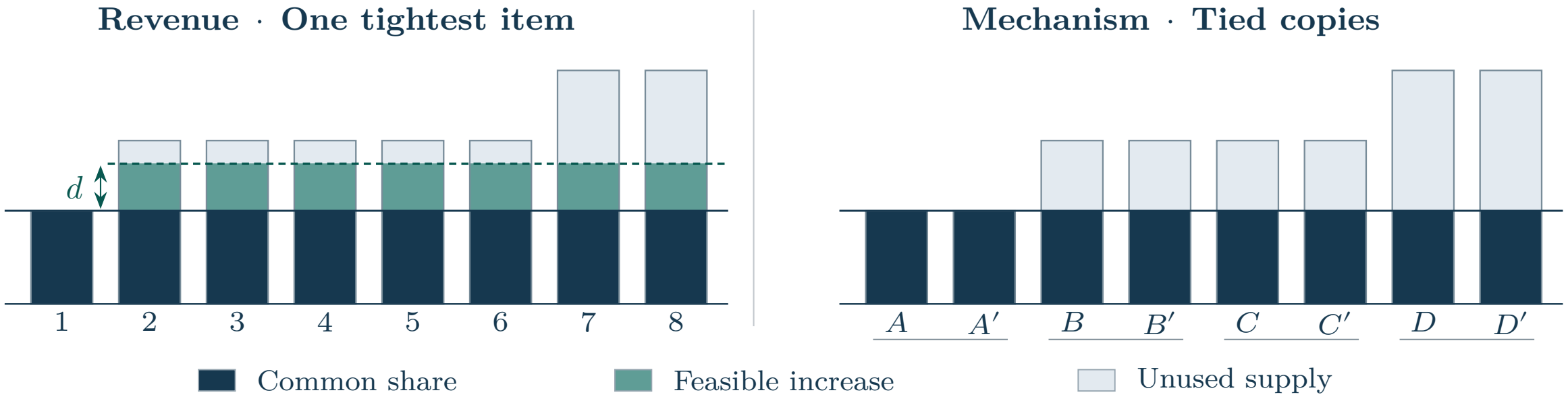
\begin{figure}[htbp]
\centering
\begin{tikzpicture}[x=1cm,y=.87cm,font=\rmfamily\footnotesize,text=TPink,
    title/.style={font=\rmfamily\small\bfseries},
    bar/.style={draw=TPink!58,line width=.43pt},
    gain/.style={draw=TPteal!85!black,line width=.62pt,dash pattern=on 2pt off 1.4pt}]
  \draw[TPgrey!35] (7.84,-.25) -- (7.84,3.31);
  \foreach \panel/\offset in {0/0,1/8.18} {
    \begin{scope}[xshift=\offset cm]
      \ifnum\panel=0
        \node[title] at (3.75,3.18) {Revenue\enspace$\cdot$\enspace One tightest item};
        \def\bars{1/1.05/1,2/1.84/2,3/1.84/3,4/1.84/4,5/1.84/5,6/1.84/6,7/2.63/7,8/2.63/8}
      \else
        \node[title] at (3.75,3.18) {Mechanism\enspace$\cdot$\enspace Tied copies};
        \def\bars{1/1.05/A,2/1.05/A',3/1.84/B,4/1.84/B',5/1.84/C,6/1.84/C',7/2.63/D,8/2.63/D'}
      \fi
      \foreach \i/\top/\lab in \bars {
        \pgfmathsetmacro{\xx}{.20+.86*\i}
        \fill[TPlight] (\xx-.302,0) rectangle (\xx+.302,\top);
        \fill[TPink] (\xx-.302,0) rectangle (\xx+.302,1.05);
        \ifnum\panel=0
          \ifnum\i>1
             \fill[TPteal!65!white] (\xx-.302,1.05) rectangle (\xx+.302,1.58);
          \fi
        \fi
        \draw[bar] (\xx-.302,0) rectangle (\xx+.302,\top);
        \node[below,inner sep=2pt] at (\xx,0) {\(\lab\)};
      }
      \draw[TPink,line width=.43pt] (.50,0) -- (7.59,0);
      \draw[TPink,line width=.55pt] (.50,1.05) -- (7.59,1.05);
      \ifnum\panel=0
        \draw[gain] (1.51,1.58) -- (7.59,1.58);
        \draw[<->,>=Stealth,TPteal!85!black] (1.44,1.07) -- (1.44,1.56)
          node[midway,left=1.2pt,font=\small] {\(d\)};
      \else
        \foreach \x in {1.49,3.21,4.93,6.65}
          \draw[TPgrey!70] (\x-.66,-.40) -- (\x+.66,-.40);
      \fi
    \end{scope}
  }
  \foreach \x/\col/\txt in {2.40/TPink/Common share,6.48/TPteal!65!white/Feasible increase,11.02/TPlight/Unused supply} {
    \filldraw[fill=\col,draw=TPink!45,line width=.35pt] (\x,-.98) rectangle +(0.36,.24);
    \node[anchor=west] at (\x+.45,-.86) {\txt};
  }
\end{tikzpicture}
\caption{Remaining supply per bundle buyer after deducting selective buyers' demands. \emph{Left panel, revenue branch in Section~\ref{sec:revenue}:} one unique tightest item leaves room to expand the other \(m - 1\) capacities above the common share, producing graph-dependent gains in optimal revenue. \emph{Right panel, mechanism branch in Section~\ref{sec:mechanism}:} with selective demands fixed, a tie between copies rules out expanding \(m - 1\) capacities above the common share, which we estimate by averaging allocations or rescaled expected payments over buyer permutations.}\label{fig:supply}
\end{figure}

With other demands fixed, an extra unit of selective demand on a tightest item displaces one unit of supply from the bundle buyers collectively at that profile. Comparing these supply losses against the \(\theta d\) menu gains on simpler profiles gives our \hyperref[thm:stability]{pointwise stability theorem}. It bounds deviations locally at each such profile and, weighted by profile probabilities, bounds global expected revenue, yielding the two regimes in Figure~\ref{fig:supply}. In the left panel of Figure~\ref{fig:supply}, one unique item has the least remaining supply, allowing menus to raise the other \(m - 1\) capacities above the common share within a tight global revenue bound. In the right panel of Figure~\ref{fig:supply}, we include a duplicate copy of every item so at least two items tie for the least remaining supply. The tie rules out two-level raises above the common share at fixed selective demands and, together with the local menu comparison, keeps outcomes averaged over buyer permutations exponentially close to the common share at queried profiles.

\smallskip
\noindent \textbf{Counting through optimal expected revenue.} In optimal revenue computation, we never query an individual report profile. Given the input graph \(D\), our reduction sets the market dimensions \(n\) and \(m\), choosing \(m\) and \(r\) so that \(2m = h(r + 2)\) for an integer \(h\) determined by the order of \(D\). It then varies one prior parameter \(w\) that adjusts the probability of \(H\), and queries optimal expected revenue at two values of \(w\). After the affine rescaling \hyperref[eq:revenue-recovery]{\(Y(w)/\Lambda\)} of Section~\ref{sec:revenue}, optimal revenue is closely approximated by a constant independent of \(w\) plus a weighted sum of base-profile gains. At each base profile, viewing selective buyers as vertices and items reported low by two selective buyers as edges associates a graph with that profile. While the equal-capacity common share does not depend on \(w\), the gains in this approximation fall linearly to zero at thresholds of \(w\) determined by these profile graphs. Querying two values of \(w\) around one target threshold isolates the profiles whose graphs encode perfect~matchings~of~\(\overline{D}\).

Raising capacities above the common share earns a main gain only on profiles with a regular structure. Suppose we raise \(m - 1\) capacities in one buyer's menu when \(h - 1\) other buyers are selective. That raise adds a small expected bonus on her menu, yet it also increases her demand on high items whenever she becomes an \(h\)-th selective buyer. Without any saving from low-value items, the expected supply displaced from bundle buyers across those \(h\)-buyer selective profiles exceeds the \((h - 1)\)-buyer menu bonus, so the raise loses money. A selective buyer with more than \(r\) low values, however, receives zero on every item she reports low and does not take her raised capacity there. Because the low value \(1\) has tiny probability, profiles with larger total numbers of low reports enter only a negligible error term. The main gain therefore comes from \(h\)-buyer selective profiles where each tightest item is reported low by one selective buyer, and every selective buyer reports low on some tightest item. Moreover, if one selective buyer were the sole low reporter on two different items, switching her to all-high would make both items maximally demanded at once, creating a tie that prevents her menu from raising capacities. Each of the \(h\) selective buyers can thus hold only one item that she alone reports low.

Take an example with cutoff \(r = 2\) and \(m = 8\) items. Four selective buyers \(1, 2, 3, 4\) each report three low values, while all other buyers report every item high:

\par\nobreak\smallskip\nobreak
\noindent\begin{minipage}{\linewidth}
\centering
\captionsetup{type=table,position=above,skip=4pt}
\caption{Selective buyers reporting each item low in Profiles A and B.}\label{tab:low-reports}
\small
\setlength{\tabcolsep}{4pt}
\renewcommand{\arraystretch}{1.19}
\begin{tabularx}{\linewidth}{@{}l*{8}{Z}@{}}
\toprule
\textbf{Profile} & \textbf{Item 1} & \textbf{Item 2} & \textbf{Item 3} & \textbf{Item 4} & \textbf{Item 5} & \textbf{Item 6} & \textbf{Item 7} & \textbf{Item 8} \\
\midrule
A & \(1\) & \(2\) & \(3\) & \(4\) & \(12\) & \(23\) & \(34\) & \(41\) \\
B & \(1\) & \(2\) & \(3\) & \(4\) & \(12\) & \(12\) & \(34\) & \(34\) \\
\bottomrule
\end{tabularx}
\end{minipage}\par\smallskip

\begin{figure}[htbp]
\centering
\begin{tikzpicture}[x=1cm,y=1cm,font=\rmfamily\footnotesize,text=TPink,
    buyer/.style={draw=TPink!75,fill=TPink!4,rounded corners=3pt,
       line width=.65pt,align=center,minimum width=1.65cm,minimum height=.81cm},
    link/.style={draw=TPteal,line width=1.04pt},
    item/.style={fill=white,inner sep=1.7pt,text=TPteal!90!black},
    title/.style={font=\rmfamily\small\bfseries}]
  \draw[TPgrey!35] (7.84,-.16) -- (7.84,4.23);
  \foreach \p/\offset in {A/0,B/8.18} {
    \begin{scope}[xshift=\offset cm]
      \foreach \i/\x/\y in {1/1.58/2.91,2/5.97/2.91,3/5.97/.90,4/1.58/.90}{
        \node[buyer] (\p\i) at (\x,\y) {\textbf{Buyer \i}\\[-1pt]\textcolor{TPgrey}{Item \i}};
      }
    \end{scope}
  }
  \node[title] at (3.77,4.14) {Profile A\enspace$\cdot$\enspace Four-cycle};
  \node[title] at (11.95,4.14) {Profile B\enspace$\cdot$\enspace Two double edges};
  \foreach \a/\b/\i in {1/2/5,2/3/6,3/4/7,4/1/8}
    \draw[link] (A\a) -- node[midway,item] {Item \i} (A\b);
  \foreach \a/\b/\u/\v in {1/2/5/6,4/3/7/8} {
    \draw[link] (B\a.east) to[out=36,in=144] node[midway,item] {Item \u} (B\b.west);
    \draw[link] (B\a.east) to[out=-36,in=-144] node[midway,item] {Item \v} (B\b.west);
  }
\end{tikzpicture}
\caption{Two \(2\)-regular multigraphs induced by the selective low reports in Table~\ref{tab:low-reports} for \(r = 2\) and \(m = 8\). Each vertex is a selective buyer labeled with the item from Items \(1\) through \(4\) that she alone reports low, and each edge is an item from Items \(5\) through \(8\) reported low by both endpoints.}\label{fig:profiles}
\end{figure}
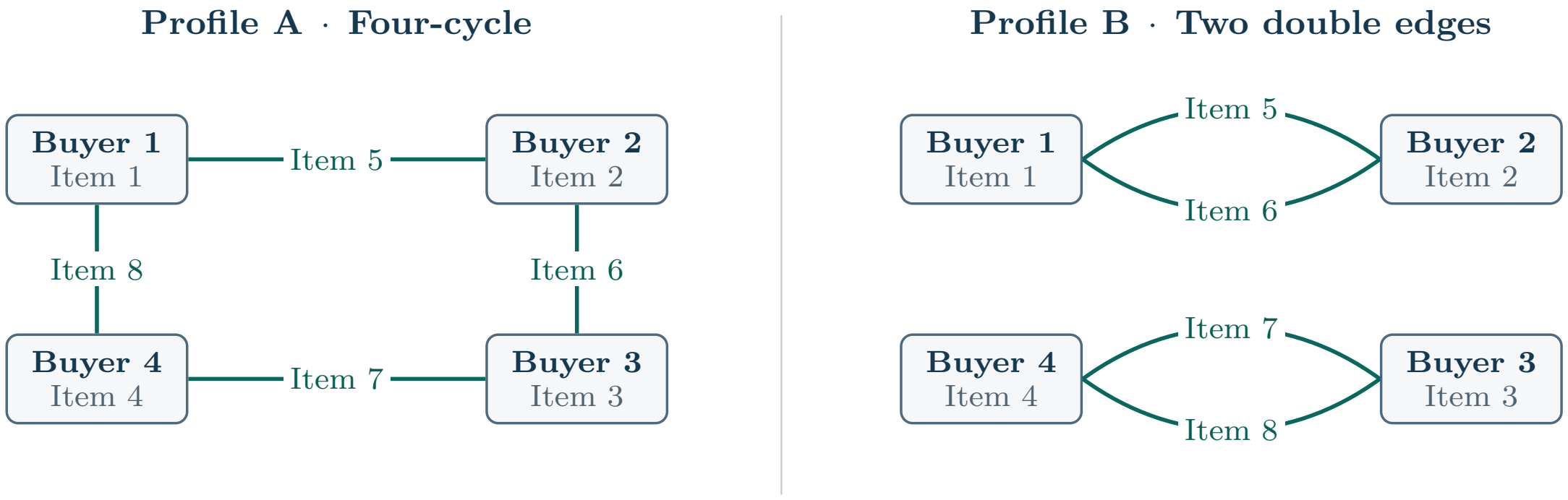

\noindent Each table cell lists which selective buyers report that item low. Items \(1\) through \(4\) are each reported low by one selective buyer alone, whereas Items \(5\) through \(8\) are each reported low by two selective buyers. Figure~\ref{fig:profiles} draws each selective buyer as a vertex labeled with the item she alone reports low, and draws each two-buyer low item as an edge between its two low reporters. Profile A forms a four-cycle, whereas Profile B forms two double edges.

For each selective buyer \(i \in \{1, 2, 3, 4\}\), switching Buyer \(i\) to all-high leaves Item \(i\) wanted by all three remaining selective buyers and uniquely tightest. Buyer \(i\)'s menu can therefore hold Item \(i\) fixed and raise the other seven capacities by \(d_i \geq 0\). When all four selective buyers are present, Items \(1\) through \(4\) tie as tightest and Item \(i\) avoids Buyer \(i\)'s raise. Letting \(k\) range over \(\{1, 2, 3, 4\}\), the maximum added demand across Items \(1\) through \(4\) drops to
\[
  \max_{1 \leq i \leq 4} \sum_{k \neq i} d_k = \sum_{k=1}^4 d_k - \min_{1 \leq k \leq 4} d_k,
\]
saving the smallest raise. In general, the profiles contributing to the leading \(w\)-dependent gain have \(h\) selective buyers who each report \(r + 1\) low values: each holds one item that she alone reports low, while two-buyer low items form an \(r\)-regular multigraph \(G\) on those \(h\) buyers. Yet for any fixed raises \(d_1, \dots, d_4\), one profile still gives the same probability, common share, and saving \(\min_k d_k\) on A and B.

Profiles A and B differ because different numbers of four-buyer profiles of this regular pattern share each three-buyer menu. With all buyers outside \(\{1, 2, 3, 4\}\) held at all-high, Buyer \(1\)'s menu depends only on Buyers \(2, 3, 4\). Raising capacities in Buyer \(1\)'s menu therefore incurs its net cost once, for that fixed report of Buyers \(2, 3, 4\). Yet that same menu enters the joint supply saving of every four-buyer profile formed when Buyer \(1\) reports a low-value set restoring the regular pattern above with Buyers \(2, 3, 4\). In that pattern, each selective buyer has one single-reporter low item and every other item has two selective low reporters. We call each such low-value report for Buyer \(1\) a \emph{regular completion} of the remaining buyers' reports. The more regular completions share Buyer \(1\)'s menu, the smaller the fraction of its cost each completion bears. In Figure~\ref{fig:profiles}, removing Buyer \(1\)'s low report lets us count her three-item regular completions. She must pick Item \(1\), which has no other low reporter. In Profile A on the left, Buyer \(2\) now alone reports low on Items \(2\) and \(5\), and Buyer \(4\) alone reports low on Items \(4\) and \(8\). Buyer \(1\) leaves one single-reporter low item for each neighbor in \(2 \times 2 = 4\) ways, so each completion bears \(1/4\) of Buyer \(1\)'s menu cost. In Profile B on the right, Buyer \(2\) alone reports low on Items \(2, 5, 6\). Leaving one single-reporter low item for Buyer \(2\) gives \(1 + 2 = 3\) regular completions, each bearing \(1/3\) of the cost. Adding the cost shares of all four vertices gives \(4 \times (1/4) = 1\) on Profile A versus \(4 \times (1/3) = 4/3\) on Profile B.

The same rule applies to any \(r\)-regular multigraph \(G\) on \(h\) selective buyers. A neighbor connected by \(g\) parallel edges offers \(1 + g\) choices, so each buyer's regular-completion count multiplies \(1 + g\) across her neighbors. We define \(\sigma(G)\) as the sum of the reciprocals of these \(h\) completion counts, giving \(\sigma(G) = 1\) on Profile A and \(\sigma(G) = 4/3\) on Profile B. Because only the smallest raise is saved, lowering larger raises to match the smallest preserves the saving and cuts cost, making equal raises optimal. Moreover, every regular completion extending \(h - 1\) selective buyers recreates the same multigraph \(G\) up to buyer relabeling. All completions sharing a menu therefore share the same \(\sigma(G)\) and agree on setting equal raises either to their common upper bound or to zero. With our positive prior parameter \(w\) setting the unit net cost of a raise, each multigraph \(G\) earns a simultaneously achievable gain proportional to
\[
  \max\{0,\, 1 - w\sigma(G)\}.
\]
At \(w = 0.9\), this normalized gain term equals \(0.1\) on Profile A and \(0\) on Profile B: raising capacities still pays on A after it has ceased to pay on B.

In our rescaled revenue units, each multigraph \(G\) carries weight equal to the number of ways to assign the \(m\) item names to its single-reporter low items and edges. Summing these weighted terms \(\max\{0, 1 - w\sigma(G)\}\) over all \(G\) closely approximates the \(w\)-dependent part of rescaled optimal revenue by a \hyperref[eq:graph-profit]{piecewise-linear function} with kinks at \(w = 1/\sigma(G)\). Because expected revenue sums over all \(r\)-regular multigraphs \(G\) at once, we build a rational target \(\sigma_*\) from our graph \(D\) so that \(\sigma(G) = \sigma_*\) holds only for multigraphs encoding perfect matchings of \(\overline{D}\). Specifically, we assign distinct primes to the vertices and edges of \(D\). Each distinct neighbor contributes one factor of \(1 + g\) to a vertex's completion count, where \(g\) is the edge multiplicity between them. We represent each vertex of \(D\) by a pair of selective buyers and add three helper buyers. Prime factors in \(\sigma_*\) identify each vertex pair, while modular congruences and size bounds fix the prescribed multiplicities on every edge of \(D\) and on the helper connections. That leaves one unit of free degree at one designated member of each vertex pair. Adding another edge along \(D\) would alter its prescribed multiplicity and spoil its prime factor, so those remaining single edges must pair the designated buyers along non-edges of \(D\), forming a perfect matching of \(\overline{D}\). Because every resulting matching multigraph has the same item-labeling weight, the slope change of the piecewise-linear function at \(w = 1/\sigma_*\) is a known positive multiple of \(\mathrm{PM}(\overline{D})\).

A direct two-point difference across \(1/\sigma_*\) would still mix the contribution at the target threshold with those of multigraphs having \(\sigma(G) < \sigma_*\), which remain positive and linear across the interval. All values \(\sigma(G)\) share a known common integer denominator. We fix a large power-of-two integer \(T\) and query optimal revenue at two asymmetrically placed values \(w_- < w_+\) straddling \(1/\sigma_*\) with no other kink between them:
\[
  w_- = \frac{1}{\sigma_*} - \frac{1}{T^2}, \qquad w_+ = w_- + \frac{1}{T}.
\]
The full interval of length \(1/T\) is \(T\) times as long as the left sub-interval of length \(1/T^2\). Multiplying the difference between the two rescaled revenues by that common denominator and \(T^2\) approximates the corresponding scaled difference of the piecewise-linear function to error strictly below \(1/2\), turning every linear term with \(\sigma(G) < \sigma_*\) into an integer multiple of \(T\). Target multigraphs with \(\sigma(G) = \sigma_*\), which vary only on the left sub-interval, together contribute a nonnegative integer smaller than \(T\). Rounding to the nearest integer and taking the remainder modulo \(T\) removes the linear terms and recovers \(\mathrm{PM}(\overline{D})\) up to a known factor.

\smallskip
\noindent \textbf{Counting through an arbitrary optimal mechanism.} When evaluating allocations or expected payments, we no longer vary the prior. One market from our family suffices because we encode a graph directly into the queried report profiles. Instead, two new obstacles arise. First, if menus retained two-level flexibility, raising non-tight capacities could move queried outcomes away from the common share. We must keep outcomes averaged over buyer permutations close to the common share and make those shares encode the perfect-matching count. Second, the evaluation oracle may select a non-anonymous optimal mechanism, whereas averaging over all \(n!\) buyer permutations directly would take exponential time.

To address the first obstacle, we use the right panel of Figure~\ref{fig:supply} and include a duplicate copy of every item, creating a bottleneck tie at every queried profile and its simpler profiles. In our initial queried profiles, six bundle buyers report all items high. Each remaining selective buyer reports high on only a few items and reports low on more than \(r\) items, so the equal-capacity rule allocates to her only those few high items. Having six all-high buyers and at most four selective high-reporters per item lets us compare the chosen menus against a feasible local equal-capacity replacement without exceeding unit supply. Together with the bottleneck tie, this comparison keeps each buyer's base menu exponentially close to an equal-capacity menu at maximum all-high utility. In such an equal-capacity menu, an all-high buyer's payment is a known constant multiple of her capacity. We refer to expected payments divided by this constant as rescaled expected payments. Averaged over buyer permutations, an all-high buyer's allocation probability on each item and her rescaled expected payment are both exponentially close to the common share. Suppose first that the chosen optimal mechanism treats buyers symmetrically. One allocation query or one rescaled payment query on an all-high buyer then estimates the common share directly, and multiplying by a known factorial denominator and rounding recovers an exact integer.

That integer obeys a \hyperref[eq:role-recursion]{recursive elimination rule} on the items' selective high-reporter lists. At each profile, bundle buyers split \(1\) minus the demand of the most congested item, where each selective high-reporter on an item demands her own share from the simpler profile where she switches to all-high. In integer units, each step of the recursion finds an item list maximizing the sum of simpler-profile integers across its remaining members. Each branch switches one member of that list to all-high, removing her from every selective list, and the recursion subtracts that maximum sum from that layer's known factorial term. Because shares at a given layer lie in a narrow band, a four-buyer list always has a larger sum than a three-buyer list, and three always exceeds two. The recursion therefore shrinks all four-buyer lists below size four first, then shrinks all three-buyer lists to size at most two, and finally enters a \emph{two-buyer stage} where only lists of size at most two remain.

This three-stage order motivates encoding perfect matchings into the ways of reaching the two-buyer stage with exactly two removals per group and no others. Applying Section~\ref{sec:complement-pm} once more transforms \(\overline{D}\) itself into a graph of maximum degree at most three with \(\mathrm{PM}(\overline{D})\) perfect matchings. Because each vertex touches at most three edges, we represent each vertex by a disjoint \emph{four-buyer group} containing one buyer per incident edge plus non-edge buyers to reach four. Adding extra four-buyer groups for size balance gives \(g\) disjoint four-buyer groups in total. Outside these \(g\) groups and the six all-high bundle buyers, we place five extra selective buyers: two helper buyers used in three-buyer items and three pairing buyers absent from all three- and four-buyer lists. Shrinking \(g\) disjoint four-buyer groups to size at most two requires removing at least two buyers per group, or \(2g\) buyers in total. Reaching the two-buyer stage therefore removes \(2g + t\) selective buyers for some integer \(t \geq 0\). If the lower bound \(t = 0\) is attained, each four-buyer group loses two members and none of the five outside selective buyers is removed, so every three-buyer item list must lose at least one group member.

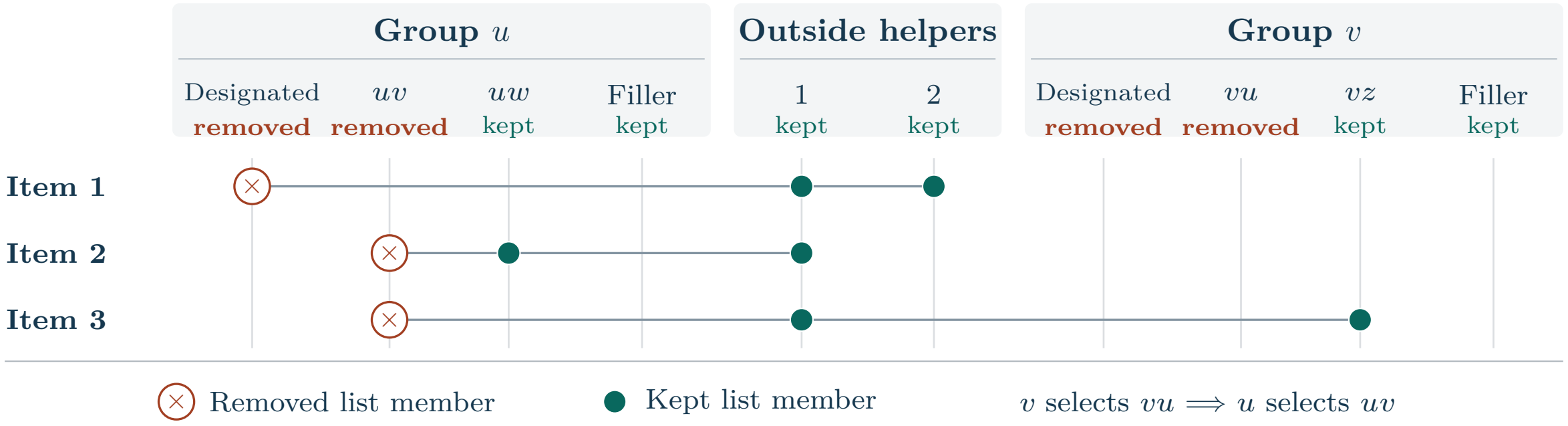
\begin{figure}[htbp]
\centering
\begin{tikzpicture}[x=1cm,y=1cm,font=\rmfamily\footnotesize,text=TPink,
    group/.style={font=\rmfamily\small\bfseries},
    kept/.style={circle,fill=TPteal,draw=white,inner sep=0pt,minimum size=6.4pt},
    removed/.style={circle,draw=TPrust,fill=white,line width=.62pt,
      inner sep=0pt,minimum size=10pt,text=TPrust,font=\rmfamily\bfseries\footnotesize}]
  \foreach \l/\r/\t in {1.77/7.10/{Group \(u\)},7.33/9.98/{Outside helpers},10.21/15.54/{Group \(v\)}} {
    \fill[TPink!5,rounded corners=2pt] (\l,2.15) rectangle (\r,3.47);
    \node[group] at ({(\l+\r)/2},3.18) {\t};
    \draw[TPink!30] (\l+.06,2.92) -- (\r-.06,2.92);
  }
  \foreach \n/\x/\lab in {du/2.56/{\scriptsize Designated},uv/3.92/{\(uv\)},uw/5.10/{\(uw\)},fu/6.42/{Filler},
      ha/8.00/{1},hb/9.31/{2},dv/10.99/{\scriptsize Designated},vu/12.35/{\(vu\)},vz/13.53/{\(vz\)},fv/14.85/{Filler}}{
    \coordinate (\n) at (\x,0);
    \node at (\x,2.57) {\lab};
    \draw[TPgrey!21,line width=.5pt] (\x,1.94) -- (\x,.06);
  }
  \foreach \c in {du,uv,dv,vu}{
    \node[font=\rmfamily\scriptsize\bfseries,text=TPrust] at (\c |- 0,2.25) {removed};
  }
  \foreach \c in {uw,fu,ha,hb,vz,fv}{
    \node[font=\rmfamily\scriptsize,text=TPteal] at (\c |- 0,2.25) {kept};
  }
  \foreach \i/\y/\a/\b/\c in {1/1.66/du/ha/hb,2/1.00/uv/uw/ha,3/.34/uv/ha/vz}{
    \node[font=\rmfamily\bfseries\footnotesize,anchor=west] at (0,\y) {Item \i};
    \draw[TPink!53,line width=.62pt] (\a |- 0,\y) -- (\c |- 0,\y);
    \node[kept] at (\b |- 0,\y) {};
    \node[kept] at (\c |- 0,\y) {};
    \node[removed] at (\a |- 0,\y) {\(\times\)};
  }
  \draw[TPgrey!45] (.11,-.07) -- (15.54,-.07);
  \node[removed] at (1.81,-.47) {\(\times\)};
  \node[right=2pt] at (1.94,-.47) {Removed list member};
  \node[kept] at (6.15,-.47) {};
  \node[right=2pt] at (6.26,-.47) {Kept list member};
  \node[anchor=west] at (10.03,-.47) {\(v\) selects \(vu\) \(\Longrightarrow\) \(u\) selects \(uv\)};
\end{tikzpicture}
\caption{Edge selection and agreement between adjacent degree-two vertices \(u\) and \(v\) after exactly \(2g\) removals. Removing two buyers per four-buyer group leaves both outside helpers in place. Item \(1\) forces \(u\) to remove its designated non-edge buyer, Item \(2\) forces \(u\) to remove one incident-edge buyer, and cross-edge Item \(3\) forces \(u\) to select \(uv\) whenever \(v\) selects \(vu\).}\label{fig:agreement}
\end{figure}

Figure~\ref{fig:agreement} illustrates how \hyperref[tab:triples]{three-buyer item lists} enforce a perfect matching at \(t = 0\) along an edge joining degree-two vertices \(u\) and \(v\), with incident edges \(uv, uw\) and \(vu, vz\). First, Item \(1\) lists \(u\)'s designated non-edge buyer with both helper buyers, forcing \(u\) to remove that non-edge buyer. Second, Item \(2\) lists \(u\)'s edge buyers for \(uv\) and \(uw\) with one helper, forcing the other removal from \(u\)'s group to be an edge buyer, which represents \(u\) selecting that incident edge. Third, cross-edge Item \(3\) lists \(u\)'s buyer for \(uv\), \(v\)'s buyer for \(vz\), and one helper. If \(v\) selects edge \(vu\) by removing its \(vu\)-buyer, its \(vz\)-buyer remains alongside the helper, so shrinking Item \(3\) to size two forces \(u\) to remove its \(uv\)-buyer and select \(uv\) as well. We include both directions of every edge and add enough helpers to bring shorter lists at lower-degree vertices up to three buyers. Each perfect matching then corresponds to the same known number of removal sets with \(t = 0\).

A single report family still mixes these \(t = 0\) paths with exponentially many \(t \geq 1\) paths. At every step, the winning item list sums branches removing each of its remaining members. Some branches remove an outside helper or a third member of one four-buyer group, so they need \(2g + t\) removals with \(t \geq 1\) to reach the two-buyer stage. Because candidate lists compete inside a nonlinear maximum at every step, this maximum prevents canceling those \(t \geq 1\) branches term by term. Adding the same shift \(c\) to two candidate sums \(a\) and \(b\), however, commutes with taking their maximum:
\[
  \max\{a + c,\, b + c\} - \max\{a,\, b\} = c.
\]
We therefore query two report families that share all four-buyer and three-buyer items. They evaluate to the exact same integer whenever they reach the two-buyer stage with \(t \geq 1\), differ by a fixed nonzero constant when \(t = 0\), and shift all maximum-size candidates equally at every earlier step.

Specifically, Family \(0\) and Family \(1\) in Table~\ref{tab:clique-sizes} differ only by placing two of the three outside pairing buyers differently in the two-buyer items. Upon entering the two-buyer stage after \(2g + t\) removals, the remaining two-buyer items form two disjoint cliques, where every pair inside a clique shares an item. Placing all vertex groups and both helpers in the first clique ensures that all \(t\) extra removals occur there. In addition, one or two of the pairing buyers act as global buyers paired with every remaining buyer:

\par\nobreak\smallskip\nobreak
\noindent\begin{minipage}{\linewidth}
\centering
\captionsetup{type=table,position=above,skip=4pt}
\caption{Clique sizes and the difference between the two families at the two-buyer stage.}\label{tab:clique-sizes}
\small
\setlength{\tabcolsep}{3pt}
\renewcommand{\arraystretch}{1.19}
\begin{tabularx}{\linewidth}{@{}C{.123\linewidth}ZZC{.197\linewidth}C{.17\linewidth}@{}}
\toprule
\textbf{Extra removals \(t\)} & \textbf{Family \(0\) cliques, \(1\) global buyer} & \textbf{Family \(1\) cliques, \(2\) global buyers} & \textbf{Smaller clique in Family \(1\)} & \textbf{Family \(1\) minus Family \(0\)} \\
\midrule
\(t = 0\) & \((g + 1,\; g + 3)\) & \((g + 2,\; g + 1)\) & Second clique, \(g + 1\) & Fixed nonzero constant \\
\(t = 1\) & \((g,\; g + 3)\) & \((g + 1,\; g + 1)\) & Tied at \(g + 1\) & \(0\) \\
\(t \geq 2\) & \((g + 1 - t,\; g + 3)\) & \((g + 2 - t,\; g + 1)\) & First clique, \(g + 2 - t\) & \(0\) \\
\bottomrule
\end{tabularx}
\end{minipage}\par\smallskip

\noindent Solving the two-buyer stage in closed form shows that adding a second global buyer in Family \(1\) exactly offsets growing its smaller first clique by one member. Both families therefore give the same integer whenever \(g + 2 - t \leq g + 1\), canceling every branch with \(t \geq 1\). At \(t = 0\) alone, \(g + 2\) exceeds \(g + 1\), so Family \(1\)'s smaller clique switches to the second clique of size \(g + 1\) and produces a fixed nonzero shift. Moreover, each \(t = 0\) solution removes two buyers from every four-buyer group and one remaining buyer from every three-buyer list encountered along the way. At each step, all maximum-size lists therefore receive the same shift in their branch sums. Taking the maximum preserves that shift while subtracting it flips its sign at each layer, so subtracting the two root integers recovers \(\mathrm{PM}(\overline{D})\) up to a known factor.

Finally, we address the second obstacle and drop buyer symmetry. Suppose the oracle selects a non-anonymous optimal mechanism. We call each prescribed selective report pattern in our construction a \emph{role}, which may be assigned to different buyer labels. We show that swapping any four-buyer group member Alice with our designated all-high buyer Bob barely changes the queried outcome. That invariance collapses all \(n!\) buyer permutations into at most \(n^{10}\) equal-weight classes. To compare Alice and Bob within the chosen mechanism without altering Bob's menu, we let Bob temporarily take on Alice's role alongside Alice. Having both submit the identical report, however, would place five selective high-reporters onto Alice's four-buyer items and break our four-buyer limit. We therefore equip each role with parallel report versions on separate item copies, and let Bob submit a different version of Alice's role. That keeps at most four selective buyers per item while leaving Bob's opponents and menu unchanged. By stability, each buyer receives nearly one \emph{buyer-specific share} across all items she reports high, and maximally loaded four-buyer items have total allocation near \(1\). In this temporary profile, we choose two such four-buyer items sharing the other three members of Alice's four-buyer group and all remaining bundle buyers, with Alice high only on the first and Bob high only on the second. Let \(Y_{\mathrm{Alice}}\) and \(Y_{\mathrm{Bob}}\) denote their buyer-specific shares, and let \(Q\) denote the combined share of all buyers common to both items. Near-saturation of both items gives
\[
  Q + Y_{\mathrm{Alice}} \approx 1, \qquad Q + Y_{\mathrm{Bob}} \approx 1 \qquad \Longrightarrow \qquad Y_{\mathrm{Alice}} \approx Y_{\mathrm{Bob}}.
\]
Each comparison swaps the two buyers while shifting the report version, because the two buyers must use distinct versions to stay on separate item copies. Using two versions \(0 \to 1 \to 0\) would swap the buyers twice and undo the exchange. Providing three versions \(0, 1, 2\) lets us step around the odd cycle \(0 \to 1 \to 2 \to 0\). That cycle swaps Alice and Bob three times for a net label exchange while returning every report to version \(0\). Only the five outside selective buyers and the five other all-high buyers remain outside these swaps, so querying at most \(n^{10}\) class representatives recovers the same integer in polynomial time from any optimal mechanism.

\subsection{Related Work}\label{sec:related-work}

\smallskip
\noindent \textbf{Explicit optima and two-point priors.} Beyond single-item auctions \citep{Mye81}, multidimensional screening can require randomization even for one additive buyer \citep{MM88,Arm96,RC98,MV07,Pav11}, and a continuum of lotteries under continuous priors \citep{DDT13,DDT17}. Explicit optima under i.i.d. priors rely on special distributional structure. Examples include pure bundling for exponential values \citep{Gia15} and the Straight-Jacket Auction for one additive buyer with up to six i.i.d. uniform items on \([0, 1]\) \citep{GK18a}. Pure bundling is also optimal for any fixed number of i.i.d. uniform items on \([c, c + 1]\) when \(c\) is sufficiently large \citep{DDT17}, and under relative-value conditions \citep{HH21}. For i.i.d. two-point values, \citet{Yao17} solves the two-item case and shows that Bayesian revenue can exceed dominant-strategy revenue. \citet{MT26} give an optimal Bayesian mechanism for arbitrary \(n\) and \(m\). \citet{LLW26} establish the arbitrary-\(n, m\) dominant-strategy optimum in Table~\ref{tab:complexity}.

In their growing-support reduction for two items, \citet{LLW26} also use a rare high value to price capacities. They keep the two item capacities close while encoding subset-sum weights into separate support values. Once the support size \(K \geq 3\) is fixed, the prior can no longer add a separate support point for each input weight. Instead, we characterize when unequal capacities across \(m\) items earn a net return at a critical low-value layer. We then extract target regular multigraph counts from two revenue queries via modular reduction, and pair this with a sparse high-report readout that compares buyer labels under any non-anonymous optimal mechanism.

\smallskip
\noindent \textbf{Item heterogeneity and support size.} For a single additive buyer with non-identical two-point marginals, \citet{DDT14} rule out efficient randomized implementation unless \(\mathrm{P}^{\#\mathrm{P}} \subseteq \mathrm{ZPP}\). Optimal grand-bundle pricing \citep{DDT12}, optimal deterministic mechanisms \citep{CMPY18}, and deterministic partition mechanisms \citep{Rub16} are likewise intractable under item heterogeneity. By contrast, \citet{CMPY18} show that i.i.d. two-point values admit polynomial-time grand-bundle-discounted item pricing attaining the randomized optimum.

A separation between two and three values also arises for a single unit-demand buyer, though previously only by varying distributions across items. \citet{CDPSY14} give a polynomial-time algorithm for deterministic item pricing under two-point marginals. They also prove NP-completeness of the decision problem for three-point marginals whose probabilities vary across items, while their hardness proof for identical marginals requires growing support. For randomized unit-demand mechanisms, \citet{CDOPSY15} prove optimality of item pricing under two-point marginals sharing a high value. Under non-identical three-point marginals, they rule out efficient randomized implementation unless \(\mathrm{P}^{\mathrm{NP}} = \mathrm{P}^{\#\mathrm{P}}\). For additive buyers, our theorem establishes \(\#\mathrm{P}\)-hardness for both optimal expected revenue and randomized mechanism evaluation when all values are i.i.d. draws from a three-point prior.

\smallskip
\noindent \textbf{Symmetry, incentive concepts, and other sources of hardness.} Finite-type auction design can be written as a linear program on the joint type space \citep{CS02}. \citet{DW12} compress product spaces via buyer or item symmetries. Their reduction gives exact polynomial-time DSIC and ex-post IR algorithms when \(K\) and either \(n\) or \(m\) are fixed. Averaging over permutations preserves optimality for randomized mechanisms, yet deterministic optima can break item symmetry beyond two items \citep{BNR18}, and an oracle-selected randomized optimum need not be anonymous. Under Bayesian incentives, interim reduced-form methods optimize over interim allocations in time polynomial in the total number of bidder types, which is polynomial when \(m\) and \(K\) are fixed \citep{Bor91,CDW12a,CDW12b,AFHHM19}. Under DSIC, constraints hold at every opponent report profile and couple menus pointwise through supply. Outside i.i.d. private values, hardness can also arise from correlation in three-buyer single-item deterministic auctions \citep{PP11} or from heterogeneous binary values in Bayesian public projects \citep{GNR15}.

\smallskip
\noindent \textbf{Duality and simple approximations.} Methodologically, we use the finite flow duality framework of \citet{CDW16} to bound the revenue loss of any base menu relative to our critical-layer menu family. Our exact hardness results are compatible with constant-factor revenue guarantees from simple mechanisms for additive buyers. For one buyer, the better of separate selling and grand bundling achieves a constant fraction of optimal revenue \citep{HN17,BILW14}. A menu size depending only on \(m\) and \(\varepsilon\) also achieves a \((1 - \varepsilon)\)-approximation for one additive buyer \citep{BGN17}. For multiple buyers, constant-factor guarantees hold via reductions to single-buyer problems \citep{Yao15} and sequential posted prices with and without entry fees \citep{CZ17}. These approximation guarantees coexist with our theorem because the counting signal resides in high-precision variations of exact optimal revenue and outcomes.

\smallskip
\noindent \textbf{Organization.} Section~\ref{sec:model} defines the model, states Theorem~\ref{thm:main} and its \hyperref[cor:consequences]{corollary}, and reduces permanent computation to counting perfect matchings in complements of graphs of maximum degree at most three. Section~\ref{sec:market} introduces critical-layer menus, derives the unequal-capacity profit bound, and states the \hyperref[thm:bridge]{bridge theorem} linking our \(K\)-point finite-binary markets to the capacity linear program. Section~\ref{sec:stability} averages menus over bundle-buyer reports while preserving selective buyers' labels, and proves the \hyperref[thm:stability]{pointwise stability theorem}. Section~\ref{sec:revenue} proves \(\#\mathrm{P}\)-hardness of optimal expected revenue via regular completions and two-query modular extraction. Section~\ref{sec:mechanism} proves \(\#\mathrm{P}\)-hardness of allocation and payment evaluation via buyer-label comparisons and two-family cancellation, concluding with the proof of Theorem~\ref{thm:main}. Complete technical proofs appear in Appendices~\ref{app:prelim} through~\ref{app:complexity}.

\section{Model, Main Theorem, and Counting Target}\label{sec:model}

A symmetric market can admit multiple optimal mechanisms with different allocations and payments, so Section~\ref{sec:model-def} defines the auction model and specifies how an optimal mechanism is fixed across queries. Section~\ref{sec:complement-pm} then introduces the graph counting problem that both of our reductions solve.

\subsection{Auction Model and Main Results}\label{sec:model-def}

We follow the model of \citet[Section~2.1]{LLW26} and write $[k] = \{1, \dots, k\}$ for any positive integer $k$. A seller offers one copy of each of $m \geq 1$ indivisible items to $n \geq 1$ additive buyers. All $nm$ item values are independent draws from a common finite distribution $F$ with support points $0 < a_1 < \dots < a_K$. Its probability mass function $f$ satisfies $f(a_k) > 0$ for every $k \in [K]$. A buyer's type is a vector $\symbfit{t} \in \mathcal T = \{a_1, \dots, a_K\}^m$, where $t_j$ is her value for item $j$, and type $\symbfit{t}$ has probability $f(\symbfit{t}) = \prod_{j=1}^m f(t_j)$. In a report profile $\symbfit{v} = (\symbfit{v}_1, \dots, \symbfit{v}_n) \in \mathcal T^n$, we write $\symbfit{v}_{-i}$ for the reports of all buyers other than $i$.

By the revelation principle, we consider direct randomized mechanisms. A mechanism $M = (\symbfit{x}, \symbfit{s})$ assigns to every report profile $\symbfit{v}$ allocation probabilities $x_{ij}(\symbfit{v})$ and expected payments $s_i(\symbfit{v}) \in \mathbb R$ that satisfy
\begin{equation}\label{eq:supply}
  x_{ij}(\symbfit{v}) \geq 0 \qquad \text{and} \qquad \sum_{i=1}^n x_{ij}(\symbfit{v}) \leq 1 \qquad \text{for all } i \in [n],\; j \in [m], \text{ and } \symbfit{v} \in \mathcal T^n.
\end{equation}
Probabilities and expectations are taken over the internal randomization of the mechanism at fixed reports $\symbfit{v}$. Every $\symbfit{x}$ satisfying \eqref{eq:supply} can be implemented by drawing a recipient independently for each item $j$ and leaving item $j$ unsold with the remaining probability. Because buyers are additive, a randomized allocation affects buyer $i$'s expected value only through her marginal allocation vector $\symbfit{x}_i(\symbfit{v}) = (x_{i1}(\symbfit{v}), \dots, x_{im}(\symbfit{v}))$.

When the other buyers report $\symbfit{v}_{-i}$, buyer $i$ faces a single \emph{menu} of allocation vectors and payments indexed by her own report. When buyer $i$ has type $\symbfit{t}$, her expected utility from reporting truthfully is
\[
  u_i(\symbfit{t}; \symbfit{v}_{-i}) = \symbfit{t} \cdot \symbfit{x}_i(\symbfit{t}, \symbfit{v}_{-i}) - s_i(\symbfit{t}, \symbfit{v}_{-i}).
\]
The mechanism satisfies dominant-strategy incentive compatibility, or DSIC, and ex-post individual rationality, or IR, if for every $i$, every $\symbfit{v}_{-i}$, and all $\symbfit{t}, \symbfit{t}' \in \mathcal T$,
\begin{equation}\label{eq:ic-ir}
  u_i(\symbfit{t}'; \symbfit{v}_{-i}) \geq \symbfit{t}' \cdot \symbfit{x}_i(\symbfit{t}, \symbfit{v}_{-i}) - s_i(\symbfit{t}, \symbfit{v}_{-i}), \qquad u_i(\symbfit{t}; \symbfit{v}_{-i}) \geq 0.
\end{equation}
The first inequality is the incentive-compatibility, or IC, constraint preventing type $\symbfit{t}'$ from gaining by misreporting $\symbfit{t}$, while the second is the IR constraint of type $\symbfit{t}$.

The seller's expected revenue is $\mathrm{Rev}_F(M) = \mathbb E_{\symbfit{v}}[\sum_{i=1}^n s_i(\symbfit{v})]$ under independent draws from $f$, and $\mathrm{OPT}(F; n, m)\allowbreak = \sup_M \mathrm{Rev}_F(M)$ over all mechanisms satisfying \eqref{eq:supply} and \eqref{eq:ic-ir}. Write $\symbf{1}$ for the all-ones vector in $\mathbb R^m$, so $\symbfit{t}_0 = a_1 \symbf{1}$ is the lowest type. At any fixed $\symbfit{v}_{-i}$, IC against misreporting $\symbfit{t}_0$, together with $\symbfit{x}_i \geq \symbf{0}$ and IR, gives
\[
  u_i(\symbfit{t}; \symbfit{v}_{-i}) \geq u_i(\symbfit{t}_0; \symbfit{v}_{-i}) + (\symbfit{t} - \symbfit{t}_0) \cdot \symbfit{x}_i(\symbfit{t}_0, \symbfit{v}_{-i}) \geq u_i(\symbfit{t}_0; \symbfit{v}_{-i}) \geq 0.
\]
Raising every payment in this menu by $u_i(\symbfit{t}_0; \symbfit{v}_{-i})$ therefore preserves \eqref{eq:supply} and \eqref{eq:ic-ir} without decreasing revenue \citep[Section~2.1]{LLW26}. Applying this adjustment to every menu leaves $\symbfit{t}_0$ with zero utility everywhere, and we call a mechanism with $u_i(\symbfit{t}_0; \symbfit{v}_{-i}) = 0$ for all $i$ and $\symbfit{v}_{-i}$ \emph{normalized}.

In any normalized mechanism, IC for $\symbfit{t}_0$ gives $s_i(\symbfit{t}, \symbfit{v}_{-i}) \geq \symbfit{t}_0 \cdot \symbfit{x}_i(\symbfit{t}, \symbfit{v}_{-i}) \geq 0$. In every mechanism, IR and \eqref{eq:supply} give $\sum_{i=1}^n s_i(\symbfit{v}) \leq \sum_{i=1}^n \symbfit{v}_i \cdot \symbfit{x}_i(\symbfit{v}) \leq m a_K$ at every profile $\symbfit{v}$, and this bound is at most $m$ when $a_K \leq 1$. Every payment in a normalized mechanism therefore lies in $[0, m a_K]$. Because $\mathcal T^n$ is finite, $\mathrm{OPT}(F; n, m)$ is the maximum of a linear program over the nonempty compact polytope of normalized mechanisms. This maximum is attained at a vertex, whose coordinates and objective value are rational whenever $F$ is rational. In particular, \emph{optimal} mechanisms achieving $\mathrm{OPT}(F; n, m)$ exist. Since every $\symbfit{v}_{-i}$ has positive probability, every optimal mechanism is already normalized, because any $u_i(\symbfit{t}_0; \symbfit{v}_{-i}) > 0$ would allow a strict revenue increase.

\smallskip
\noindent \textbf{Computational conventions.} We call a triple $(F, n, m)$ a \emph{market}. Unless stated otherwise, every rational number in an input, query, or answer is encoded by a binary numerator and a positive binary denominator. An input gives $n$ and $m$ in unary and lists the support points and probabilities of $F$. Any queried report profile $\symbfit{v}$ is given by the support indices of its entries, and any tolerance $e > 0$ is a rational. Running time is measured in the total input length and includes the cost of reading and processing oracle answers. In Theorem~\ref{thm:main}, each approximate answer has bit length bounded by a fixed polynomial in the query length. Appendix~\ref{app:conventions} shows that such answers always exist and specifies the encoding used for exact answers.

The class $\#\mathrm{P}$ consists of functions that count accepting paths of nondeterministic polynomial-time Turing machines. A task is \emph{$\#\mathrm{P}$-hard} if every function in $\#\mathrm{P}$ can be computed in deterministic polynomial time with an oracle for that task, regardless of which valid answers the oracle returns.

\Needspace{13\baselineskip}
\begin{theorem}[The three-point barrier]\label{thm:main}
Fix any integer $K \geq 3$, and consider markets $(F, n, m)$ where $F$ has exactly $K$ support points in $(0, 1]$ and every support point and probability has a finite binary expansion. With rational tolerance $e > 0$ given in the input, each of the following three tasks is $\#\mathrm{P}$-hard:
\begin{enumerate}[label=\arabic*.,ref=\arabic*,leftmargin=1.9em,itemsep=2pt,topsep=3pt,parsep=0pt]
  \item\label{task:revenue} given $(F, n, m)$ and $e$, compute $\mathrm{OPT}(F; n, m)$ within additive error $e$;
  \item\label{task:allocation} given $(F, n, m)$, a report profile $\symbfit{v}$, a buyer $i$, an item $j$, and $e$, evaluate $x_{ij}(\symbfit{v})$ within additive error $e$;
  \item\label{task:payment} given $(F, n, m)$, a report profile $\symbfit{v}$, a buyer $i$, and $e$, evaluate $s_i(\symbfit{v})$ within additive error $e$.
\end{enumerate}
In Tasks~\ref{task:allocation} and~\ref{task:payment}, the oracle fixes one exact optimal mechanism $M_{F, n, m} = (\symbfit{x}, \symbfit{s})$ for each market $(F, n, m)$, independently of $\symbfit{v}$, $i$, $j$, and $e$. The chosen mechanism need not treat buyers or items symmetrically.
\end{theorem}

We call an oracle for Task~\ref{task:revenue}, \ref{task:allocation}, or~\ref{task:payment} a \emph{revenue oracle}, an \emph{allocation oracle}, or a \emph{payment oracle}, and each of our three reductions queries only its own oracle. Because $e$ is encoded in binary, it can be exponentially small in $n$ and $m$. Our reductions use this precision to read exact counts from small changes in optimal revenue, allocations, and payments. We next derive consequences for exact evaluation, revenue thresholds, and the construction of optimal mechanisms.

\begin{corollary}\label{cor:consequences}
For every fixed integer $K \geq 3$, the following hold on the class of markets in Theorem~\ref{thm:main}:
\begin{enumerate}[label=\arabic*.,leftmargin=1.9em,itemsep=2pt,topsep=3pt,parsep=0pt]
  \item Under the paired-bit rational encoding of Appendix~\ref{app:conventions}, computing $\mathrm{OPT}(F; n, m)$ exactly is $\#\mathrm{P}$-hard. The same holds separately for computing $x_{ij}(\symbfit{v})$ exactly and for computing $s_i(\symbfit{v})$ exactly under a rational-valued optimal mechanism fixed for each market.
  \item Given a market in the class and a rational threshold $\vartheta$, deciding whether $\mathrm{OPT}(F; n, m) \geq \vartheta$ is $\#\mathrm{P}$-hard, and so is deciding whether $\mathrm{OPT}(F; n, m) > \vartheta$.
  \item If one polynomial-time algorithm outputs an optimal mechanism for every market in the class and a second polynomial-time algorithm evaluates its allocation probabilities within any input tolerance $e$, then $\mathrm{FP} = \#\mathrm{P}$. The same holds when the second algorithm evaluates expected payments.
\end{enumerate}
By contrast, on rational markets with $K \leq 2$ positive support points, there is an explicit deterministic optimal mechanism whose expected revenue, allocations, and payments are all computable exactly in polynomial time.
\end{corollary}

The three hardness claims in Corollary~\ref{cor:consequences} each simulate an oracle from Theorem~\ref{thm:main}. Given an exact answer in paired-bit form, reading a short prefix suffices to approximate the rational value within $e$. Given a revenue-threshold oracle, binary search over $[0, m]$ locates $\mathrm{OPT}(F; n, m)$ within $e$ using polynomially many queries. Similarly, running the first algorithm once per market and the second on each query implements an allocation or payment oracle. On the tractable side, selling all items to one buyer for $m a_1$ extracts full welfare at $K = 1$, while the deterministic auction of \citet{LLW26} solves all three tasks at $K = 2$. We give the details in Appendix~\ref{app:consequences}.

\subsection{Perfect Matchings in Complements of Subcubic Graphs}\label{sec:complement-pm}

Both of our auction reductions recover the number of perfect matchings in the complement of a graph $D$ of maximum degree at most three. In Section~\ref{sec:revenue}, we assign primes to the edges and vertices of $D$ to fix multiplicities on the edges of $D$, leaving the remaining edges to pair vertices along non-edges of $D$. Bounding each vertex degree by three limits how many edge primes meet at a vertex, so Section~\ref{sec:two-query} can select the vertex primes deterministically within a polynomial range. In Section~\ref{sec:mechanism}, we apply our \hyperref[lem:deg3]{degree-reduction step} to the complement of $D$ itself. Each vertex of the resulting graph then has at most three incident edges, which three buyers in its four-buyer group can represent as previewed in Section~\ref{sec:overview}.

For a simple graph $G$, write $\mathrm{PM}(G)$ for its number of perfect matchings, and write $\overline G$ for its complement on the same vertex set, whose edges are the non-edges of $G$. We call $G$ \emph{subcubic} if every vertex of $G$ has degree at most three. Our common counting input is a subcubic simple graph $D$ on vertex set $[h_0]$, where $h_0 \geq 2$ is even, and both reductions compute $\mathrm{PM}(\overline D)$. We show that computing $\mathrm{PM}(\overline D)$ is $\#\mathrm{P}$-hard, starting from a degree-reduction lemma that Section~\ref{sec:mechanism} invokes again.

\Needspace{5\baselineskip}
\begin{lemma}[Degree reduction preserving perfect matchings]\label{lem:deg3}
Given a simple graph $G$ on $s \geq 2$ vertices, one can construct in polynomial time a simple graph $G'$ on $s(2s - 1)$ vertices, each of degree between one and three, such that $\mathrm{PM}(G') = \mathrm{PM}(G)$.
\end{lemma}

The construction replaces each vertex $v$ of $G$ by a path on $2s - 1$ vertices and attaches the edges incident to $v$ at distinct odd positions along that path. In any perfect matching of $G'$, the $s - 1$ even positions on a path have no external edges, so they must match to $s - 1$ distinct odd positions on the same path. That leaves one odd position on each path to match through an external edge, forming a perfect matching of $G$. Conversely, deleting that matched odd position splits each path into two subpaths of even order, so each perfect matching of $G$ extends uniquely to $G'$. Appendix~\ref{app:deg3} gives the full proof.

\begin{proposition}[Counting perfect matchings in complements of subcubic graphs]\label{prop:common-pm}
Computing $\mathrm{PM}(\overline D)$ for subcubic simple graphs $D$ on $[h_0]$, where $h_0 \geq 2$ is even, is $\#\mathrm{P}$-hard. Moreover, the permanent of any zero-one square matrix reduces in deterministic polynomial time to a list of such queries determined in advance by the matrix.
\end{proposition}

We reduce from the permanent of a zero-one square matrix, which counts the perfect matchings of its bipartite graph and is $\#\mathrm{P}$-complete \citep{Val79}. For a $d \times d$ matrix with $d \geq 1$, applying Lemma~\ref{lem:deg3} to its $2d$-vertex bipartite graph produces a subcubic graph $D'$ of even order $2a = 2d(4d - 1)$ with $\mathrm{PM}(D')$ equal to the permanent. For each integer $t \geq 0$, adding $2t$ isolated vertices to $D'$ gives a subcubic graph $D_t$ in which each perfect matching of $\overline{D_t}$ pairs all $2(a + t)$ vertices while avoiding every edge of $D'$. Inclusion and exclusion over the edges of $D'$, followed by dividing by $(2t - 1)!!$, the number of pairings of $2t$ vertices, expresses $\mathrm{PM}(\overline{D_t}) / (2t - 1)!!$ as a polynomial in $t$ of degree at most $a$. Every matching of $D'$ smaller than a perfect matching leaves at least two vertices of $D'$ unpaired, contributing a factor of $2t + 1$. Evaluating this polynomial at $t = -1/2$ by Lagrange interpolation across $t = 0, 1, \dots, a$ cancels all smaller matchings and isolates the permanent up to sign, as proved in Appendix~\ref{app:common-pm}.

\smallskip
\noindent \textbf{Roadmap.} Sections~\ref{sec:market} and~\ref{sec:stability} construct our shared market family and prove a pointwise stability theorem for its menus. Section~\ref{sec:revenue} uses a revenue oracle to recover $\mathrm{PM}(\overline D)$ from two revenue queries on that market family. Section~\ref{sec:mechanism} applies Lemma~\ref{lem:deg3} to $\overline D$ itself and recovers $\mathrm{PM}(\overline D)$ using either an allocation oracle or a payment oracle. Section~\ref{sec:main-proof} combines these reductions with Proposition~\ref{prop:common-pm} to complete the proof of Theorem~\ref{thm:main}.

\section{Menus and Capacity Tables}\label{sec:market}

To build our hard markets, we start from a three-point prior on a low value $1$, a high value $b = 1 + \Delta$ with $\Delta > 0$, and a much larger third value $H$. Section~\ref{sec:bridge} later divides all values and payments by $H$ so that every support point lies in $(0, 1]$. We call any type or report in $\{1, b\}^m$ a \emph{base} type or report. Whenever a buyer draws $H$ on item $j$, she can submit a base report that maximizes her chance of receiving item $j$. Offering high allocation probabilities on base reports therefore carries an information-rent cost on draws of $H$. Sections~\ref{sec:menus} and~\ref{sec:decomposition} construct our base menus and show when unequal capacities raise net profit, while Section~\ref{sec:bridge} links the full $K$-point market to a linear program over tables of these menus.

\subsection{Menus and Item Capacities}\label{sec:menus}

Fix one buyer and the reports of her opponents, and consider first the two-point base distribution $F_0 = p\delta_1 + q\delta_b$, where $0 < p < 1$, $q = 1 - p$, and $\delta_a$ denotes the point mass at $a$. When the buyer's $m$ item values are drawn independently from $F_0$, each base type or report is determined by its set $L \subseteq [m]$ of low-valued items. Write $\symbfit{t}(L)$ for the vector equal to $1$ on $L$ and $b$ on $[m] \mathbin{\backslash} L$, so $L = \varnothing$ is the all-high type $b\symbf{1}$ and $L = [m]$ is the all-low base type $\symbf{1}$.

Suppressing the buyer index and her opponents' fixed reports, we write a base menu as $Q = (\symbfit{x}, s)$, which assigns to each report $L \subseteq [m]$ an allocation vector $\symbfit{x}(L) \in [0, 1]^m$ and an expected payment $s(L) \in \mathbb R$. Truthful reporting at type $L$ yields expected utility $u(L) = \symbfit{t}(L) \cdot \symbfit{x}(L) - s(L)$, and $Q$ satisfies IC and IR on base reports if $u(L) \geq \symbfit{t}(L) \cdot \symbfit{x}(E) - s(E)$ and $u(L) \geq 0$ for all $L, E \subseteq [m]$. Following \citet[Section~5.1]{LLW26}, we call the largest allocation probability offered for item $j$ across base reports its \emph{capacity} $y_j$, write $\symbfit{y} = (y_1, \dots, y_m)$, and set
\[
  y_j = \max_{L \subseteq [m]} x_j(L), \qquad y(L) = \sum_{j \in L} y_j, \qquad \bar y = \frac{1}{m} \sum_{j=1}^m y_j.
\]

As outlined in Section~\ref{sec:overview}, our target menus separate base reports around an integer cutoff $1 < r < m$. A small low-value probability $p$ makes types with many low items rare, and Section~\ref{sec:bridge} chooses $\Delta$ jointly with $p$ so that selling low items is profitable below $r$ and unprofitable above $r$. At $|L| = r$, the margin remains slightly positive, so our menus allocate as much on low items as IC permits under the utilities below. To build a menu with capacities $\symbfit{y}$ and this cutoff structure, we give the all-high type $\varnothing$ the full allocation $\symbfit{y}$ and utility $\Delta\eta$, so she pays $b\sum_{j=1}^m y_j - \Delta\eta$. Because type $L$ values $\symbfit{y}$ at $\Delta y(L)$ less than type $\varnothing$ does, reporting $\varnothing$ gives her utility $\Delta(\eta - y(L))$, whereas declining to trade gives $0$. IC and IR require $u(L)$ to be at least the larger of these two values, and our menus set
\[
  u(L) = \Delta[\eta - y(L)]_+, \qquad [t]_+ = \max\{t, 0\}.
\]

Under this utility profile, we want types in the \emph{bundle class} $B = \{L \subseteq [m] : |L| < r\}$ to buy the full bundle $\symbfit{y}$ with $\eta - y(L) \geq 0$, and types outside $B$ to earn zero utility with $\eta - y(L) \leq 0$. Because item capacities are nonnegative, checking sets of size $r - 1$ and size $r$ suffices to enforce both inequalities across all layers. Combining them with the bounds $0 \leq y_j \leq 1$ gives the linear feasibility constraints
\begin{equation}\label{eq:region}
  0 \leq y_j \leq 1 \quad \text{for all } j \in [m], \qquad \max_{|E| = r - 1} y(E) \leq \eta \leq \min_{|L| = r} y(L).
\end{equation}

Comparing two types that differ on a single item now limits how much any low item $j \in L$ can receive outside $B$. Type $L \mathbin{\backslash} \{j\}$ agrees with type $L$ on every item except item $j$, which she values at $1 + \Delta$ rather than $1$. Misreporting $L$ would give type $L \mathbin{\backslash} \{j\}$ utility $u(L) + \Delta x_j(L)$, so IC requires $\Delta x_j(L) \leq u(L \mathbin{\backslash} \{j\}) - u(L)$. On the \emph{critical layer} $|L| = r$, we have $u(L) = 0$ while $L \mathbin{\backslash} \{j\} \in B$ has utility $\Delta(\eta - y(L \mathbin{\backslash} \{j\}))$, yielding
\[
  x_j(L) \leq \eta - y(L \mathbin{\backslash} \{j\}) = y_j - [y(L) - \eta].
\]
Thus each low item at the critical layer must fall short of capacity by at least $y(L) - \eta$. When $|L| > r$, both $u(L \mathbin{\backslash} \{j\})$ and $u(L)$ vanish, forcing $x_j(L) = 0$ for every $j \in L$. Our menus attain these upper bounds on low items and allocate full capacity on high items, so each low item at the critical layer has \emph{shortfall} $y(L) - \eta$ below capacity.

\begin{lemma}[Critical-layer menus]\label{lem:menu}
Fix an integer $1 < r < m$. For any $(\symbfit{y}, \eta)$ satisfying \eqref{eq:region}, define a base menu $Q = (\symbfit{x}, s)$ across all $L \subseteq [m]$ by
\begin{equation}\label{eq:menu}
  \begin{aligned}
  a_j(L) &= \symbf{1}_{\{j \notin L\ \mathrm{or}\ |L| \leq r\}}, \\
  x_j(L; \symbfit{y}, \eta) &= a_j(L) y_j - \symbf{1}_{\{|L| = r,\ j \in L\}}\,[y(L) - \eta], \\
  u(L) &= \Delta[\eta - y(L)]_+, \\
  s(L) &= \symbfit{t}(L) \cdot \symbfit{x}(L; \symbfit{y}, \eta) - u(L).
  \end{aligned}
\end{equation}
This menu satisfies IC and IR on base reports, gives zero utility $u([m]) = 0$ to the all-low base type, and has nonnegative payments. Its capacities are $\symbfit{y}$, its all-high utility is $\Delta\eta$, and every downward-adjacent IC constraint binds: $u(L \mathbin{\backslash} \{j\}) - u(L) = \Delta x_j(L; \symbfit{y}, \eta)$ for all $L \subseteq [m]$ and $j \in L$. Moreover, for each fixed report $L$, the allocation vector, utility, and payment in \eqref{eq:menu} are linear functions of $(\symbfit{y}, \eta)$ on the region \eqref{eq:region}.
\end{lemma}

All reports in the bundle class $B$ receive the same allocation $\symbfit{y}$ at the same price $b\sum_{j=1}^m y_j - \Delta\eta$, regardless of which fewer than $r$ items are low. We call reports outside $B$, namely those with $|L| \geq r$, \emph{selective} reports, as their allocations can depend on the specific low set $L$. Appendix~\ref{app:menu-bounds} checks that \eqref{eq:menu} satisfies IC against arbitrary non-adjacent deviations as well.

\subsection{Unequal Item Capacities}\label{sec:decomposition}

In the \hyperref[tab:six-capacities]{six-item example} of Section~\ref{sec:overview}, raising four capacities from $0.30$ to $0.40$ left two items tied at $0.30$ and lowered net profit. Raising five capacities instead left a single item at $0.30$, cut the average critical-layer shortfall in half, and raised net profit. To measure this average shortfall for any menu in Lemma~\ref{lem:menu}, we condition on $|L| = r$. Under independent draws from $F_0$, the conditional distribution of $L$ is uniform over all $r$-element subsets of $[m]$, so each item belongs to $L$ with probability $r/m$ and $\mathbb E[y(L) \mid |L| = r] = r\bar y$. Because \eqref{eq:menu} deducts $y(L) - \eta$ from every low item at the critical layer, the average shortfall per low item there equals $r\bar y - \eta \geq 0$.

Rationing a low item $j$ at the critical layer reduces base sales there, yet a buyer who draws $H$ on item $j$ can still claim full capacity $y_j$ by reporting $\varnothing$. The seller therefore pays the full information-rent cost of $y_j$ even when rationing part of $y_j$ at the critical layer. We measure this trade-off through the normalized menu profit
\begin{equation}\label{eq:score}
  \Pi(\symbfit{y}, \eta) = \bar y - \alpha(r\bar y - \eta).
\end{equation}
Throughout this subsection, fix any $\alpha \geq 1$ such that $\theta = [m - 1 - (m - r)\alpha]/m$ satisfies $0 < \theta < 1/4$. Under the market parameters chosen in Section~\ref{sec:bridge}, $\Pi(\symbfit{y}, \eta)$ equals the menu's expected revenue after deducting the rent cost of capacity, measured in units of $m\tau$. Its units are chosen so that an equal-capacity menu with $y_j = y_0$ and $\eta = r y_0$ earns $\Pi = y_0$.

Starting from that equal-capacity menu at $y_0$, we hold one item $j_* \in [m]$ at $y_0$ and raise the other $m - 1$ capacities by $d \geq 0$, where $y_0 + d \leq 1$. Setting $\eta$ to the largest value allowed by \eqref{eq:region} yields the two-level menu
\[
  \widehat y_{j_*} = y_0, \qquad \widehat y_j = y_0 + d \quad \text{for } j \neq j_*, \qquad \eta_0 = r y_0 + (r - 1)d.
\]
Here the $r$ smallest capacities sum to $\eta_0$, while the $r - 1$ largest capacities sum to $(r - 1)(y_0 + d) = \eta_0 - y_0 \leq \eta_0$, so $(\widehat{\symbfit{y}}, \eta_0)$ satisfies \eqref{eq:region}. At the critical layer $|L| = r$, the shortfall $\widehat y(L) - \eta_0$ vanishes when $j_* \in L$ and equals $d$ when $j_* \notin L$, which occurs with conditional probability $(m - r)/m$. Consequently, average capacity rises by $(m - 1)d/m$ while average shortfall rises by $(m - r)d/m$, giving
\begin{equation}\label{eq:twoprofit}
  \Pi(\widehat{\symbfit{y}}, \eta_0) = y_0 + \frac{m - 1}{m}d - \alpha\frac{m - r}{m}d = y_0 + \theta d.
\end{equation}

To record which reports actually receive this increment $d$ on item $j$, we write $\beta_j^{j_*}(L)$ for the coefficient of $d$ in $x_j(L; \widehat{\symbfit{y}}, \eta_0)$. Because the critical-layer shortfall cancels $d$ on low items whenever $j_* \notin L$, equation \eqref{eq:menu} gives
\begin{equation}\label{eq:beta}
  \begin{aligned}
  x_j(L; \widehat{\symbfit{y}}, \eta_0) &= a_j(L)y_0 + \beta_j^{j_*}(L)d, \\
  \beta_j^{j_*}(L) &= a_j(L)\symbf{1}_{\{j \neq j_*\}} - \symbf{1}_{\{|L| = r,\ j \in L,\ j_* \notin L\}} \\
  &= \symbf{1}_{\{j \neq j_*\}}\symbf{1}_{\{j \notin L\ \mathrm{or}\ |L| < r\ \mathrm{or}\ (|L| = r,\ j_* \in L)\}}.
  \end{aligned}
\end{equation}

We now compare an arbitrary feasible pair $(\symbfit{y}, \eta)$ satisfying \eqref{eq:region} against this two-level form. Let $j_*$ and $j'_*$ be items with the smallest and second-smallest capacities in $\symbfit{y}$, breaking ties arbitrarily. Set $y_0 = y_{j_*}$ and $d = y_{j'_*} - y_0$, define $(\widehat{\symbfit{y}}, \eta_0)$ as above, and write $E_y = \sum_{j=1}^m (y_j - \widehat y_j)$ for the total capacity exceeding the two levels $y_0$ and $y_0 + d$.

All excess capacity lies on the $m - 2$ items outside $\{j_*, j'_*\}$, and relative to the two-level menu $(\widehat{\symbfit{y}}, \eta_0)$, any $E_y > 0$ raises $r\bar y$ by more than $\eta$ can rise. Specifically, each item outside $\{j_*, j'_*\}$ belongs to a fraction $r/m$ of all $r$-element sets, so $E_y$ adds $(r/m)E_y$ to $r\bar y$. Yet $\eta$ cannot exceed $y(L)$ on any $r$-element set $L$ containing both $j_*$ and $j'_*$, and each item outside $\{j_*, j'_*\}$ belongs to only a smaller fraction $(r - 2)/(m - 2) < r/m$ of those sets. Averaging $y(L)$ over all $r$-element sets containing $\{j_*, j'_*\}$ bounds $\eta$ from above by $\widetilde\eta$, where we set
\[
  \widetilde\eta = \eta_0 + \frac{r - 2}{m - 2}E_y, \qquad \chi = E_y + (\widetilde\eta - \eta).
\]
Here $\chi$ combines the excess capacity $E_y$ above two levels with the slack $\widetilde\eta - \eta$ below that average upper bound on $\eta$.

\begin{lemma}[Menu decomposition]\label{lem:decomp}
For any $(\symbfit{y}, \eta)$ satisfying \eqref{eq:region}, the quantities defined above satisfy $E_y \geq 0$, $\widetilde\eta \geq \eta$, and $\chi \geq 0$. The normalized profit satisfies
\begin{equation}\label{eq:penalty}
  \Pi(\symbfit{y}, \eta) = y_0 + \theta d - \frac{1 - 2\theta}{m - 2}E_y - \alpha(\widetilde\eta - \eta) \leq y_0 + \theta d - \frac{\chi}{2m}.
\end{equation}
For every report $L \subseteq [m]$ and item $j \in [m]$,
\begin{equation}\label{eq:load}
  x_j(L; \symbfit{y}, \eta) \geq a_j(L)y_0 + \beta_j^{j_*}(L)d - \chi\symbf{1}_{\{|L| = r,\ j \in L\}}.
\end{equation}
Moreover,
\begin{equation}\label{eq:gap}
  \bar y - \Pi(\symbfit{y}, \eta) = \alpha(r\bar y - \eta) \geq \frac{d + E_y + \chi}{2m}.
\end{equation}
\end{lemma}

With $y_0$ and $d$ fixed, equation \eqref{eq:penalty} shows that both excess capacity $E_y > 0$ above the second level and slack $\widetilde\eta - \eta > 0$ in all-high utility strictly reduce normalized profit below $y_0 + \theta d$. In the six-item example with $m = 6$, $r = 2$, and initial capacity $y_0 = 0.30$, raising four capacities to $0.40$ leaves two items tied at $0.30$, so $d = 0$ and $E_y = 0.40$, whereas raising five capacities gives $d = 0.10$ and $E_y = 0$. At maximum feasible $\eta$, both menus satisfy $\eta = \widetilde\eta$ because $r = 2$. Since $\theta \in (0, 1/4)$, equation \eqref{eq:penalty} gives $\Pi = 0.30 - 0.10(1 - 2\theta) < 0.30$ when two items tie at the minimum and $\Pi = 0.30 + 0.10\theta > 0.30$ when the minimum is unique, matching Section~\ref{sec:overview}.

Each of the three inequalities in Lemma~\ref{lem:decomp} plays a distinct role later. Equations \eqref{eq:penalty} and \eqref{eq:load} bound normalized profit from above and item allocations from below using the same penalty $\chi$. Section~\ref{sec:stability} uses this pair of bounds to weigh a menu's $\theta d$ profit gain directly against the supply its allocations consume. Equation \eqref{eq:gap} shows that when $\bar y - \Pi(\symbfit{y}, \eta)$ is small, both $d$ and $E_y$ must be small, which Section~\ref{sec:mechanism} uses to show that every item capacity in a menu stays close to $\bar y$. Appendix~\ref{app:menu-bounds} gives the proof.

\subsection{The Market Family and Capacity Tables}\label{sec:bridge}

We now specify our family of priors so that each buyer's base menu faces the profit trade-off in \eqref{eq:score}. The two-point base distribution $F_0$ determines the revenue lost when a low item is rationed at the critical layer. Meanwhile, the probability of the third value $H$ determines the net return on a unit of capacity after information rent. Varying the probability of $H$ through a scalar parameter $w > 0$ lets us adjust the two-level gain $\theta d$ in \eqref{eq:twoprofit} across a shared family of markets.

\smallskip
\noindent \textbf{Market dimensions and base distribution.} Let $h = 2h_0 + 3$, where $h_0 \geq 2$ is the even order of the input graph $D$ in Section~\ref{sec:complement-pm}. Take any even integer $r > h$ satisfying
\begin{equation}\label{eq:dimensions}
  n = 4h^2 + 11, \qquad m = \frac{h(r + 2)}{2} > 162n^2, \qquad N = nm.
\end{equation}
In Section~\ref{sec:revenue}, $h$ selective buyers form an $r$-regular multigraph with $h$ vertices and $hr/2$ edges, using one item per vertex and one per edge, so $h + hr/2 = m$. In Section~\ref{sec:mechanism}, $n$ buyers split into $h^2$ four-buyer groups, five additional roles, and six all-high buyers, while $m > 162n^2$ supplies enough items for the duplicated lists constructed there. Section~\ref{sec:two-query} constructs from $D$ an even integer $r$ bounded by a polynomial in $h_0$; until then, our results hold for every even $r > h$ satisfying \eqref{eq:dimensions} and every $w \in \mathcal I_w = [1/(2h), 2^{r+1}/h]$.

Write $z = p/q$ for the low-to-high probability ratio under $F_0$, and set
\[
  z = 2^{-100N^2}, \qquad p = \frac{z}{1 + z}, \qquad q = \frac{1}{1 + z}, \qquad Z = (1 + z)^m, \qquad Z_B = \sum_{\ell=0}^{r-1} \binom{m}{\ell} z^\ell.
\]
Under $F_0$, a specific low set $L \subseteq [m]$ has probability $z^{|L|}/Z$, and the bundle class $B$ has probability $Z_B / Z$. With capacities $\symbfit{y}$ fixed in \eqref{eq:menu}, raising $\eta$ by a small feasible amount $t$ increases the allocation of each critical-layer low item by $t$. That change adds $r\binom{m}{r}(z^r / Z)t$ in expected sales while raising every bundle type's utility by $\Delta t$, at expected rent cost $\Delta(Z_B / Z)t$. We choose $\Delta$ so that the extra sales slightly exceed the extra rent, leaving a small positive margin $\varepsilon_0$:
\begin{equation}\label{eq:basegap}
  \varepsilon_0 = z^{100N}, \qquad \Delta = (1 - \varepsilon_0)\frac{r\binom{m}{r}z^r}{Z_B}, \qquad b = 1 + \Delta.
\end{equation}
Appendix~\ref{app:base-repair} shows via a dual flow on adjacent IC constraints that a low item's virtual value is at least $1/2$ for $|L| < r$, equals $1 - \Delta Z_B / (r\binom{m}{r}z^r) = \varepsilon_0$ at $|L| = r$, and is at most $-1$ for $|L| > r$.

\smallskip
\noindent \textbf{Opportunity cost of capacity and the full prior.} Consider the unit-capacity menu $(\symbfit{y}, \eta) = (\symbf{1}, r)$ in Lemma~\ref{lem:menu}, which allocates an item whenever its virtual value is positive. At $\ell = |L|$ low items, this menu charges $s^1_\ell$, and its expected revenue per item under $F_0$ is $\gamma$, where
\[
  s^1_\ell = \begin{cases}
  mb - r\Delta, & \ell \leq r, \\
  (m - \ell)b, & \ell > r,
  \end{cases}
  \qquad
  \gamma = \frac{1}{mZ}\sum_{\ell=0}^m \binom{m}{\ell} z^\ell s^1_\ell.
\]
Every IC and IR base menu $Q$ with capacity vector $\symbfit{y}$ earns at most $\gamma\|\symbfit{y}\|_1$ in expected base revenue. We choose the rent cost $\rho$ from draws of $H$ so that only a tiny net return $\tau = \gamma - \rho > 0$ remains per unit of capacity. Specifically, set
\begin{equation}\label{eq:tuning}
  \begin{aligned}
  C_r &= \binom{m - 1}{r}, \qquad b_0 = \frac{z^{r+1}}{Z_B}, \qquad \theta = (C_r - w)b_0, \\
  \alpha &= \frac{m - 1 - m\theta}{m - r}, \qquad \tau = \frac{\varepsilon_0 r\binom{m}{r}z^r}{Z m\alpha}, \qquad \rho = \gamma - \tau.
  \end{aligned}
\end{equation}
Here $C_r$ counts the selective reports of size $r + 1$ that report a given bottleneck item and $r$ other items low, and each such report has weight $b_0$ relative to $B$. In Section~\ref{sec:revenue}, raising $m - 1$ capacities by one unit incurs a leading crowding-out loss of $C_r b_0$ across those extensions against the direct gain $\theta$, so $\theta = (C_r - w)b_0$ leaves a clean net unit cost of $w b_0$. Appendix~\ref{app:menu-bounds} verifies that $0 < \theta < 1/4$, $\alpha \geq 1$, and $1/4 \leq \rho < 2$ for every $w \in \mathcal I_w$.

With $\|\symbfit{y}\|_1 = \sum_{j=1}^m y_j$, Appendix~\ref{app:base-repair} shows that every menu $Q$ of the form \eqref{eq:menu} satisfies the exact identity
\begin{equation}\label{eq:net-menu}
  \mathrm{Rev}_{F_0}(Q) - \rho\|\symbfit{y}\|_1 = m\tau\,\Pi(\symbfit{y}, \eta).
\end{equation}
Each unit of capacity earns $\gamma - \rho = \tau$ before critical-layer rationing, so $\|\symbfit{y}\|_1$ contributes $\tau\|\symbfit{y}\|_1 = m\tau\bar y$. Dividing by $m\tau$ turns this capacity return into $\bar y$ in \eqref{eq:score} and converts the critical-layer rationing loss into $\alpha(r\bar y - \eta)$.

To realize this capacity cost $\rho$ in an i.i.d. market, set $H = z^{-200N}$ and $\pi = \rho / (H + \rho)$. Drawing each value from $F_0$ and replacing it independently with $H$ with probability $\pi$ produces $F_H = (1 - \pi)F_0 + \pi\delta_H$. Relative to the event that all $N$ values are base draws, the event that a single specified buyer-item pair $(i, j)$ draws $H$ has probability ratio $\pi / (1 - \pi) = \rho / H$. On that event, buyer $i$ can imitate a base report attaining $y_{ij}$ and secure utility at least $H y_{ij} - mb$. Weighting the leading rent term $H y_{ij}$ by the relative probability $\rho / H$ yields the opportunity cost $\rho y_{ij}$ per unit of base-event probability, as quantified in Appendix~\ref{app:third-grid}.

For fixed $h$ and $r$, varying $w \in \mathcal I_w$ changes only $\pi$ while keeping $F_0$ and $H$ unchanged. Dividing all values and payments by $H$ rescales $F_H$ into $(0, 1]$ as the three-point prior
\[
  F_w^{(3)} = (1 - \pi)p\delta_{1/H} + (1 - \pi)q\delta_{b/H} + \pi\delta_1.
\]
When $K > 3$, Appendix~\ref{app:third-grid} places $K - 3$ additional support points below $1/H$ with tiny total probability. For every $K \geq 3$, it then rounds all support points and probabilities onto a binary grid of step $q_g = 2^{-\beta_g}$ satisfying condition \eqref{eq:grid} to obtain the market distribution $\widetilde F_w$. Appendix~\ref{app:bridge} exhibits one common grid exponent $\beta_g = O(N^3 + \log K)$ satisfying \eqref{eq:grid} for all $w \in \mathcal I_w$. Across $F_0$, $F_w^{(3)}$, and $\widetilde F_w$, we identify reports by their original support labels; in particular, an all-high buyer reports the rounded support point corresponding to $b/H$ on every item.

\smallskip
\noindent \textbf{Capacity tables and the bridge theorem.} Fix a pair $(\symbfit{y}_i(\symbfit{v}_{-i}), \eta_i(\symbfit{v}_{-i}))$ for each buyer $i \in [n]$ and each base profile $\symbfit{v}_{-i} \in \{1, b\}^{m(n-1)}$ of her opponents, and call the collection $\mathcal Y$ a \emph{capacity table}. At any base profile $\symbfit{v}$, let $x^{\mathcal Y}_{ij}(\symbfit{v})$ and $s^{\mathcal Y}_i(\symbfit{v})$ denote the allocation and payment assigned by \eqref{eq:menu} to buyer $i$'s low set $L_i$ under $(\symbfit{y}_i(\symbfit{v}_{-i}), \eta_i(\symbfit{v}_{-i}))$. We call $\mathcal Y$ \emph{feasible} if every entry of $\mathcal Y$ satisfies \eqref{eq:region} and $\sum_{i=1}^n x^{\mathcal Y}_{ij}(\symbfit{v}) \leq 1$ holds for every item $j \in [m]$ and every base profile $\symbfit{v}$. By Lemma~\ref{lem:menu}, the induced base mechanism is DSIC and ex-post IR on base reports.

Write $\ell(\symbfit{v}_{-i}) = \sum_{k \neq i} |L_k|$ for the total number of low items reported by buyer $i$'s opponents, so $\symbfit{v}_{-i}$ has probability $z^{\ell(\symbfit{v}_{-i})} / Z^{n-1}$ under $F_0$. Clearing the common denominator $Z^{n-1}$, we define the capacity linear program
\begin{equation}\label{eq:capacity-lp}
  \mathcal V(\mathcal Y) = \sum_{i, \symbfit{v}_{-i}} z^{\ell(\symbfit{v}_{-i})} \Pi\bigl(\symbfit{y}_i(\symbfit{v}_{-i}), \eta_i(\symbfit{v}_{-i})\bigr), \qquad \mathcal V^*(w) = \max_{\mathcal Y\ \mathrm{feasible}} \mathcal V(\mathcal Y).
\end{equation}
By Lemma~\ref{lem:menu} and \eqref{eq:score}, both the constraints and the objective of \eqref{eq:capacity-lp} are linear in $\mathcal Y$. Because the feasible region is compact and contains the zero table, the maximum $\mathcal V^*(w)$ is attained, and $\Pi \leq \bar y \leq 1$ together with $Z^{n-1} \leq 2$ gives $0 \leq \mathcal V^*(w) \leq 2n$.

Section~\ref{sec:revenue} uses $\mathcal V^*(w)$ to approximate optimal expected revenue under $\widetilde F_w$, while Section~\ref{sec:mechanism} approximates the allocations and payments of any optimal mechanism under $\widetilde F_w$ at individual base profiles, including rare ones. To state both guarantees, set
\[
  \kappa_0 = H(1 - \pi)^{-N}, \qquad \kappa_1 = \frac{Z^{n-1}}{m\tau}, \qquad \omega = z^{500N}, \qquad \delta = z^{2N}.
\]

\begin{theorem}[From markets to capacity tables]\label{thm:bridge}
Fix the dimensions in \eqref{eq:dimensions}, $K \geq 3$, and $w \in \mathcal I_w$. For any binary grid satisfying \eqref{eq:grid}, the distribution $\widetilde F_w$ has exactly $K$ support points in $(0, 1]$, every support point and probability has a finite binary expansion, and the following hold:
\begin{enumerate}[label=\arabic*.,leftmargin=1.9em,topsep=4pt,itemsep=4pt,parsep=0pt]
\item If $|\widehat R - \mathrm{OPT}(\widetilde F_w; n, m)| \leq \omega$, then
\begin{equation}\label{eq:bridge-value}
  \bigl|\kappa_1(\kappa_0 \widehat R - \rho N) - \mathcal V^*(w)\bigr| \leq \delta.
\end{equation}
\item For every exact optimal mechanism $M$ under $\widetilde F_w$, there exists a feasible capacity table $\mathcal Y$ with $\mathcal V(\mathcal Y) \geq \mathcal V^*(w) - \delta$ such that, simultaneously for every base profile $\symbfit{v}$, buyer $i \in [n]$, and item $j \in [m]$,
\begin{equation}\label{eq:bridge-point}
  \bigl|x^{\mathcal Y}_{ij}(\symbfit{v}) - x^M_{ij}(\symbfit{v})\bigr| \leq \delta, \qquad \bigl|s^{\mathcal Y}_i(\symbfit{v}) - H s^M_i(\symbfit{v})\bigr| \leq \delta,
\end{equation}
where $M$ is evaluated at the corresponding rounded base support points of $\widetilde F_w$ and $s^{\mathcal Y}_i(\symbfit{v})$ is in the unscaled base units of \eqref{eq:menu}.
\end{enumerate}
\end{theorem}

The proof of Theorem~\ref{thm:bridge} proceeds from base menus to the rounded $K$-point market across Appendices~\ref{app:base-repair} through~\ref{app:bridge}. Appendix~\ref{app:base-repair} works on base reports under $F_0$: a dual flow on downward-adjacent IC constraints separates critical-layer rationing from all other revenue losses. We extend \eqref{eq:menu} linearly to each menu's provisional capacities and all-high utility, bounding allocation and utility errors through those remaining losses. Mixing the entire provisional table with one interior feasible table then restores \eqref{eq:region} and supply simultaneously.

Appendix~\ref{app:third-grid} incorporates the third value $H$ by restricting and extending three-point mechanisms to match the capacity cost $\rho$. It then adds the extra support points and rounds the prior to a binary grid, with each step shifting expected revenue by at most $\omega$. In the rounding step, a quadratic perturbation restores DSIC and ex-post IR while shifting each allocation and payment at matching labels by at most $\omega$. Appendix~\ref{app:bridge} exhibits the uniform grid exponent $\beta_g = O(N^3 + \log K)$ and combines all error bounds to establish \eqref{eq:bridge-value} and \eqref{eq:bridge-point}.

\section{Records and Pointwise Stability}\label{sec:stability}

Theorem~\ref{thm:bridge} reduces both optimal revenue and the base-report outcomes of any optimal mechanism to the capacity linear program \eqref{eq:capacity-lp}. In Section~\ref{sec:decomposition}, raising $m - 1$ capacities of a single menu by $d$ at maximum all-high utility increased normalized menu profit by $\theta d$. In an $n$-buyer market, however, a buyer who submits a selective report may claim that extra capacity on items whose supply is already tight and force other buyers' menus to cut back. Throughout this section, we fix the parameters of Section~\ref{sec:bridge} and compare feasible menus in \eqref{eq:capacity-lp} against an idealized equal-capacity rule to quantify this supply trade-off.

\subsection{Averaging over Bundle Reports}\label{sec:records}

In any menu from Lemma~\ref{lem:menu}, all reports in $B$ receive the same allocation and price, yet a bundle buyer's specific report can still change her opponents' menus. Because the allocations, utilities, and payments in Lemma~\ref{lem:menu} are linear in $(\symbfit{y}, \eta)$, we can average opponents' menus over all bundle reports in $B$ while holding every selective report fixed. For a base profile $\symbfit{v}$ with low sets $L_1, \dots, L_n$, define its \emph{record} by
\[
  S(\symbfit{v}) = \bigl\{(i, L_i) : i \in [n],\; |L_i| \geq r\bigr\},
\]
so a record $S$ is any set of pairs $(i, L_i)$ with distinct buyer indices $i \in [n]$ and selective low sets $|L_i| \geq r$. We write $i \in S$ when buyer $i$ appears in $S$, and write $S - i$ for the record obtained by deleting $(i, L_i)$. That deletion corresponds to buyer $i$ switching her report into $B$ while all $n$ buyers remain in the market.

For each record $S$, set
\[
  n_B(S) = n - |S|, \qquad \ell(S) = \sum_{i \in S} |L_i|, \qquad \mu(S) = Z_B^{n_B(S)} z^{\ell(S)}.
\]
Here $n_B(S)$ is the number of bundle buyers at $S$, $\ell(S)$ is the total number of low items reported by selective buyers in $S$, and $\mu(S) / Z^n$ is the probability of the event $S(\symbfit{v}) = S$ under $F_0$. Retaining buyer indices in $S$ distinguishes two selective buyers even when their low sets coincide. In Section~\ref{sec:mechanism}, it also lets us modify the menu at one chosen record without altering its buyer relabelings.

Following \citet[Section~5.2]{LLW26}, we average feasible menus across buyer permutations and condition on $S(\symbfit{v}) = S$. In a feasible capacity table $\mathcal Y$, write $\mathcal Y_i(\symbfit{v}_{-i}) = (\symbfit{y}_i(\symbfit{v}_{-i}), \eta_i(\symbfit{v}_{-i}))$ for buyer $i$'s entry at $\symbfit{v}_{-i}$. Draw a buyer permutation $\lambda$ uniformly at random and independently of $\symbfit{v}$, and define $\lambda\symbfit{v}$ by $(\lambda\symbfit{v})_{\lambda i} = \symbfit{v}_i$. Conditional on $S(\symbfit{v}) = S$, each unrecorded buyer $k \notin S$ independently draws $L_k \in B$ with probability $z^{|L_k|} / Z_B$. For any $k \notin S$, define
\begin{equation}\label{eq:record-average}
  \bigl(\symbfit{y}(S), \eta(S)\bigr) = \mathbb E_{\lambda,\, \symbfit{v} \mid S}\Bigl[\mathcal Y_{\lambda k}\bigl((\lambda\symbfit{v})_{-\lambda k}\bigr)\Bigr],
\end{equation}
which does not depend on the choice of $k \notin S$, and set $(\symbfit{y}(S), \eta(S)) = (\symbf{0}, 0)$ when $n_B(S) = 0$. Any collection of pairs $(\symbfit{y}(S), \eta(S))$ indexed by records $S$ is called a \emph{record table}, and we write $\Pi(S) = \Pi(\symbfit{y}(S), \eta(S))$.

Consider a selective buyer $i \in S$. Switching her own report from $L_i$ into $B$ leaves her opponents' reports unchanged, so conditional on $S(\symbfit{v}) = S$ she faces the same distribution of opponent profiles as an unrecorded buyer faces at $S - i$. Her average menu parameters at $S$ therefore equal $(\symbfit{y}(S - i), \eta(S - i))$. By linearity in Lemma~\ref{lem:menu}, her conditional mean allocation on item $j$ is $x_j(L_i; \symbfit{y}(S - i), \eta(S - i))$, whereas each of the $n_B(S)$ bundle buyers receives conditional mean allocation $y_j(S)$.

\begin{lemma}[Equivalence with record tables]\label{lem:records}
For every feasible capacity table $\mathcal Y$, the record table defined by \eqref{eq:record-average} satisfies \eqref{eq:region} at every record $S$, satisfies the supply constraint
\begin{equation}\label{eq:record-supply}
  n_B(S)y_j(S) + \sum_{i \in S} x_j\bigl(L_i; \symbfit{y}(S - i), \eta(S - i)\bigr) \leq 1 \qquad \text{for all } j \in [m] \text{ and all records } S,
\end{equation}
and satisfies
\begin{equation}\label{eq:record-objective}
  Z_B \mathcal V(\mathcal Y) = \sum_S \mu(S) n_B(S) \Pi(S).
\end{equation}
Conversely, every record table satisfying \eqref{eq:region} and \eqref{eq:record-supply} at all records induces a feasible capacity table $\mathcal Y$ satisfying \eqref{eq:record-objective}, even when its entries depend on buyer labels.
\end{lemma}

We call a record table \emph{feasible} if it satisfies \eqref{eq:region} and \eqref{eq:record-supply} at every record $S$. The factor $Z_B$ on the left-hand side of \eqref{eq:record-objective} arises because each menu $\mathcal Y_i(\symbfit{v}_{-i})$ in \eqref{eq:capacity-lp} can be paired with every bundle report $L_i \in B$ of buyer $i$, whose relative weights $z^{|L_i|}$ sum to $Z_B$. Appendix~\ref{app:stability} gives the full proof.

\subsection{Common Shares and Pointwise Stability}\label{sec:pointwise-stability}

To analyze feasible record tables, we compare them on a downward-closed family of records against the idealized equal-capacity rule from Section~\ref{sec:overview}. Fix a nonempty family $\mathcal F$ of records such that $n_B(S) > 0$ for every $S \in \mathcal F$ and $S - i \in \mathcal F$ whenever $S \in \mathcal F$ and $i \in S$. Under an equal-capacity menu $(W\symbf{1}, rW)$, equation \eqref{eq:score} gives normalized profit $\Pi(W\symbf{1}, rW) = W$ and equation \eqref{eq:menu} allocates $a_j(L)W$ on item $j$. Thus a selective buyer takes $W$ on every item when $|L| = r$, whereas she takes $W$ only on her high items when $|L| > r$.

At record $S$, selective buyer $i \in S$ faces the equal-capacity menu from $S - i$, and summing these demands across $i \in S$ gives the \emph{load} $L^j(S)$ on item $j$. Dividing the tightest remaining supply equally among the $n_B(S)$ bundle buyers then defines the \emph{common share} $W(S)$. Extending the two-item recursion of \citet[Section~5.4]{LLW26} to $m$ items, we start from $W(\varnothing) = 1/n$ and define, in increasing order of $|S|$ on $\mathcal F$,
\begin{equation}\label{eq:common-share}
  L^j(S) = \sum_{i \in S} a_j(L_i) W(S - i), \qquad W(S) = \frac{1 - \max_{j \in [m]} L^j(S)}{n_B(S)}.
\end{equation}
Write $J(S) = \arg\max_{j \in [m]} L^j(S)$ for the set of maximum-load items at $S$. Recursion \eqref{eq:common-share} is well-defined on every such family $\mathcal F$. Sections~\ref{sec:revenue} and~\ref{sec:mechanism} verify $W(S) \geq 0$ for all $S \in \mathcal F$ in their respective applications, which implies $L^j(S) \geq 0$, $W(S) \leq 1 / n_B(S)$, and exact supply exhaustion on every item in $J(S)$.

Fix now an arbitrary feasible record table, and at each $S \in \mathcal F$ extract $y_0(S)$, $d(S)$, $j_*(S)$, and $\chi(S)$ via Lemma~\ref{lem:decomp}, breaking ties in $j_*(S)$ by a fixed item order. Suppose selective demands at $S$ stayed at $L^j(S)$ while each bundle buyer started from $W(S)$ on every item and tried to raise all items except $j_*(S)$ equally. Under the equal-capacity rule, item $j$ has $\max_k L^k(S) - L^j(S)$ units of leftover supply, so the tightest item outside $\{j_*(S)\}$ caps how much of $d(S)$ can fit per bundle buyer. We call that feasible portion the \emph{retained increment}
\begin{equation}\label{eq:retained}
  \widehat d(S) = \min\left\{d(S),\; \frac{\max_{j \in [m]} L^j(S) - \max_{j \neq j_*(S)} L^j(S)}{n_B(S)}\right\}.
\end{equation}
Because $d(S) \geq 0$ and $\max_j L^j(S) \geq \max_{j \neq j_*(S)} L^j(S)$, we always have $0 \leq \widehat d(S) \leq d(S)$, and $\widehat d(S) > 0$ is possible only when $J(S) = \{j_*(S)\}$ is a singleton.

Retained increments at smaller records $S - i$, however, create extra selective demand at $S$ itself. If each record $S - i$ used the two-level menu with minimum capacity $W(S - i)$ on item $j_*(S - i)$ and increment $\widehat d(S - i)$, equation \eqref{eq:beta} shows that selective buyer $i$ would claim $\beta_j^{j_*(S-i)}(L_i)\widehat d(S - i)$ extra units on item $j$. On the maximum-load items $j \in J(S)$, where the equal-capacity rule already leaves zero slack, the worst crowding-out load generated by these increments is
\begin{equation}\label{eq:crowding}
  c(S) = \max_{j \in J(S)} \sum_{i \in S} \beta_j^{j_*(S-i)}(L_i)\,\widehat d(S - i).
\end{equation}
To accommodate $c(S)$ on that tightest item, the $n_B(S)$ bundle buyers must collectively give up at least $c(S)$ units of minimum capacity relative to $W(S)$, unless the menus at $S - i$ deviate from those two-level allocations.

To formalize this accounting at each $S \in \mathcal F$, compare $\Pi(S)$ against the two-level profit $W(S) + \theta\widehat d(S)$ and collect the menu deviations into $e(S)$ and $E(S)$:
\begin{equation}\label{eq:record-gaps}
  \begin{aligned}
  \Delta_\Pi(S) &= n_B(S)\bigl[W(S) + \theta\widehat d(S) - \Pi(S)\bigr], \\
  e(S) &= \bigl|W(S) - y_0(S)\bigr| + d(S) - \widehat d(S) + \chi(S), \\
  E(S) &= \sum_{i \in S} e(S - i).
  \end{aligned}
\end{equation}
The profit difference $\Delta_\Pi(S)$ can be negative when selective buyers consume less supply at $S$ than under the two-level menus at $S - i$. Even then, any resulting supply saving on an item is at most the cumulative deviation $E(S)$. Applying the supply constraint \eqref{eq:record-supply} first on an item in $J(S)$ attaining $c(S)$ and then on a highest-load item outside $\{j_*(S)\}$ yields our pointwise stability theorem.

\begin{theorem}[Pointwise record stability]\label{thm:stability}
For every family $\mathcal F$ as above, every feasible record table, and every $S \in \mathcal F$,
\begin{equation}\label{eq:stability}
  \Delta_\Pi(S) + E(S) \geq (1 - \theta)c(S), \qquad n_B(S)e(S) \leq 2m\bigl[\Delta_\Pi(S) + E(S)\bigr] + E(S).
\end{equation}
\end{theorem}

\noindent \textbf{Proof.} Fix $S \in \mathcal F$, suppress the argument $S$ on quantities at $S$, and set $U = n_B(W - y_0) + E$. For each $i \in S$, because $a_j(L_i), \beta_j^{j_*(S-i)}(L_i) \in \{0, 1\}$ and $0 \leq \widehat d(S - i) \leq d(S - i)$, inequality \eqref{eq:load} at $S - i$ implies
\[
  x_j\bigl(L_i; \symbfit{y}(S - i), \eta(S - i)\bigr) \geq a_j(L_i)W(S - i) + \beta_j^{j_*(S-i)}(L_i)\widehat d(S - i) - e(S - i).
\]
Meanwhile, each bundle buyer at $S$ receives $y_j \geq y_0 + \symbf{1}_{\{j \neq j_*\}}d$ on item $j$. Substituting both lower bounds into \eqref{eq:record-supply} and using $n_B W = 1 - \max_k L^k$ gives, for every $j \in [m]$,
\begin{equation}\label{eq:stability-supply}
  n_B\symbf{1}_{\{j \neq j_*\}}d + \sum_{i \in S} \beta_j^{j_*(S-i)}(L_i)\widehat d(S - i) \leq \max_{k \in [m]} L^k - L^j + U.
\end{equation}
For any $j \in J(S)$, we have $\max_k L^k - L^j = 0$, so maximizing \eqref{eq:stability-supply} over $j \in J(S)$ yields $U \geq c \geq 0$. Choosing $j \neq j_*$ to maximize $L^j$, dropping the nonnegative sum in \eqref{eq:stability-supply}, and combining with $U \geq 0$ and \eqref{eq:retained} gives
\[
  U \geq \max\bigl\{0,\; n_B d - \max_{k \in [m]} L^k + \max_{j \neq j_*} L^j\bigr\} = n_B(d - \widehat d).
\]
By the profit decomposition \eqref{eq:penalty}, $\Pi \leq y_0 + \theta d - \chi / (2m)$, so
\[
  \Delta_\Pi + E \geq U - \theta n_B(d - \widehat d) + \frac{n_B \chi}{2m} \geq (1 - \theta)U + \frac{n_B \chi}{2m}.
\]
Because $U \geq c$ and $\chi \geq 0$, the first inequality in \eqref{eq:stability} follows. Moreover, $n_B|W - y_0| = |U - E| \leq U + E$, so $n_B e \leq 2U + n_B\chi + E$. Multiplying the previous display by $2m$ and using $2m(1 - \theta) \geq 2$ gives the second inequality in \eqref{eq:stability}. \qed

Theorem~\ref{thm:stability} yields two corollaries corresponding to the two panels of Figure~\ref{fig:supply} in Section~\ref{sec:overview}. First, for any function $g$ on $\mathcal F$, write $\langle g \rangle = \sum_{S \in \mathcal F} \mu(S)g(S)$ for its weighted sum in the record objective \eqref{eq:record-objective}.

\begin{corollary}[Global revenue upper bound]\label{cor:rev-upper}
For every family $\mathcal F$ as above, every feasible record table satisfies
\begin{equation}\label{eq:revenue-upper}
  \langle n_B \Pi \rangle \leq \langle n_B W \rangle + \theta\langle n_B \widehat d \rangle - (1 - 2z)\langle c \rangle.
\end{equation}
\end{corollary}

In $\langle E \rangle$, a deviation $e(P)$ appears only at extensions $S = P \cup \{(i, L)\}$ where an unrecorded buyer $i \notin P$ submits a selective report $|L| \geq r$. Because selective reports have total weight $(Z - Z_B)/Z_B \leq 2^m z^r$ per available buyer relative to $B$, the second inequality of \eqref{eq:stability} contracts $\langle E \rangle$ to at most $z\langle \Delta_\Pi + E \rangle$, so the first inequality of \eqref{eq:stability} absorbs $\langle E \rangle$. Appendix~\ref{app:stability} gives the calculation, and Section~\ref{sec:revenue} uses \eqref{eq:revenue-upper} to weigh $\theta\langle n_B \widehat d \rangle$ against $(1 - 2z)\langle c \rangle$ by grouping extensions and sharing costs across \hyperref[lem:completions]{regular completions}.

\begin{corollary}[Tied maximum loads]\label{cor:multi-tie}
If $S \in \mathcal F$ satisfies $|J(S)| \geq 2$, then $\widehat d(S) = 0$ and
\begin{equation}\label{eq:tied-loads}
  \max_{j \in [m]} \bigl|y_j(S) - W(S)\bigr| \leq e(S) \leq 2m\bigl[W(S) - \Pi(S)\bigr] + \frac{2m + 1}{n_B(S)}E(S).
\end{equation}
\end{corollary}

\noindent \textbf{Proof.} Because $|J(S)| \geq 2$, at least one item $j \neq j_*(S)$ attains $\max_k L^k(S)$, so \eqref{eq:retained} gives $\widehat d(S) = 0$. By Lemma~\ref{lem:decomp}, every item $j \in [m]$ satisfies $0 \leq y_j(S) - y_0(S) \leq d(S) + E_y(S) \leq d(S) + \chi(S)$, and adding $|y_0(S) - W(S)|$ yields $|y_j(S) - W(S)| \leq e(S)$. Substituting $\widehat d(S) = 0$ into the second inequality of \eqref{eq:stability} and dividing by $n_B(S)$ gives the second bound in \eqref{eq:tied-loads}. \qed

In Section~\ref{sec:mechanism}, duplicating every item ensures $|J(S)| \geq 2$ across all relevant records, while a local replacement of menus bounds $W(S) - \Pi(S)$ from above so that \eqref{eq:tied-loads} bounds $e(S)$ inductively from $S = \varnothing$ upward.

\section{Hardness of Optimal Expected Revenue}\label{sec:revenue}

In optimal revenue computation, we never query an individual report profile; instead, we vary the prior parameter $w$ in $\widetilde F_w$ and query optimal expected revenue twice. Theorem~\ref{thm:bridge} reduces optimal revenue under $\widetilde F_w$ to the capacity optimum $\mathcal V^*(w)$, and Corollary~\ref{cor:rev-upper} bounds record-table profit by comparing $\theta\langle n_B \widehat d \rangle$ against $(1 - 2z)\langle c \rangle$. In Figure~\ref{fig:profiles} of Section~\ref{sec:overview}, four selective buyers form a four-cycle in Profile A and two disjoint double edges in Profile B. Both profiles save the smallest of four capacity increments. Yet each three-buyer menu spreads its net cost over four regular completions in Profile A versus three in Profile B, keeping capacity raises profitable to larger $w$ on Profile A. In this section, we approximate the $w$-dependent part of $\mathcal V^*(w)$ by a piecewise-linear function determined by these completion counts, and recover $\mathrm{PM}(\overline D)$ from two revenue queries.

\subsection{Regular Multigraphs from Selective Reports}\label{sec:multigraph-class}

Because the low value has tiny probability ratio $z$, each additional low item in a selective report multiplies $\mu(S)$ by $z$, so records with large $\ell(S)$ contribute negligibly to expected revenue. To set our truncation cutoff for Corollary~\ref{cor:rev-upper}, we extend the regular pattern of Figure~\ref{fig:profiles} from four selective buyers to $h$ selective buyers. In that pattern, each of the $h$ buyers is the sole selective low reporter on one item, and every remaining item has two selective low reporters. Since $m = h(r + 2)/2$ in \eqref{eq:dimensions}, this pattern uses $\ell_*$ low reports in total, where we set
\[
  \ell_* = h + 2(m - h) = 2m - h = h(r + 1), \qquad \mathcal F = \bigl\{S : \ell(S) \leq \ell_*\bigr\}.
\]
Deleting a selective buyer decreases $\ell(S)$, so $\mathcal F$ is closed under deletion. Because each selective buyer reports at least $r$ low items and $r > h$, the bound $\ell_* < (h + 1)r$ implies $|S| \leq h$ and $n_B(S) \geq n - h > 0$ for every $S \in \mathcal F$. Throughout Section~\ref{sec:revenue}, $\langle \cdot \rangle$ denotes the weighted sum over $\mathcal F$.

Under the equal-capacity rule \eqref{eq:common-share}, a selective buyer on the critical layer $|L_i| = r$ still takes $W(S - i)$ on every item, whereas a buyer with $|L_i| > r$ receives zero on her low items. To identify the tightest items in $J(S)$, we record the selective buyers who receive zero on item $j$:
\[
  I_j(S) = \bigl\{i \in S : a_j(L_i) = 0\bigr\} = \bigl\{i \in S : |L_i| > r,\; j \in L_i\bigr\}.
\]
By \eqref{eq:common-share}, item $j$ has load $L^j(S) = \sum_{i \in S} W(S - i) - \sum_{i \in I_j(S)} W(S - i)$, so the tightest items are those where $I_j(S)$ omits the smallest total share.

\begin{lemma}[Tightest items and slack]\label{lem:bottleneck}
For every $S \in \mathcal F$, the common share satisfies $4/(5n) \leq W(S) \leq 1/n_B(S) \leq 6/(5n)$. If $I_j(S) = \varnothing$ for some $j \in [m]$, then $W(S) = 1/n$ and $J(S) = \{j \in [m] : I_j(S) = \varnothing\}$. Otherwise, $J(S) = \{j \in [m] : |I_j(S)| = 1\}$ and $|J(S)| \geq h$. In both cases, every item $j \notin J(S)$ has unused supply $\max_{k \in [m]} L^k(S) - L^j(S) \geq 3/(5n)$ under the equal-capacity rule.
\end{lemma}

Lemma~\ref{lem:bottleneck} shows why supply savings pick out regular multigraphs, and Appendix~\ref{app:completions} gives its proof. Suppose every $I_j(S)$ is nonempty, and let $b_1 = |J(S)|$ count the singleton sets $|I_j(S)| = 1$. Every other item has $|I_j(S)| \geq 2$, so summing over all $m$ items gives $2m - b_1 \leq \sum_{j=1}^m |I_j(S)| \leq \ell(S) \leq \ell_* = 2m - h$, which implies $b_1 \geq h$. If two items share the same singleton $I_{j_1}(S) = I_{j_2}(S) = \{i\}$, switching buyer $i$ into $B$ leaves both sets empty at $S - i$. Lemma~\ref{lem:bottleneck} then gives $|J(S - i)| \geq 2$, and Corollary~\ref{cor:multi-tie} forces $\widehat d(S - i) = 0$. For all buyers $i \in S$ to permit $\widehat d(S - i) > 0$, each buyer in $S$ can appear in at most one singleton, forcing
\[
  h \leq b_1 \leq |S| \leq h.
\]
Thus $|S| = b_1 = h$, and each buyer $i \in S$ appears in a unique singleton $I_j(S) = \{i\}$ and satisfies $|L_i| \geq r + 1$. Because $\sum_{i \in S} |L_i| = \ell(S) \leq h(r + 1)$, every buyer $i \in S$ must report $r + 1$ low items. Equality in $2m - b_1 = \sum_{j=1}^m |I_j(S)| = \ell_*$ then forces $|I_j(S)| = 2$ on all remaining $m - h$ items.

Let $\mathcal R \subseteq \mathcal F$ denote the set of records satisfying this equality pattern. Each $S \in \mathcal R$ defines a multigraph $G(S)$ whose vertex set is the $h$-element set of selective buyers $V(S) = \{i \in [n] : i \in S\}$. For each $i \in S$, we call the unique item $j$ with $I_j(S) = \{i\}$ buyer $i$'s \emph{vertex item}, and each of the $m - h$ items with $I_j(S) = \{i, k\}$ forms an edge between $i$ and $k$. Because each $i \in S$ reports $r + 1$ low items consisting of her vertex item and $r$ two-buyer items, $G(S)$ is a loopless $r$-regular multigraph on $V(S)$. Conversely, fix any $h$-element buyer set $V \subseteq [n]$ and any loopless $r$-regular multigraph $G$ on $V$ with edge multiplicities $g_{ik}$ for $\{i, k\} \subseteq V$. Partitioning the $m$ item labels into the $h$ ordered vertex items and unordered edge sets of sizes $g_{ik}$ produces
\begin{equation}\label{eq:item-multiplicity}
  C_G = \frac{m!}{\prod_{\{i, k\} \subseteq V} g_{ik}!}
\end{equation}
distinct records $S \in \mathcal R$ with $G(S) = G$.

\subsection{Regular Completions and Piecewise-Linear Profit}\label{sec:amortization}

For $S \in \mathcal R$, write $d'_i = \widehat d(S - i)$ for $i \in S$ and $d_* = \min_{i \in S} d'_i$. Under the two-level menus in \eqref{eq:crowding}, on buyer $i$'s vertex item every selective buyer $k \in S \mathbin{\backslash} \{i\}$ reports high and claims $d'_k$, whereas buyer $i$ reports low with $|L_i| = r + 1 > r$ and claims zero. Maximizing this added demand across the $h$ vertex items in $J(S)$ gives $\sum_{k \in S} d'_k - d_*$, so the seller saves the smallest increment $d_*$. More generally, Appendix~\ref{app:completions} proves that every $S \in \mathcal F$ satisfies
\begin{equation}\label{eq:load-saving}
  c(S) = \begin{cases}
  0, & I_j(S) = \varnothing \text{ for some } j \in [m], \\
  \displaystyle\sum_{i \in S} \widehat d(S - i), & I_j(S) \neq \varnothing \text{ for all } j \in [m],\ S \notin \mathcal R, \\
  \displaystyle\sum_{i \in S} \widehat d(S - i) - d_*, & S \in \mathcal R.
  \end{cases}
\end{equation}
Moreover, when $S \in \mathcal R$ and $P = S - i$, deleting buyer $i$'s report of size $r + 1$ leaves her vertex item as the unique item with $I_j(P) = \varnothing$, while the next highest load at $P$ is $1/n$ lower. Dividing that $1/n$ slack equally among the $n_B(P) = n - h + 1$ bundle buyers in \eqref{eq:retained} caps every $d'_i$ at the same bound $V$:
\begin{equation}\label{eq:increment-cap}
  \ell(P) = \ell_0 = (h - 1)(r + 1), \qquad d'_i \leq V = \frac{1}{n(n - h + 1)}.
\end{equation}
To compare the saving $d_*$ against the profit from raising capacities, we group the terms $\widehat d(S - i)$ in \eqref{eq:load-saving} by the smaller record $P = S - i$ whose menu supplies $\widehat d(P)$. Whenever $\widehat d(P) > 0$, equation \eqref{eq:retained} and Lemma~\ref{lem:bottleneck} imply that a single item $j_*(P)$ satisfies $I_{j_*(P)}(P) = \varnothing$. Among extensions $S = P \cup \{(i', L)\} \in \mathcal F$ with $i' \notin P$, every $I_j(S)$ is nonempty if and only if $j_*(P) \in L$ and $|L| \geq r + 1$. At $\ell(P) = \ell_0$, the cutoff $\ell_* = \ell_0 + r + 1$ allows only $|L| = r + 1$, giving $C_r = \binom{m - 1}{r}$ such low sets per buyer $i' \notin P$, each of weight $b_0 = z^{r + 1} / Z_B$ relative to $B$. Before counting savings on $\mathcal R$, each unit of $\widehat d(P)$ therefore displaces $C_r b_0$ in expected supply against its direct profit gain $\theta$, leaving by \eqref{eq:tuning} the net unit cost
\begin{equation}\label{eq:unit-cost}
  C_r b_0 - \theta = w b_0.
\end{equation}
Appendix~\ref{app:completions} proves the resulting sum inequality across all $\ell(P) \leq \ell_0$. Appendix~\ref{app:lp-w} absorbs the small correction $2z C_r b_0$ from the factor $1 - 2z$ in \eqref{eq:revenue-upper} into the error term of Theorem~\ref{thm:lp-w}.

Given a record $P$ with $|P| = h - 1$, a \emph{regular completion} of $P$ is an extension $P \cup \{(i', L)\} \in \mathcal R$ formed by an unrecorded buyer $i' \notin P$ and a selective report $L$. Suppose $P = S - i$ for some $S \in \mathcal R$ with multigraph $G = G(S)$. At $P$, buyer $i$'s vertex item has no selective low reporter. Each remaining buyer $k \in P$ is now the sole selective low reporter on $1 + g_{ik}$ items, consisting of her vertex item and the $g_{ik}$ former edges to $i$. To form a record in $\mathcal R$, buyer $i'$ must report $i$'s vertex item low and report every two-reporter item at $P$ high. Among each $k$'s $1 + g_{ik}$ single-reporter items, she must report one item high and the other $g_{ik}$ low so $k$ retains one vertex item. Just as in Figure~\ref{fig:profiles}, these independent choices multiply across $k \in P$.

\begin{lemma}[Regular completions]\label{lem:completions}
For any loopless $r$-regular multigraph $G$ on an $h$-element vertex set $V$ with edge multiplicities $g_{ik}$, define
\begin{equation}\label{eq:completion-counts}
  N_i(G) = \prod_{k \in V \mathbin{\backslash} \{i\}} (1 + g_{ik}) \quad \text{for } i \in V, \qquad \sigma(G) = \sum_{i \in V} \frac{1}{N_i(G)}.
\end{equation}
If $S \in \mathcal R$, $G = G(S)$, and $P = S - i$ for some $i \in S$, then for each unrecorded buyer $i' \notin P$ there are $N_i(G)$ low sets $L \subseteq [m]$ such that $P \cup \{(i', L)\} \in \mathcal R$. Every regular completion of $P$ induces a multigraph isomorphic to $G$ and therefore has the same value of $\sigma$.
\end{lemma}

Raising capacities in the menu at $P$ incurs net cost $w b_0 \mu(P) \widehat d(P)$ once for each unrecorded buyer label, yet that same menu participates in the joint supply saving of every regular completion of $P$. Whenever $P$ admits regular completions, we therefore divide $w b_0 \mu(P) \widehat d(P)$ equally among the regular completions of $P$ using each buyer label. Because $\mu(S) = b_0 \mu(S - i)$ for every $S \in \mathcal R$ and $i \in S$, record $S$ bears cost share $w \mu(S) d'_i / N_i(G)$ from $S - i$. Subtracting all $h$ cost shares from $\mu(S) d_*$, dividing by $\mu(S)$, and using $d'_i \geq d_*$ and $0 \leq d_* \leq V$ gives
\begin{equation}\label{eq:cost-sharing}
  d_* - w \sum_{i \in S} \frac{d'_i}{N_i(G)} \leq d_*\bigl[1 - w\sigma(G)\bigr] \leq V\bigl[1 - w\sigma(G)\bigr]_+.
\end{equation}
Lowering any $d'_i > d_*$ to $d_*$ preserves the saving $d_*$ and reduces the cost. Setting every $d'_i$ equal to $V$ when $w\sigma(G) < 1$ and to $0$ otherwise therefore attains both inequalities in \eqref{eq:cost-sharing}. Because Lemma~\ref{lem:completions} assigns the same $\sigma(G)$ to every regular completion of $P$, this choice $\widehat d(P) \in \{0, V\}$ is consistent across all records in $\mathcal R$ sharing $P$. Appendix~\ref{app:completions} proves Lemma~\ref{lem:completions} and the cost-sharing identity.

Choosing an $h$-element set of selective buyers from $[n]$ gives $\binom{n}{h}$ buyer sets, and every record $S \in \mathcal R$ has weight $\mu(S) = Z_B^{n - h} z^{\ell_*}$. Relabeling each $h$-element buyer set onto $[h]$ in increasing order, we sum \eqref{eq:cost-sharing} with the item-labeling counts $C_G$ in \eqref{eq:item-multiplicity} over all loopless $r$-regular multigraphs $G$ on $[h]$ and set
\begin{equation}\label{eq:graph-profit}
  \Gamma(w) = \sum_G C_G\bigl[1 - w\sigma(G)\bigr]_+, \qquad \Lambda = \binom{n}{h} Z_B^{n - h} z^{\ell_*} V, \qquad \mathcal V_0 = \langle n_B W \rangle.
\end{equation}
Here $\mathcal V_0$ is the equal-capacity contribution on $\mathcal F$, and neither $\mathcal V_0$ nor $\Lambda$ depends on $w$.

\begin{theorem}[Piecewise-linear approximation of optimal profit]\label{thm:lp-w}
For every $w \in \mathcal I_w$, the optimal value $\mathcal V^*(w)$ of \eqref{eq:capacity-lp} satisfies
\begin{equation}\label{eq:revenue-approx}
  0 \leq Z_B \mathcal V^*(w) - \mathcal V_0 - \Lambda\Gamma(w) \leq 3n Z_B\, 2^N z^{\ell_* + 1}.
\end{equation}
\end{theorem}

To prove the lower bound in \eqref{eq:revenue-approx}, we assign increment $d(P) = V$ around the unique tightest item $j_*(P)$ whenever $P$ admits a regular completion with $w\sigma(G) < 1$, and set $d(P) = 0$ otherwise. At each $S \in \mathcal F$, we lower the minimum capacity from $W(S)$ to $W(S) - c(S)/n_B(S)$ so that the $n_B(S)$ bundle buyers free the exact supply $c(S)$ needed on $J(S)$, while setting menus outside $\mathcal F$ to $(\symbf{0}, 0)$. When $d(S) = V$, the load gap in \eqref{eq:increment-cap} leaves at least $1/n$ on every raised item, covering the bundle buyers' combined increment $n_B(S)V = 1/n$. When $d(S) = 0$ on $\mathcal F$, only selective buyers add demand, at most $hV < 3/(5n)$ on each item outside $J(S)$ by Lemma~\ref{lem:bottleneck}. Appendix~\ref{app:lp-w} verifies supply at every record, shows that this table attains $Z_B \mathcal V = \mathcal V_0 + \Lambda\Gamma(w)$ exactly, and proves the upper bound in \eqref{eq:revenue-approx}.

\subsection{Counting Matchings from Two Revenue Queries}\label{sec:two-query}

In \eqref{eq:graph-profit}, each multigraph $G$ contributes a linear term that decreases with slope $-C_G \sigma(G)$ until $w = 1/\sigma(G)$ and vanishes for $w \geq 1/\sigma(G)$. Multigraphs sharing the same value of $\sigma(G)$ share the same kink $1/\sigma(G)$. From the graph $D$ of Section~\ref{sec:complement-pm}, we construct $r$ and a target rational $\sigma_*$ so that the total weight of multigraphs with $\sigma(G) = \sigma_*$ is a known multiple of $\mathrm{PM}(\overline D)$.

\begin{lemma}[Encoding perfect matchings in a reciprocal sum]\label{lem:reciprocal-encoding}
Given a subcubic simple graph $D$ on $[h_0]$ of even order $h_0 \geq 2$, one can compute in deterministic polynomial time an even integer $r > h$ satisfying \eqref{eq:dimensions}, a positive rational $\sigma_*$, and a positive integer $C$. Here $r$ is bounded by a polynomial in $h_0$, and for $h = 2h_0 + 3$ and $R = ((r + 1)!)^h$, we have $h 2^{-r} \leq \sigma_* \leq h$, $R\sigma_* \in \mathbb Z$, and
\begin{equation}\label{eq:matching-weight}
  \mathcal N = \sum_{G :\, \sigma(G) = \sigma_*} C_G = C\,\frac{h!}{2}\,\mathrm{PM}(\overline D).
\end{equation}
\end{lemma}

The encoding in Lemma~\ref{lem:reciprocal-encoding} uses the product $N_i(G) = \prod_{k \neq i} (1 + g_{ik})$ in \eqref{eq:completion-counts}, where an edge of multiplicity $q - 1$ contributes a factor $q$ at both endpoints. We assign a distinct odd prime $q_e$ to each edge $e \in E(D)$ and a much larger prime $p_i$ to each vertex $i \in [h_0]$. In our target multigraphs, each $p_i$ joins a vertex pair $(X_i, Y_i)$ at multiplicity $p_i - 1$, while three helper vertices $(H_1, H_2, H_3)$ absorb residual degrees. Meanwhile, the edge primes fix multiplicity $q_e - 1$ between $X_i$ and $X_k$ for every $e = ik \in E(D)$. That prescription saturates every vertex except for one remaining unit of degree at each $X_i$. Adding that unit along an edge $e \in E(D)$ would raise its multiplicity to $q_e$ and change that pair's factor from $q_e$ to $q_e + 1$. Those remaining unit edges must therefore pair $X_1, \dots, X_{h_0}$ along non-edges of $D$ and form a perfect matching of $\overline D$. Appendix~\ref{app:prime-encoding} proves via modular congruences and size bounds that $\sigma(G) = \sigma_*$ forces all prescribed multiplicities, while vertex labelings that can swap only $H_2$ and $H_3$ yield the factor $h!/2$.

Subtracting $\Gamma(w)$ at two points across $w_* = 1/\sigma_*$ still retains every multigraph with $\sigma(G) < \sigma_*$, whose term remains positive and linear across the query interval. As in Section~\ref{sec:overview}, we place $w_-$ and $w_+$ asymmetrically around $w_*$ so that $w_+ - w_-$ equals $T(w_* - w_-)$ for a large power of two $T$:
\begin{equation}\label{eq:revenue-points}
  T = 2^{4N^2}, \qquad w_- = \frac{1}{\sigma_*} - \frac{1}{T^2}, \qquad w_+ = w_- + \frac{1}{T}.
\end{equation}

\begin{proposition}[Counting from two revenue queries]\label{prop:rev-queries}
For every fixed $K \geq 3$, two revenue-oracle queries with tolerance $\omega$ on the markets $(\widetilde F_{w_-}, n, m)$ and $(\widetilde F_{w_+}, n, m)$ suffice to compute $\mathrm{PM}(\overline D)$ in deterministic polynomial time, and both queries are constructed from $D$ non-adaptively.
\end{proposition}

\noindent \textbf{Proof.} Every $N_i(G)$ is a product of at most $h - 1$ integers in $\{1, \dots, r + 1\}$ and therefore divides $(r + 1)!^{h - 1}$, which divides $R = ((r + 1)!)^h$. Moreover, $1 + g \leq 2^g$ and $\sum_{k \neq i} g_{ik} = r$ imply $1 \leq N_i(G) \leq 2^r$. Every $\sigma(G)$, like $\sigma_*$, thus lies in $[h 2^{-r}, h]$ and is an integer multiple of $1/R$. Since $m = h(r + 2)/2 > r + 1$, we have $\log_2 R \leq h(r + 1)\log_2(r + 1) \leq 2m^2 \leq N^2$. Any two distinct values $u, v \in [h 2^{-r}, h] \cap \frac{1}{R}\mathbb Z$ therefore satisfy
\[
  \left|\frac{1}{u} - \frac{1}{v}\right| = \frac{|u - v|}{uv} \geq \frac{1}{R h^2} > \frac{1}{T}.
\]
Because $1/h \leq w_* \leq 2^r / h$ and $1/T < 1/(2h)$, both $w_-$ and $w_+$ lie in $\mathcal I_w = [1/(2h), 2^{r + 1}/h]$, and $w_*$ is the only possible kink of $\Gamma$ in $[w_-, w_+]$.

Consequently, on $[w_-, w_+]$, a term $[1 - w\sigma(G)]_+$ decreases over the full length $1/T$ when $\sigma(G) < \sigma_*$, decreases only over $[w_-, w_*]$ of length $1/T^2$ when $\sigma(G) = \sigma_*$, and vanishes identically when $\sigma(G) > \sigma_*$. Multiplying $\Gamma(w_-) - \Gamma(w_+)$ by $R T^2$ yields the integer identity
\begin{equation}\label{eq:integer-difference}
  R T^2\bigl[\Gamma(w_-) - \Gamma(w_+)\bigr] = T \sum_{G :\, \sigma(G) < \sigma_*} C_G R\sigma(G) + R\sigma_* \mathcal N.
\end{equation}
For $[h]$ fixed, each of the $m$ items in a record of $\mathcal R$ specifies one vertex or one unordered pair, so $\sum_G C_G \leq (h + \binom{h}{2})^m \leq h^{2m}$. Since $(2m + 1)\log_2 h \leq N^2$, we have $0 \leq R\sigma_* \mathcal N \leq R h^{2m + 1} \leq 2^{2N^2} < T$, so $R\sigma_* \mathcal N$ is the remainder of \eqref{eq:integer-difference} modulo $T$.

Let $\widehat R(w_-)$ and $\widehat R(w_+)$ be the two oracle answers. Using the market parameters at each $w \in \{w_-, w_+\}$, set
\begin{equation}\label{eq:rescaled-revenue}
  Y(w) = Z_B \kappa_1(w)\bigl[\kappa_0(w)\widehat R(w) - \rho(w)N\bigr].
\end{equation}
By \eqref{eq:bridge-value} and \eqref{eq:revenue-approx}, $Y(w)$ approximates $\mathcal V_0 + \Lambda\Gamma(w)$ within $3n Z_B 2^N z^{\ell_* + 1} + Z_B \delta$, and $Y(w_-) - Y(w_+)$ cancels $\mathcal V_0$. Appendix~\ref{app:prime-encoding} verifies that multiplying this error by $2 R T^2 / \Lambda$ gives strictly less than $1/2$. Rounding to the nearest integer therefore recovers \eqref{eq:integer-difference}, and \eqref{eq:matching-weight} yields
\begin{equation}\label{eq:revenue-recovery}
  Z_{\mathrm{obs}} = \operatorname{round}\!\left(\frac{R T^2}{\Lambda}\bigl[Y(w_-) - Y(w_+)\bigr]\right), \qquad \mathrm{PM}(\overline D) = \frac{2\,(Z_{\mathrm{obs}} \bmod T)}{C\, h!\, R\sigma_*}.
\end{equation}
Lemma~\ref{lem:reciprocal-encoding} and Appendix~\ref{app:bridge} bound the dimensions and common grid exponent polynomially in $h_0$, and Appendix~\ref{app:prime-encoding} verifies polynomial running time for \eqref{eq:revenue-points}, \eqref{eq:rescaled-revenue}, and \eqref{eq:revenue-recovery}. \qed

\section{Hardness of Mechanism Evaluation}\label{sec:mechanism}

Unlike a revenue query, which averages over all report profiles, an allocation or payment query lets us choose each buyer's report item by item. One market $\widetilde F_w$ from Section~\ref{sec:bridge} therefore suffices: we encode $\mathrm{PM}(\overline D)$ into the common share of an all-high buyer at selected report profiles. Two obstacles from Section~\ref{sec:overview} then guide our proof. First, Section~\ref{sec:bounded-high} uses duplicate items to eliminate retained increments and a local menu comparison to keep each buyer's high-item allocations and each all-high buyer's rescaled expected payment close to her buyer-specific share. Even when the chosen optimal mechanism treats buyers asymmetrically, averaging a designated all-high buyer's share across buyer permutations approximates the common share to exponential accuracy. Second, Section~\ref{sec:set-family} collapses all $n!$ permutations to at most $n^{10}$ queries via three-version label swaps, and Section~\ref{sec:cancellation} compares two report families to recover $\mathrm{PM}(\overline D)$.

\subsection{Common Shares in an Optimal Mechanism}\label{sec:bounded-high}

In Section~\ref{sec:revenue}, each selective buyer in a regular record reported only $r + 1$ items low and reported all remaining items high. Here we reverse that report pattern so that each selective buyer reports more than $r$ items low and at most four selective buyers report any given item high. Limiting each item to four selective high reporters leaves enough supply to replace a menu locally even when one more buyer becomes selective. In addition, we duplicate every item to create the tied maximum loads illustrated in the right panel of Figure~\ref{fig:supply}.

For any buyer-labeled record $S$, let $A_j(S) = \{i \in S : j \notin L_i\}$ denote the list of selective buyers who report item $j$ high, and set $q_{\max}(S) = \max_{j \in [m]} |A_j(S)|$. Throughout Section~\ref{sec:mechanism}, let $\mathcal F$ be the family of all records $S$ satisfying
\begin{equation}\label{eq:sparse-lists}
  n_B(S) \geq 5, \qquad |L_i| > r \quad \text{for all } i \in S, \qquad q_{\max}(S) \leq 4, \qquad \forall j \in [m]\ \exists j' \neq j\ \ A_{j'}(S) = A_j(S).
\end{equation}
Every condition in \eqref{eq:sparse-lists} is preserved upon deleting any $i \in S$, so $\mathcal F$ is downward-closed and contains $\varnothing$. Because every $i \in S$ has $|L_i| > r$, equation \eqref{eq:menu} allocates full capacity on her high items and zero on her low items, so \eqref{eq:common-share} gives $L^j(S) = \sum_{i \in A_j(S)} W(S - i)$. Because each item has a duplicate with the identical list $A_{j'}(S) = A_j(S)$, every $S \in \mathcal F$ satisfies $|J(S)| \geq 2$, and Corollary~\ref{cor:multi-tie} gives $\widehat d(S) = 0$ throughout $\mathcal F$.

Fix a market $\widetilde F_w$ from Section~\ref{sec:bridge} with $w \in \mathcal I_w$, an exact optimal mechanism $M$ for $(\widetilde F_w, n, m)$, and a feasible capacity table $\mathcal Y$ supplied for $M$ by Theorem~\ref{thm:bridge}. Before averaging across permutations in \eqref{eq:record-average}, define buyer $i$'s \emph{buyer-specific share} at opponent base reports $\symbfit{v}_{-i}$ as her mean capacity in $\mathcal Y$:
\[
  Y_i(\symbfit{v}_{-i}) = \frac{1}{m}\sum_{j=1}^m y_{ij}(\symbfit{v}_{-i}).
\]
In Section~\ref{sec:bridge}, the unit-capacity all-high payment is $s^1_0 = mb - r\Delta = m + (m - r)\Delta$. Because an all-high buyer pays $s^1_0 W$ in the unscaled equal-capacity menu $(W\symbf{1}, rW)$, we define her rescaled expected payment under $\widetilde F_w$ as $H s^M_i(\symbfit{v}) / s^1_0$.

\begin{proposition}[Allocations and payments at selected profiles]\label{prop:mech-pointwise}
For every $S \in \mathcal F$, we have $0 < W(S) \leq 1/n_B(S)$, and every item $j \in J(S)$ satisfies $|A_j(S)| = q_{\max}(S)$. Set $\varepsilon = 2^{-92N}$. At every base profile $\symbfit{v}$ with $S(\symbfit{v}) = S$ in which every buyer $k \notin S$ reports all-high, $M$ satisfies
\begin{equation}\label{eq:mechanism-allocation}
  \begin{aligned}
  \bigl|x^M_{ij}(\symbfit{v}) - \symbf{1}_{\{j \notin L_i\}} Y_i(\symbfit{v}_{-i})\bigr| &\leq \varepsilon \qquad \text{for all } i \in [n] \text{ and } j \in [m], \\
  0 \leq 1 - \sum_{i=1}^n x^M_{ij}(\symbfit{v}) &\leq \varepsilon \qquad \text{for all } j \in J(S),
  \end{aligned}
\end{equation}
where $M$ is evaluated at the corresponding rounded support points of $\widetilde F_w$. Moreover, for every all-high buyer $i \notin S$ at $\symbfit{v}$ and a uniform buyer permutation $\lambda$,
\begin{equation}\label{eq:mechanism-payment}
  \left|\frac{H s^M_i(\symbfit{v})}{s^1_0} - Y_i(\symbfit{v}_{-i})\right| \leq \varepsilon, \qquad \Bigl|\mathbb E_\lambda\bigl[Y_{\lambda i}\bigl((\lambda\symbfit{v})_{-\lambda i}\bigr)\bigr] - W(S)\Bigr| \leq \varepsilon.
\end{equation}
\end{proposition}

Proposition~\ref{prop:mech-pointwise} combines two ideas, and Appendix~\ref{app:mech-pointwise} gives its proof. First, to bound $W(S) - \Pi(S)$ in Corollary~\ref{cor:multi-tie}, we test a local modification of the averaged record table at $S$. Hold selective allocations at $S$ fixed and replace the menu at $S$ by the equal-capacity menu dividing the tightest remaining supply among the $n_B(S)$ bundle buyers. At every direct extension $S + (i, L)$ with $|L| \geq r$, set the bundle menu to $(\symbf{0}, 0)$. At any such extension, bundle buyers receive zero, while at most four original selective buyers in $A_j(S)$ and the single new buyer $i$ receive positive allocations on item $j$. Because each of those at most five buyers receives at most $1/n_B(S)$ and $n_B(S) \geq 5$, total allocation on item $j$ is at most $5/n_B(S) \leq 1$. By \eqref{eq:extension-weight}, the direct extensions of $S$ have total weight $\mu(S)n_B(S)\xi$ with $\xi \leq 2^m z^r$, limiting the revenue lost by zeroing their menus. Near optimality $\mathcal V(\mathcal Y) \geq \mathcal V^*(w) - \delta$ then bounds $W(S) - \Pi(S)$, and \eqref{eq:tied-loads} controls $e(S)$ inductively from $S = \varnothing$ upward.

Second, that record-level bound controls the average menu in \eqref{eq:record-average}, whereas $M$ need not be symmetric. Both a menu's profit gap $\bar y - \Pi$ in \eqref{eq:gap} and the unused supply $1 - \sum_{i=1}^n x^{\mathcal Y}_{ij}$ on an item $j \in J(S)$ are nonnegative at every base profile. Let $\widetilde{\symbfit{v}}$ denote a random base profile drawn from $F_0$ independently across buyers and items. Conditional on $S(\widetilde{\symbfit{v}}) = S$, any specified buyer permutation paired with all $n_B(S)$ unrecorded buyers reporting all-high has probability $1/(n!\, Z_B^{n_B(S)}) \geq 1/(2n!)$. Because $z = 2^{-100N^2}$ makes the conditional expectation far smaller than $1/(2n!)$, nonnegativity on that atom keeps $\bar y - \Pi$ and unused supply on $J(S)$ exponentially small at every profile in Proposition~\ref{prop:mech-pointwise}. Individual shares $Y_i(\symbfit{v}_{-i})$ can still differ across buyers, and \eqref{eq:mechanism-payment} shows that the designated all-high buyer's share averaged over permutations lies within $\varepsilon$ of $W(S)$.

\subsection{Role Lists and Integer Recovery}\label{sec:set-family}

Set $g = h^2$, so $n = 4g + 11$ in \eqref{eq:dimensions}. As in Section~\ref{sec:overview}, we introduce a set $\mathcal A$ of $4g + 5$ selective \emph{roles}, partitioned into $g$ pairwise disjoint four-role groups together with two helper roles $\mathsf a_1, \mathsf a_2$ and three pairing roles $\mathsf c_1, \mathsf c_2, \mathsf c_3$. When one buyer occupies each role in $\mathcal A$, the remaining six buyers report all-high, and we designate one of those six all-high positions for oracle queries. Let $\mathcal C$ be any family of fewer than $n^2$ subsets of $\mathcal A$ such that every role in $\mathcal A$ belongs to some $C \in \mathcal C$. We require $|C| \leq 4$ for every $C \in \mathcal C$, with the four-element lists in $\mathcal C$ given precisely by the $g$ four-role groups.

For any role subset $S \subseteq \mathcal A$, write $S - a = S \mathbin{\backslash} \{a\}$, keep the roles in $S$ selective, and switch the roles in $\mathcal A \mathbin{\backslash} S$ to all-high. Our item construction below gives every $C \in \mathcal C$ an item pair whose selective high reporters match $C \cap S$, while every other item's selective high reporters lie inside $C \cap S$ for some $C \in \mathcal C$. Consequently, when distinct buyers occupy the active roles in $S$, the common share of the resulting buyer-labeled record depends only on $S$ and obeys the recursion
\begin{equation}\label{eq:role-share}
  W(\varnothing) = \frac{1}{n}, \qquad W(S) = \frac{1 - \max_{C \in \mathcal C} \sum_{a \in C \cap S} W(S - a)}{n - |S|}.
\end{equation}
For $j = |S|$, write $(n)_j = n! / (n - j)!$ and define $P(S) = (n)_{j + 1} W(S)$. Multiplying \eqref{eq:role-share} by $(n)_{j + 1} = (n - j)(n)_j$ converts \eqref{eq:role-share} into the integer recursion
\begin{equation}\label{eq:role-recursion}
  P(\varnothing) = 1, \qquad P(S) = (n)_j - \max_{C \in \mathcal C} \sum_{a \in C \cap S} P(S - a) \quad \text{for } S \neq \varnothing.
\end{equation}
By induction, every $P(S)$ is an integer, and because every child $S - a$ shares the same factor $(n)_j$, Proposition~\ref{prop:mech-pointwise} restricts the maximum in \eqref{eq:role-recursion} to lists $C \in \mathcal C$ maximizing $|C \cap S|$.

To compare buyer labels without exceeding four selective high reporters per item, we equip each role $a \in \mathcal A$ with three report versions $v \in \{0, 1, 2\}$. For each list $C \in \mathcal C$ and each map $\ell : C \to \{0, 1, 2\}$, we allocate two duplicate items in $[m]$. Version $v$ of role $a$ reports high on both items for $(C, \ell)$ whenever $a \in C$ and $\ell(a) = v$, and reports low on all other items, including unused items. Because $|\mathcal C| \leq n^2 - 1$ and $|C| \leq 4$, this uses at most $2 \cdot 3^4 (n^2 - 1) = 162(n^2 - 1) \leq m - 2$ items by \eqref{eq:dimensions}. Version $v$ of role $a$ matches one third of the maps on each list containing $a$, so it reports high on fewer than $m/3$ items and low on more than $2m/3 > r$ items. Suppose at most one buyer occupies each role in $S \subseteq \mathcal A$ using any chosen versions. One map $\ell$ on each $C \in \mathcal C$ then matches all active versions on $C \cap S$, so $W > 0$ in Proposition~\ref{prop:mech-pointwise} yields \eqref{eq:role-share} independently of buyer labels and versions.

We call a profile where one buyer occupies each role in $\mathcal A$ at version $0$ and the other six buyers report all-high a \emph{standard} profile; all oracle queries use standard profiles. In the proof of Proposition~\ref{prop:poly-readout}, we also form \emph{temporary} profiles where every role in $\mathcal A$ has one buyer and the designated buyer submits version $v' \neq v$ alongside a group member's version $v$. Because $v' \neq v$, those two buyers share no high item, leaving at most four selective high reporters per item and five all-high buyers. The records of both standard and temporary profiles therefore satisfy \eqref{eq:sparse-lists}, and remain in $\mathcal F$ after switching any subset of selective buyers to all-high.

\begin{lemma}[Ties among four-buyer lists]\label{lem:four-ties}
In every standard or temporary profile above, including after switching any subset of selective buyers to all-high, every item with four selective high reporters belongs to $J(S)$.
\end{lemma}

Proposition~\ref{prop:mech-pointwise} guarantees that some four-buyer item attains the maximum load whenever $q_{\max}(S) = 4$, and Lemma~\ref{lem:four-ties} strengthens this to all remaining four-buyer items simultaneously. Appendix~\ref{app:poly-readout} proves Lemma~\ref{lem:four-ties} by induction, expanding the loads of two disjoint four-buyer lists symmetrically by deleting one buyer from each.

\begin{proposition}[Integer recovery from polynomially many queries]\label{prop:poly-readout}
Given a market $(\widetilde F_w, n, m)$ from Section~\ref{sec:bridge} with $w \in \mathcal I_w$ and any list family $\mathcal C$ as above, one can compute $P(\mathcal A)$ in deterministic polynomial time from at most $n^{10}$ allocation-oracle queries on that market. The same holds using at most $n^{10}$ payment-oracle queries, in either case for any exact optimal mechanism selected by the oracle.
\end{proposition}

To collapse the $n!$ buyer permutations in \eqref{eq:mechanism-payment} to at most $n^{10}$ queries, fix the reports of all buyers except one four-role group member $k$ and the designated all-high buyer $i$. Write $Y_{k, i}(v)$ for buyer $i$'s buyer-specific share when buyer $k$ submits version $v$ of her group role and buyer $i$ reports all-high. Exchanging their labels and using version $v' \neq v$ gives $Y_{i, k}(v')$. When buyer $k$ submits version $v$ and buyer $i$ submits version $v'$, buyer $i$'s opponents are unchanged so her share remains $Y_{k, i}(v)$, while buyer $k$ faces the opponents defining $Y_{i, k}(v')$. Select two items for their four-role group that match the other three group members' versions and assign $v$ and $v'$, respectively, to the shared role:

\par\nobreak\smallskip\nobreak
\noindent\begin{minipage}{\linewidth}
\centering
\captionsetup{type=table,position=above,skip=4pt}
\caption{Reports on the two items used to exchange buyer labels.}\label{tab:version-swap}
\small
\renewcommand{\arraystretch}{1.15}
\setlength{\tabcolsep}{5pt}
\begin{tabularx}{\linewidth}{@{}lccZZ@{}}
\toprule
\textbf{Item} & \textbf{Buyer $k$} & \textbf{Buyer $i$} & \textbf{Other three group members} & \textbf{Remaining five all-high buyers} \\
\midrule
Matching $v$ & High & Low & High & High \\
Matching $v'$ & Low & High & High & High \\
\bottomrule
\end{tabularx}
\end{minipage}\par\smallskip

Every other buyer reports low on both items. By Lemma~\ref{lem:four-ties}, both items belong to $J(S)$ at this temporary profile, so \eqref{eq:mechanism-allocation} places both items' total allocations under $M$ in $[1 - \varepsilon, 1]$. Approximating each buyer's allocation via \eqref{eq:mechanism-allocation} and subtracting the two totals cancels the buyer-specific shares of the eight buyers who report both items high, giving $|Y_{k, i}(v) - Y_{i, k}(v')| \leq (2n + 1)\varepsilon$. Stepping around the odd version cycle
\begin{equation}\label{eq:role-cycle}
  Y_{k, i}(0) \longrightarrow Y_{i, k}(1) \longrightarrow Y_{k, i}(2) \longrightarrow Y_{i, k}(0)
\end{equation}
swaps $k$ and $i$ three times to exchange their labels while returning to version $0$, shifting the designated share by at most $3(2n + 1)\varepsilon$. Fix now the ordered labels of the five outside roles and the unordered five-label set in the other five all-high positions, forming $(n)_5 \binom{n - 5}{5} \leq n^{10}$ classes of equal size. Permuting those five all-high positions leaves the profile and designated buyer unchanged, while swaps through the designated position connect all assignments on the remaining $4g + 1$ positions. Because $|\mathcal A| = n - 6$ gives $P(\mathcal A) = (n!/5!)W(\mathcal A)$, averaging one allocation query or one rescaled expected payment query per class into $\widehat W$ recovers
\begin{equation}\label{eq:integer-recovery}
  P(\mathcal A) = \operatorname{round}\!\left(\frac{n!}{5!}\widehat W\right),
\end{equation}
as proved in Appendix~\ref{app:poly-readout}.

\subsection{Counting Matchings from Two Report Families}\label{sec:cancellation}

Each branch of recursion \eqref{eq:role-recursion} removes one role from a longest remaining list, and shrinking $g$ disjoint four-role groups to size at most $2$ removes at least $2g$ roles. Following Figure~\ref{fig:agreement} and Section~\ref{sec:overview}, we give $\mathcal C_0$ and $\mathcal C_1$ the same four-role and three-role lists so that stopping sets of size $2g$ encode perfect matchings. We then vary only the two-role lists so that all larger stopping sets contribute zero to $P_1(\mathcal A) - P_0(\mathcal A)$.

Specifically, apply Lemma~\ref{lem:deg3} to $\overline D$ itself to construct in polynomial time a simple graph $G_D$ on $k = h_0(2h_0 - 1)$ vertices of degrees between $1$ and $3$ satisfying $\mathrm{PM}(G_D) = \mathrm{PM}(\overline D)$. Since $h = 2h_0 + 3$, the group count $g = h^2$ is odd and satisfies $g > 2k + 2$. Assign one four-role group to each vertex $u \in V(G_D)$, designate one non-edge role $d_u$ in that group, and assign a distinct role $z_{uv}$ to each neighbor $v$, setting $Z_u = \{z_{uv} : uv \in E(G_D)\}$. The remaining $g - k$ four-role groups balance the clique sizes below. Both $\mathcal C_0$ and $\mathcal C_1$ contain all $g$ four-role groups and the three-role lists in Table~\ref{tab:triples}, padding shorter lists to size $3$ with $\mathsf a_1, \mathsf a_2$ in order and including both directions of every edge:

\par\nobreak\smallskip\nobreak
\noindent\begin{minipage}{\linewidth}
\centering
\captionsetup{type=table,position=above,skip=4pt}
\caption{Three-role lists enforcing edge selection and agreement after exactly \(2g\) removals.}\label{tab:triples}
\small
\renewcommand{\arraystretch}{1.15}
\setlength{\tabcolsep}{5pt}
\begin{tabularx}{\linewidth}{@{}L{.205\linewidth}L{.325\linewidth}Y@{}}
\toprule
\textbf{Index} & \textbf{List before padding} & \textbf{Effect when stopping at $2g$ removals} \\
\midrule
Vertex $u \in V(G_D)$ & $\{d_u, \mathsf a_1, \mathsf a_2\}$ & Force removal of $d_u$ \\
Vertex $u \in V(G_D)$ & $Z_u$ & Force selection of one incident edge at $u$ \\
Directed edge $u \to v$ & $\{z_{uv}\} \cup (Z_v \mathbin{\backslash} \{z_{vu}\})$ & Force $u$ to select $uv$ whenever $v$ selects $vu$ \\
\bottomrule
\end{tabularx}
\end{minipage}\par\smallskip

To define the two-role lists, place $(g - 1)/2$ whole four-role groups, including all $k$ vertex groups, together with both helpers $\mathsf a_1, \mathsf a_2$ into side $X$, and place the other $(g + 1)/2$ four-role groups into side $Y$. Distribute the three pairing roles $\mathsf c_1, \mathsf c_2, \mathsf c_3$ across $X$, $Y$, and the global set $U$ as in Table~\ref{tab:pairing-roles}. Then include every pair inside $X$, every pair inside $Y$, and every pair meeting $U$, with no pairs between $X$ and $Y$:

\par\nobreak\smallskip\nobreak
\noindent\begin{minipage}{\linewidth}
\centering
\captionsetup{type=table,position=above,skip=4pt}
\caption{Placement of the pairing roles in the two report families.}\label{tab:pairing-roles}
\small
\renewcommand{\arraystretch}{1.15}
\setlength{\tabcolsep}{5pt}
\begin{tabularx}{\linewidth}{@{}ZZZZ@{}}
\toprule
\textbf{Family} & \textbf{Added to $X$} & \textbf{Added to $Y$} & \textbf{Global roles $U$} \\
\midrule
$\mathcal C_0$ & $\varnothing$ & $\mathsf c_2, \mathsf c_3$ & $\mathsf c_1$ \\
$\mathcal C_1$ & $\mathsf c_2$ & $\varnothing$ & $\mathsf c_1, \mathsf c_3$ \\
\bottomrule
\end{tabularx}
\end{minipage}\par\smallskip

Finally, include all singleton subsets of $\mathcal A$ in both $\mathcal C_0$ and $\mathcal C_1$, keeping each distinct subset once. Before deduplication there are $2k + 2|E(G_D)| \leq 5k$ triples, so each family has at most $g + 5k + \binom{n}{2} + n < n^2$ lists and satisfies Section~\ref{sec:set-family}. Write $P_0$ and $P_1$ for the integer functions defined by \eqref{eq:role-recursion} for $\mathcal C_0$ and $\mathcal C_1$.

Track now the removal process starting from $I = \varnothing$. At each step, pick a list $C$ maximizing $|C \mathbin{\backslash} I|$ and add one member of $C \mathbin{\backslash} I$ to $I$, stopping at the \emph{two-buyer stage} once $|C \mathbin{\backslash} I| \leq 2$ for every list. Before stopping, $\mathcal C_0$ and $\mathcal C_1$ have the identical maximum-size remaining lists. The first $g$ steps remove one member from each group, and stopping removes at least two per group, so $|I| = 2g + t$ for some integer $t \geq 0$. Because no three-role list meets the $g - k$ non-vertex groups or $\{\mathsf c_1, \mathsf c_2, \mathsf c_3\}$, each non-vertex group loses two members and the pairing roles lose none. All $t$ extra removals therefore occur among the $k$ vertex groups and $\{\mathsf a_1, \mathsf a_2\}$ on side $X$, giving $0 \leq t \leq 2k + 2$.

When $t = 0$, every four-role group loses two members and both $\mathsf a_1$ and $\mathsf a_2$ remain outside $I$. The first two rows of Table~\ref{tab:triples} then force each vertex group $u \in V(G_D)$ to remove $d_u$ together with a single edge role in $Z_u$. Write $b_{uv} = \symbf{1}_{\{z_{uv} \in I\}}$, so $\sum_{w \sim u} b_{uw} = 1$. Shrinking the $u \to v$ list to size at most $2$ while $\mathsf a_1, \mathsf a_2 \notin I$ requires removing at least one non-helper member:
\[
  b_{uv} + \sum_{\substack{w \sim v \\ w \neq u}} b_{vw} = b_{uv} + (1 - b_{vu}) \geq 1.
\]
Thus $b_{uv} \geq b_{vu}$, and the reverse list $v \to u$ gives $b_{vu} \geq b_{uv}$, so $b_{uv} = b_{vu}$ for every $uv \in E(G_D)$ and $\{uv \in E(G_D) : b_{uv} = 1\}$ is a perfect matching of $G_D$. Let $\Omega$ consist of all size-$2g$ removal sets formed from a perfect matching of $G_D$ by picking $d_u$ and the matched edge role in each vertex group $u$, plus two roles per non-vertex group. For each prefix $I$, define
\begin{equation}\label{eq:compatible-removals}
  \nu(I) = 2^{[g - |I|]_+}\,\bigl|\{I^* \in \Omega : I \subseteq I^*\}\bigr|.
\end{equation}

\begin{lemma}[Counting compatible removals]\label{lem:measure}
The family $\Omega$ has size $|\Omega| = 6^{g - k}\mathrm{PM}(G_D)$. Every stopping prefix $I$ with $|I| = 2g + t$ satisfies $\nu(I) = \symbf{1}_{\{t = 0\}}$, and before stopping every longest remaining list $C \mathbin{\backslash} I$ satisfies
\begin{equation}\label{eq:list-conservation}
  \sum_{a \in C \mathbin{\backslash} I} \nu\bigl(I \cup \{a\}\bigr) = \nu(I).
\end{equation}
\end{lemma}

Fix any $I^* \in \Omega$ containing $I$. When $|I| < g$, an untouched four-role group contains two elements of $I^*$ and each removal halves $2^{g - |I|}$ in \eqref{eq:compatible-removals}. When $|I| \geq g$, every remaining size-$3$ list contains a single remaining element of $I^*$ with weight $1$, as verified in Appendix~\ref{app:stopping-diff}.

Next, consider a stopping prefix $I$ with $|I| = 2g + t$. Because every four-role and three-role list lies entirely within $X$ or entirely within $Y$, any two-element remnant of a longer list is already an internal pair of $X$ or $Y$. The remaining two-role lists at $\mathcal A \mathbin{\backslash} I$ therefore form the graph $(K_{x'} \sqcup K_{y'}) \vee K_{a'}$ of two disjoint cliques joined to $a'$ global roles. With $x = g + 1 - t$ and $y = g + 3$, Family $\mathcal C_0$ has $(x', y', a') = (x, y, 1)$ and Family $\mathcal C_1$ has $(x + 1, y - 2, 2)$, both on $j = 2g + 5 - t$ roles. Set $B_2 = (n - 1)^2$ and $B_j = (n)_j - 2B_{j - 1}$ for $j \geq 3$, and write the value of \eqref{eq:role-recursion} on $(K_{x'} \sqcup K_{y'}) \vee K_{a'}$ with $j = x' + y' + a' \geq 2$ as
\begin{equation}\label{eq:clique-transform}
  P = B_j - (-2)^{j - 2}(n - 1)\psi_{a'}(x', y').
\end{equation}
At $j = 2$, $\psi$ is the edge indicator. For $j \geq 3$, each edge averages the two $\psi$ values obtained by deleting one endpoint, and $\psi$ maximizes that average for even $j$ and minimizes it for odd $j$. Solving this recursion in Appendix~\ref{app:stopping-diff} yields the crossover at $t = 0$ in Table~\ref{tab:clique-values}:

\par\nobreak\smallskip\nobreak
\noindent\begin{minipage}{\linewidth}
\centering
\captionsetup{type=table,position=above,skip=4pt}
\caption{Clique sizes and values of \(\psi_1\) and \(\psi_2\) for \(t=0,1,2\) extra removals.}\label{tab:clique-values}
\small
\renewcommand{\arraystretch}{1.15}
\setlength{\tabcolsep}{5pt}
\begin{tabularx}{\linewidth}{@{}ZZZZZ@{}}
\toprule
\textbf{Extra removals $t$} & \textbf{Clique sizes in $\mathcal C_0$} & \textbf{Clique sizes in $\mathcal C_1$} & \textbf{$\psi_1$ in $\mathcal C_0$} & \textbf{$\psi_2$ in $\mathcal C_1$} \\
\midrule
$0$ & $(g + 1,\; g + 3)$ & $(g + 2,\; g + 1)$ & $2^{-g - 2}$ & $2^{-g - 1}$ \\
$1$ & $(g,\; g + 3)$ & $(g + 1,\; g + 1)$ & $2^{-g}$ & $2^{-g}$ \\
$2$ & $(g - 1,\; g + 3)$ & $(g,\; g + 1)$ & $2^{-g}$ & $2^{-g}$ \\
\bottomrule
\end{tabularx}
\end{minipage}\par\smallskip

\begin{lemma}[Difference at the two-buyer stage]\label{lem:stopping-diff}
Every stopping prefix $I$ with $|I| = 2g + t$ satisfies
\begin{equation}\label{eq:stopping-difference}
  P_1(\mathcal A \mathbin{\backslash} I) - P_0(\mathcal A \mathbin{\backslash} I) = (n - 1)2^{g + 1}\symbf{1}_{\{t = 0\}}.
\end{equation}
\end{lemma}

Whenever $t \geq 1$, we have $g + 2 - t \leq g + 1$, so the first clique in $\mathcal C_1$ remains no larger than the second and its extra member offsets the second global role, giving $\psi_2(x + 1, y - 2) = \psi_1(x, y)$. Only at $t = 0$ does $g + 2$ exceed $g + 1$, making the second clique of size $g + 1$ strictly smaller in $\mathcal C_1$ and doubling $\psi$. Identity \eqref{eq:list-conservation} then shifts all maximum-size candidate sums equally at every earlier step so that taking the maximum in \eqref{eq:role-recursion} preserves the shift back to $I = \varnothing$.

\begin{proposition}[Counting identity]\label{prop:pm-diff}
The root integers $P_0(\mathcal A)$ and $P_1(\mathcal A)$ satisfy
\begin{equation}\label{eq:matching-recovery}
  \mathrm{PM}(\overline D) = \frac{P_1(\mathcal A) - P_0(\mathcal A)}{(n - 1)2^{2g + 1} 6^{g - k}}.
\end{equation}
\end{proposition}

\noindent \textbf{Proof.} For every prefix $I$ of the removal process, set $S = \mathcal A \mathbin{\backslash} I$. We prove by backward induction on $|I|$ that
\begin{equation}\label{eq:backward-difference}
  P_1(S) - P_0(S) = (-1)^{|I|}(n - 1)2^{g + 1}\nu(I).
\end{equation}
At any stopping prefix $I$ with $|I| = 2g + t$, Lemmas~\ref{lem:measure} and~\ref{lem:stopping-diff} establish \eqref{eq:backward-difference} because $|I| = 2g$ is even when $t = 0$ and both sides vanish when $t \geq 1$. Before stopping, the maxima in \eqref{eq:role-recursion} for $\mathcal C_0$ and $\mathcal C_1$ range over the identical collection of longest remaining lists $C \mathbin{\backslash} I$. For every such list $C$, the induction hypothesis and \eqref{eq:list-conservation} give
\[
  \begin{aligned}
  \sum_{a \in C \mathbin{\backslash} I}\bigl[P_1(S - a) - P_0(S - a)\bigr] &= (-1)^{|I| + 1}(n - 1)2^{g + 1}\sum_{a \in C \mathbin{\backslash} I} \nu\bigl(I \cup \{a\}\bigr) \\
  &= (-1)^{|I| + 1}(n - 1)2^{g + 1}\nu(I).
  \end{aligned}
\]
Because this shift is independent of $C$, the two maxima in \eqref{eq:role-recursion} differ by the same amount, and subtracting each maximum from $(n)_{|S|}$ flips the sign to prove \eqref{eq:backward-difference}. Evaluating \eqref{eq:backward-difference} at $I = \varnothing$, where Lemma~\ref{lem:measure} gives $\nu(\varnothing) = 2^g 6^{g - k}\mathrm{PM}(G_D)$ and $\mathrm{PM}(G_D) = \mathrm{PM}(\overline D)$, yields \eqref{eq:matching-recovery}. \qed

\Needspace{20\baselineskip}
\subsection{Proof of Theorem~\ref{thm:main}}\label{sec:main-proof}

Fix any integer $K \geq 3$. Given a zero-one square matrix, Proposition~\ref{prop:common-pm} constructs in deterministic polynomial time a polynomial-size list of subcubic simple graphs $D$ of even order $h_0 \geq 2$ whose complement matching counts $\mathrm{PM}(\overline D)$ determine the matrix permanent. For each $D$, compute $r, \sigma_*, C$ via Lemma~\ref{lem:reciprocal-encoding}, set $w_-, w_+$ by \eqref{eq:revenue-points}, and build $(\widetilde F_{w_-}, n, m)$ and $(\widetilde F_{w_+}, n, m)$ on the common grid of Appendix~\ref{app:bridge}. Equations \eqref{eq:revenue-recovery} and \eqref{eq:matching-recovery} then recover the same count $\mathrm{PM}(\overline D)$ along our two routes on the shared market family:
\[
  \underbrace{\frac{2\,(Z_{\mathrm{obs}} \bmod T)}{C\, h!\, R\sigma_*}}_{\text{two revenue queries}} = \mathrm{PM}(\overline D) = \underbrace{\frac{P_1(\mathcal A) - P_0(\mathcal A)}{(n - 1)2^{2g + 1} 6^{g - k}}}_{\text{allocation or payment queries}}.
\]
Specifically, for Task~\ref{task:revenue}, Proposition~\ref{prop:rev-queries} queries the revenue oracle once at $(\widetilde F_{w_-}, n, m)$ and once at $(\widetilde F_{w_+}, n, m)$ with tolerance $\omega$ to compute $\mathrm{PM}(\overline D)$. For Task~\ref{task:allocation}, Proposition~\ref{prop:poly-readout} on $(\widetilde F_{w_-}, n, m)$ recovers $P_0(\mathcal A)$ and $P_1(\mathcal A)$ from at most $2n^{10}$ allocation-oracle queries under that market's fixed optimal mechanism, and Proposition~\ref{prop:pm-diff} gives $\mathrm{PM}(\overline D)$. For Task~\ref{task:payment}, applying Proposition~\ref{prop:poly-readout} to the same profiles using only payment-oracle queries likewise recovers $P_0(\mathcal A)$, $P_1(\mathcal A)$, and $\mathrm{PM}(\overline D)$.

In all three reductions, every query across Proposition~\ref{prop:common-pm}'s graph list is constructed non-adaptively from the input matrix. Appendix~\ref{app:complexity} verifies deterministic polynomial-time encoding and post-processing, and Lagrange interpolation in Appendix~\ref{app:common-pm} recovers the permanent, proving Theorem~\ref{thm:main}. \qed

\section*{AI Methodology}
We used the large language models GPT-6.3 Astra and Gemini Carbon for literature search, translation, drafting and editing, and part of the mathematical work. The authors drew inspiration from the proof of Theorem~C in \citet{LLW26}, formulated the problem, and set the overall direction of the approach. The reductions and proofs were then developed through intensive interaction between the authors and GPT-6.3 Astra, which carried out much of the technical work. GPT-6.3 Astra and Gemini Carbon were used to check the proofs, to draft and revise the text, and to test identities and inequalities on small instances. No result of the paper relies on numerical experiments. These tools materially affected the results and proofs of Sections~\ref{sec:model}--\ref{sec:mechanism} and Appendices~\ref{app:prelim}--\ref{app:complexity}, as well as the text of the whole paper. The authors verified the correctness and originality of all content, including all proofs and references, and take full responsibility for the paper.

\clearpage
\begingroup
\small
\setlength{\parskip}{0pt}
\setlength{\bibsep}{4pt}
\bibliographystyle{plainnat}
\bibliography{refs}
\endgroup

\clearpage
\begin{appendices}
\section{Proofs for Section~\ref{sec:model}}\label{app:prelim}

Section~\ref{app:conventions} bounds the bit length of approximate answers and specifies how a reduction reads exact rational answers. Section~\ref{app:consequences} proves Corollary~\ref{cor:consequences}, Section~\ref{app:deg3} proves Lemma~\ref{lem:deg3}, and Section~\ref{app:common-pm} proves Proposition~\ref{prop:common-pm}.

\subsection{Computational Conventions}\label{app:conventions}

\smallskip
\noindent \textbf{Approximate answers.} Under $a_K \leq 1$, every quantity queried in Theorem~\ref{thm:main} lies in $[0, m]$, since allocation probabilities lie in $[0, 1]$, $m \geq 1$, and Section~\ref{sec:model-def} bounds optimal expected payments and revenue by $m$. For any target value $x \in [0, m]$ and rational tolerance $e > 0$, let $b \geq 0$ be the smallest integer satisfying $2^{-b} \leq e$. The rational $\lfloor 2^b x \rfloor / 2^b$ lies within $2^{-b} \leq e$ of $x$ and uses $O(\log(m + 1) + \log(1 + 1/e))$ bits. Because $e$ is encoded in binary, this bit length is polynomial in the query length even when an oracle-selected optimal mechanism has irrational entries.

\smallskip
\noindent \textbf{Exact rational answers.} Exact answers need not be short, because even with one buyer and one item, different optimal mechanisms can have exact allocation probabilities of arbitrarily large bit length. We therefore let the reduction read an exact answer from its most significant bits. An exact revenue query asks for $\mathrm{OPT}(F; n, m)$, which is rational by Section~\ref{sec:model-def}. For exact allocation or payment queries, the oracle fixes a rational-valued optimal mechanism for each market. In each case, write the requested value as $x = p/q$ in lowest terms, with $p \geq 0$ and $q > 0$. Since $q \geq 1$, let $L \geq 1$ be the binary bit length of $\max\{p, q\}$ without leading zeros, and write both $p$ and $q$ as $L$-bit binary strings, padding on the left with zeros where needed. Each oracle call places the corresponding bit pairs on a fresh answer tape, most significant first, followed by an end marker. The head starts at the first pair, and we charge for the pairs read and for all computation performed by the reduction.

Reading a short prefix of bit pairs suffices to approximate $x$ within $e$. Let $p_k$ and $q_k$ denote the integers formed by the first $k \leq L$ bit pairs, with $\ell = L - k$ pairs remaining, so $p = 2^\ell(p_k + \xi)$ and $q = 2^\ell(q_k + \zeta)$ for some $\xi, \zeta \in [0, 1)$. Since $p = x q$ and $x \in [0, m]$, we have $p_k - x q_k = x\zeta - \xi$. Whenever $q_k > 0$, it follows that
\[
  \left| x - \frac{p_k}{q_k} \right| = \frac{|\xi - x\zeta|}{q_k} \leq \frac{m + 1}{q_k}.
\]
Because $m \geq 1$, $p \leq m q$, and the first bit pair is not $(0, 0)$, we also have $m q \geq \max\{p, q\} \geq 2^{L-1}$, which gives
\[
  q_k = \left\lfloor \frac{q}{2^{L-k}} \right\rfloor \geq \frac{2^{k-1}}{m} - 1.
\]
The reduction reads bit pairs until the answer ends or $q_k \geq (m + 1)/e$, whichever occurs first. In the first case it obtains $x = p/q$ exactly, whereas in the second case $p_k / q_k$ lies within $e$ of $x$. By the lower bound on $q_k$, at most $O(\log(m + 1) + \log(1 + 1/e))$ bit pairs are read, so all prefix reads and arithmetic take polynomial time.

\subsection{Proof of Corollary~\ref{cor:consequences}}\label{app:consequences}

We begin with exact evaluation. By Section~\ref{sec:model-def}, the auction linear program attains its maximum at a vertex with rational coordinates, so $\mathrm{OPT}(F; n, m)$ is rational and every market admits a rational-valued optimal mechanism. Given an exact oracle for revenue, allocations, or payments, a reduction answers each query with tolerance $e$ in Theorem~\ref{thm:main} by submitting the corresponding exact query without $e$ and applying Section~\ref{app:conventions}. For allocations or payments, approximating each exact answer preserves the single mechanism fixed for $(F, n, m)$ by the exact oracle across all queries. Theorem~\ref{thm:main} therefore implies $\#\mathrm{P}$-hardness for each of the three exact tasks.

For revenue thresholds, write $v_{*} = \mathrm{OPT}(F; n, m) \in [0, m]$, and maintain a closed interval $[\underline v, \overline v]$ containing $v_{*}$, initialized to $[0, m]$. At each step, the reduction queries the midpoint $\vartheta = (\underline v + \overline v)/2$. Under either threshold oracle, $v_{*} \geq \vartheta$ or $v_{*} > \vartheta$, an affirmative answer updates the interval to $[\vartheta, \overline v]$ while a negative answer updates it to $[\underline v, \vartheta]$. Because both closed halves retain $\vartheta$, the invariant $v_{*} \in [\underline v, \overline v]$ holds at every step, including when $v_{*} = \vartheta$. After $b = \max\{0, \lceil \log_2(m/e) \rceil\}$ queries, the interval has length $m / 2^b \leq e$, so either endpoint lies within $e$ of $v_{*}$. Every queried threshold has denominator dividing $2^b$ and numerator in $\{0, 1, \dots, m 2^b\}$, so both $b$ and all threshold bit lengths are polynomial in the input length. Task~\ref{task:revenue} of Theorem~\ref{thm:main} then yields $\#\mathrm{P}$-hardness for each threshold problem.

For mechanism construction, suppose one polynomial-time algorithm outputs an optimal mechanism for every market in Theorem~\ref{thm:main} and a second polynomial-time algorithm evaluates its allocation probabilities within any input tolerance $e$. Running the first algorithm once on $(F, n, m)$ and the second on each query implements an allocation oracle in polynomial time, so Task~\ref{task:allocation} of Theorem~\ref{thm:main} yields $\mathrm{FP} = \#\mathrm{P}$. Task~\ref{task:payment} gives the same conclusion when the second algorithm evaluates expected payments.

It remains to treat one or two support points. On rational markets with $K = 1$, every buyer values every item at $a_1 > 0$. Assigning all $m$ items to buyer $1$ for payment $m a_1$ is then DSIC and ex-post IR, extracts the full social welfare $m a_1$, and is evaluated in polynomial time. On rational markets with $K = 2$, \citet[Theorem~A and Section~3.2]{LLW26} give an explicit deterministic optimal auction whose expected revenue, allocations, and payments are all computable exactly in polynomial time. \qed

\subsection{Proof of Lemma~\ref{lem:deg3}}\label{app:deg3}

Label the vertices of $G$ by $[s]$ with $s \geq 2$, and replace each vertex $v \in V(G)$ by a path $P_v = (v_1, v_2, \dots, v_{2s-1})$. Vertex $v$ has at most $s - 1$ incident edges in $G$, while $P_v$ has $s$ odd-indexed vertices $v_1, v_3, \dots, v_{2s-1}$. We may therefore assign the edges incident to $v$ to distinct odd-indexed vertices of $P_v$ in increasing order of the opposite endpoint's label. Making this assignment independently at each endpoint, we join the two vertices assigned to each edge $uv \in E(G)$ on $P_u$ and $P_v$ by an external edge. The resulting graph $G'$ is simple, has $s(2s - 1)$ vertices, and can be constructed in polynomial time. Each vertex on $P_v$ has one or two neighbors along $P_v$. Odd-indexed vertices receive at most one external edge and even-indexed vertices receive none, so every vertex of $G'$ has degree one, two, or three.

Consider any perfect matching $M'$ of $G'$. On each path $P_v$, the $s - 1$ even-indexed vertices have no external edges and must match to $s - 1$ distinct odd-indexed vertices of $P_v$. Those $s - 1$ internal edges saturate $2s - 2$ vertices of $P_v$ and leave one odd-indexed vertex unmatched within $P_v$, so $M'$ contains a unique external edge meeting $P_v$. In particular, if $G$ has an isolated vertex, its path has no external edges and $\mathrm{PM}(G') = \mathrm{PM}(G) = 0$. Projecting the external edges of $M'$ back to $G$ therefore covers each vertex of $G$ once and yields a perfect matching of $G$. Conversely, any perfect matching of $G$ selects one external edge meeting a unique odd-indexed vertex $v_{2j-1}$ on each path $P_v$. Deleting $v_{2j-1}$ splits $P_v$ into two subpaths of even orders $2j - 2$ and $2s - 2j$, where we set $\mathrm{PM}(\varnothing) = 1$ for the zero-vertex graph $\varnothing$. Every nonempty even-order path has a unique perfect matching: its first vertex has degree one and must match to the second, and induction applies to the remaining even-order subpath. Each perfect matching of $G$ thus extends uniquely to $G'$, and the two maps are mutually inverse, proving $\mathrm{PM}(G') = \mathrm{PM}(G)$. \qed

\subsection{Proof of Proposition~\ref{prop:common-pm}}\label{app:common-pm}

Let $M_{\mathrm{mat}} \in \{0, 1\}^{d \times d}$ be a zero-one square matrix. Computing its permanent $\operatorname{per}(M_{\mathrm{mat}}) = \sum_{\pi} \prod_{i=1}^d (M_{\mathrm{mat}})_{i, \pi(i)}$, where $\pi$ ranges over all permutations of $[d]$, is $\#\mathrm{P}$-complete \citep{Val79}. If $d = 0$, the reduction outputs $\operatorname{per}(M_{\mathrm{mat}}) = 1$ directly without making any queries. For $d \geq 1$, form the bipartite graph $G$ on $2d \geq 2$ vertices with one vertex per row, one per column, and an edge joining row $i$ to column $k$ whenever $(M_{\mathrm{mat}})_{i, k} = 1$. Its perfect matchings correspond bijectively to the nonzero terms of the permanent, so $\mathrm{PM}(G) = \operatorname{per}(M_{\mathrm{mat}})$. Applying Lemma~\ref{lem:deg3} to $G$ constructs in polynomial time a subcubic simple graph $D'$ on $2a = 2d(4d - 1)$ vertices satisfying $\mathrm{PM}(D') = \mathrm{PM}(G) = \operatorname{per}(M_{\mathrm{mat}})$.

For each integer $t \in \{0, 1, \dots, a\}$, let $D_t$ be $D'$ together with $2t$ isolated vertices, with vertex set labeled by $[2(a + t)]$. Since $a = d(4d - 1) \geq 3$, each $D_t$ is a subcubic simple graph of even order $2(a + t)$ between $6$ and $4a$, and all $a + 1$ graphs $D_0, \dots, D_a$ are determined in advance by $M_{\mathrm{mat}}$. A perfect matching of $\overline{D_t}$ is a perfect matching of the complete graph on $[2(a + t)]$ that avoids every edge of $D'$. A subset $E' \subseteq E(D')$ of $j$ edges can appear in a perfect matching of the complete graph if and only if $E'$ is a matching in $D'$. Once such a matching $E'$ is fixed, the remaining $2(a + t - j)$ vertices can be paired in $(2(a + t - j) - 1)!!$ ways, under the convention $(-1)!! = 1$. Writing $m_j$ for the number of $j$-edge matchings of $D'$, inclusion and exclusion over $E(D')$ gives
\[
  \mathrm{PM}(\overline{D_t}) = \sum_{j=0}^{a} (-1)^j m_j \bigl(2(a + t - j) - 1\bigr)!!.
\]

Because $a + t - j \geq t$ for every $j \in \{0, \dots, a\}$, dividing each term by $(2t - 1)!! > 0$ cancels all odd factors up to $2t - 1$ and leaves $a - j$ consecutive odd factors:
\begin{equation}\label{eq:interpolate}
  Q(t) = \frac{\mathrm{PM}(\overline{D_t})}{(2t - 1)!!} = \sum_{j=0}^{a} (-1)^j m_j \prod_{\ell=1}^{a-j} (2t + 2\ell - 1),
\end{equation}
where the empty product at $j = a$ equals $1$. The right-hand side defines a polynomial $Q(x)$ of degree at most $a$. Replacing $t$ by $x$ in \eqref{eq:interpolate}, each product with $j < a$ contains the $\ell = 1$ factor $2x + 1$, which vanishes at $x = -1/2$ and leaves $Q(-1/2) = (-1)^a m_a = (-1)^a \operatorname{per}(M_{\mathrm{mat}})$. Querying $\mathrm{PM}(\overline{D_t})$ at $t = 0, 1, \dots, a$ and applying Lagrange interpolation at $x = -1/2$ yields
\[
  \operatorname{per}(M_{\mathrm{mat}}) = (-1)^a Q(-1/2) = (-1)^a \sum_{t=0}^{a} \frac{\mathrm{PM}(\overline{D_t})}{(2t - 1)!!} \prod_{\substack{0 \leq u \leq a \\ u \neq t}} \frac{-1 - 2u}{2t - 2u}.
\]

For each $t \in \{0, \dots, a\}$, both $\mathrm{PM}(\overline{D_t})$ and $(2t - 1)!!$ are at most $(4a - 1)!!$, so their binary lengths are $O(a \log(a + 1))$. In each interpolation weight, the unreduced numerator $\prod_{u \neq t} (-1 - 2u)$ and denominator $\prod_{u \neq t} (2t - 2u)$ each multiply $a$ integers of magnitude at most $2a + 1$, so their binary lengths are also $O(a \log(a + 1))$. Clearing denominators across all $a + 1$ terms using the product of the full term denominators $(2t - 1)!! \prod_{u \neq t} (2t - 2u)$ produces integers of binary length $O(a^2 \log(a + 1))$. Since $a = d(4d - 1)$ and $D_0, \dots, D_a$ depend only on $M_{\mathrm{mat}}$, constructing the queries in advance and evaluating the sum take deterministic polynomial time, proving Proposition~\ref{prop:common-pm}. \qed

\section{Proofs for Section~\ref{sec:market}}\label{app:menus}

Section~\ref{app:menu-bounds} proves Lemmas~\ref{lem:menu} and~\ref{lem:decomp} and records the parameter bounds for \eqref{eq:dimensions}–\eqref{eq:tuning}. Section~\ref{app:base-repair} analyzes base mechanisms via dual flows and simultaneous repair, Section~\ref{app:third-grid} handles the third value $H$, additional support points, and binary-grid rounding, and Section~\ref{app:bridge} completes the proof of Theorem~\ref{thm:bridge}.

\subsection{Menu Lemmas and Parameter Bounds}\label{app:menu-bounds}

\smallskip
\noindent \textbf{Proof of Lemma~\ref{lem:menu}.} Since $y_j \geq 0$ for all $j \in [m]$, any set $L$ with $|L| < r$ is contained in an $(r - 1)$-element set $E$ with $y(L) \leq y(E)$, and any set $L$ with $|L| \geq r$ contains an $r$-element subset $L'$ with $y(L) \geq y(L')$. Condition \eqref{eq:region} therefore implies $y(L) \leq \eta$ whenever $|L| < r$ and $y(L) \geq \eta$ whenever $|L| \geq r$. Consequently, $u(L) = \Delta(\eta - y(L)) \geq 0$ for $L \in B$ and $u(L) = 0$ for $L \notin B$. Substituting $s(L) = \symbfit{t}(L) \cdot \symbfit{x}(L; \symbfit{y}, \eta) - u(L)$ shows that truthful reporting yields utility $u(L)$, so IR holds, the all-low base type $[m]$ earns $u([m]) = 0$, and the all-high type $\varnothing$ earns $u(\varnothing) = \Delta\eta$. Because the branch of $[\eta - y(L)]_+$ is fixed by whether $|L| < r$ or $|L| \geq r$, the allocation vector, utility, and payment at each fixed $L$ are linear in $(\symbfit{y}, \eta)$ throughout \eqref{eq:region}.

We next check allocation bounds and capacities. Whenever $|L| \neq r$ or $j \notin L$, formula \eqref{eq:menu} sets $x_j(L; \symbfit{y}, \eta)$ to either $0$ or $y_j$, both of which lie in $[0, 1]$ by \eqref{eq:region}. When $|L| = r$ and $j \in L$, we have $|L \mathbin{\backslash} \{j\}| = r - 1$, so the two inequalities in \eqref{eq:region} give
\[
  0 \leq \eta - y(L \mathbin{\backslash} \{j\}) = x_j(L; \symbfit{y}, \eta) \leq y(L) - y(L \mathbin{\backslash} \{j\}) = y_j.
\]
Thus $0 \leq x_j(L; \symbfit{y}, \eta) \leq y_j$ for every $L$ and $j$, and $L = \varnothing$ attains $x_j(\varnothing; \symbfit{y}, \eta) = y_j$ for every $j \in [m]$, confirming that the menu has capacity vector $\symbfit{y}$. Moreover, every $L \in B$ receives $\symbfit{x}(L; \symbfit{y}, \eta) = \symbfit{y}$ and pays
\[
  s(L) = b\sum_{j=1}^m y_j - \Delta y(L) - \Delta(\eta - y(L)) = b\sum_{j=1}^m y_j - \Delta\eta.
\]

To verify IC, fix a true base type $L \subseteq [m]$ and any report $E \subseteq [m]$. Write $x_j(E) = x_j(E; \symbfit{y}, \eta)$. Because $\symbfit{t}(L) - \symbfit{t}(E)$ equals $+\Delta$ on $E \mathbin{\backslash} L$, $-\Delta$ on $L \mathbin{\backslash} E$, and $0$ elsewhere, type $L$'s utility from reporting $E$, measured in units of $\Delta$, equals
\begin{equation}\label{eq:deviation}
  \frac{\symbfit{t}(L) \cdot \symbfit{x}(E) - s(E)}{\Delta} = \frac{u(E)}{\Delta} + \sum_{j \in E \mathbin{\backslash} L} x_j(E) - \sum_{j \in L \mathbin{\backslash} E} x_j(E).
\end{equation}
We check that \eqref{eq:deviation} never exceeds $u(L)/\Delta = [\eta - y(L)]_+$ across the three cases for $|E|$. If $|E| < r$, then $u(E)/\Delta = \eta - y(E)$ and $x_j(E) = y_j$ for all $j$, so \eqref{eq:deviation} simplifies to $\eta - y(L) \leq [\eta - y(L)]_+$. If $|E| > r$, then $u(E) = 0$, $x_j(E) = 0$ for all $j \in E \mathbin{\backslash} L$, and $x_j(E) = y_j$ for all $j \in L \mathbin{\backslash} E$, so \eqref{eq:deviation} equals $-y(L \mathbin{\backslash} E) \leq 0 \leq [\eta - y(L)]_+$.

Suppose finally that $|E| = r$. Then $u(E) = 0$, every $j \in E \mathbin{\backslash} L$ receives $x_j(E) = y_j - [y(E) - \eta]$, and every $j \in L \mathbin{\backslash} E$ receives $x_j(E) = y_j$. Because $y(E \mathbin{\backslash} L) - y(L \mathbin{\backslash} E) = y(E) - y(L)$, the right-hand side of \eqref{eq:deviation} becomes
\[
  \begin{aligned}
  y(E \mathbin{\backslash} L) - y(L \mathbin{\backslash} E) - |E \mathbin{\backslash} L|\,[y(E) - \eta] &= y(E) - y(L) - |E \mathbin{\backslash} L|\,[y(E) - \eta] \\
  &= \eta - y(L) + \bigl(1 - |E \mathbin{\backslash} L|\bigr)[y(E) - \eta].
  \end{aligned}
\]
If $E \mathbin{\backslash} L$ is nonempty, then $|E \mathbin{\backslash} L| \geq 1$ while $y(E) - \eta \geq 0$ by \eqref{eq:region}, so the second line is at most $\eta - y(L) \leq [\eta - y(L)]_+$. If $E \mathbin{\backslash} L$ is empty, then $E \subseteq L$ and the first line reduces to $-y(L \mathbin{\backslash} E) \leq 0 \leq [\eta - y(L)]_+$. Thus IC holds for all $L, E \subseteq [m]$.

For any $L \subseteq [m]$ and $j \in L$, comparing $u(L \mathbin{\backslash} \{j\})$ and $u(L)$ directly gives
\[
  \frac{u(L \mathbin{\backslash} \{j\}) - u(L)}{\Delta} = \begin{cases}
  y_j, & |L| < r, \\
  \eta - y(L \mathbin{\backslash} \{j\}), & |L| = r, \\
  0, & |L| > r,
  \end{cases}
\]
which equals $x_j(L; \symbfit{y}, \eta)$ in each case, so every downward-adjacent IC constraint binds. Because the all-low base type $[m]$ values every item at $1$ and has $u([m]) = 0$, her IC constraint against any report $E$ gives $s(E) \geq \symbf{1} \cdot \symbfit{x}(E) \geq 0$. \qed

\smallskip
\noindent \textbf{Proof of Lemma~\ref{lem:decomp}.} By definition of $j_*$ and $j'_*$, we have $y_j \geq \widehat y_j$ for every $j \in [m]$, with equality at $j = j_*$ and $j = j'_*$. Hence $E_y = \sum_{j \notin \{j_*, j'_*\}} (y_j - \widehat y_j) \geq 0$. Draw an $r$-element set $L$ uniformly at random among all $\binom{m-2}{r-2}$ sets of size $r$ containing $\{j_*, j'_*\}$. Each item $j \notin \{j_*, j'_*\}$ belongs to $L$ with probability $(r - 2)/(m - 2)$, and $\widehat y(L) = y_0 + (r - 1)(y_0 + d) = r y_0 + (r - 1)d = \eta_0$ for every such $L$. By \eqref{eq:region}, $\eta \leq y(L)$ for every $r$-element set $L$, so taking expectations gives
\[
  \eta \leq \mathbb E[y(L)] = \eta_0 + \frac{r - 2}{m - 2}\sum_{j \notin \{j_*, j'_*\}} (y_j - \widehat y_j) = \widetilde\eta,
\]
which proves $\widetilde\eta \geq \eta$ and $\chi = E_y + (\widetilde\eta - \eta) \geq 0$.

Since $\bar y = y_0 + (m - 1)d/m + E_y/m$ and $\eta_0 = r y_0 + (r - 1)d$, expanding $r\bar y - \eta = (r\bar y - \widetilde\eta) + (\widetilde\eta - \eta)$ gives
\[
  \begin{aligned}
  r\bar y - \eta &= \left(\frac{r(m - 1)}{m} - (r - 1)\right)d + \left(\frac{r}{m} - \frac{r - 2}{m - 2}\right)E_y + (\widetilde\eta - \eta) \\
  &= \frac{m - r}{m}\left(d + \frac{2E_y}{m - 2}\right) + (\widetilde\eta - \eta).
  \end{aligned}
\]
When we substitute this identity into $\Pi(\symbfit{y}, \eta) = \bar y - \alpha(r\bar y - \eta)$ and use $\alpha(m - r) = m - 1 - m\theta$, the coefficient of $d$ equals $[(m - 1) - \alpha(m - r)]/m = \theta$, while the coefficient of $E_y$ equals
\[
  \frac{1}{m} - \frac{2\alpha(m - r)}{m(m - 2)} = \frac{m - 2 - 2(m - 1 - m\theta)}{m(m - 2)} = -\frac{1 - 2\theta}{m - 2}.
\]
This establishes the equality in \eqref{eq:penalty}. Since $\theta < 1/4$, $m \geq 3$, and $\alpha \geq 1$, we have $(1 - 2\theta)/(m - 2) > 1/(2m)$ and $\alpha > 1/(2m)$, so the two nonnegative loss terms sum to at least $(E_y + \widetilde\eta - \eta)/(2m) = \chi / (2m)$, proving \eqref{eq:penalty}.

For \eqref{eq:load}, fix $L \subseteq [m]$ and $j \in [m]$. Whenever $|L| \neq r$ or $j \notin L$, equations \eqref{eq:menu} and \eqref{eq:beta} give $x_j(L; \symbfit{y}, \eta) - x_j(L; \widehat{\symbfit{y}}, \eta_0) = a_j(L)(y_j - \widehat y_j) \geq 0$. When $|L| = r$ and $j \in L$, equation \eqref{eq:menu} gives
\[
  \begin{aligned}
  x_j(L; \symbfit{y}, \eta) - x_j(L; \widehat{\symbfit{y}}, \eta_0) &= (\eta - \eta_0) - \sum_{k \in L \mathbin{\backslash} \{j\}} (y_k - \widehat y_k) \\
  &\geq -(\widetilde\eta - \eta) - E_y = -\chi,
  \end{aligned}
\]
where the inequality uses $\eta_0 \leq \widetilde\eta$ and $0 \leq \sum_{k \in L \mathbin{\backslash} \{j\}} (y_k - \widehat y_k) \leq E_y$. Combining both cases with \eqref{eq:beta} yields \eqref{eq:load}. Finally, subtracting the upper bound in \eqref{eq:penalty} from $\bar y = y_0 + (m - 1)d/m + E_y/m$ gives
\[
  \bar y - \Pi(\symbfit{y}, \eta) \geq \left(\frac{m - 1}{m} - \theta\right)d + \frac{E_y}{m} + \frac{\chi}{2m} \geq \frac{d + E_y + \chi}{2m},
\]
since $(m - 1)/m - \theta \geq 2/3 - 1/4 > 1/(2m)$ for $m \geq 3$ and $\theta < 1/4$. Together with \eqref{eq:score}, this proves \eqref{eq:gap}. \qed

\smallskip
\noindent \textbf{Parameter bounds.} Fix now the dimensions in \eqref{eq:dimensions} and $w \in \mathcal I_w = [1/(2h), 2^{r+1}/h]$. Since $h_0 \geq 2$ is even, $h = 2h_0 + 3 \geq 7$ is odd. Because $r > h$ is even, $m = h(r + 2)/2$ is an integer satisfying $m \geq 3r$, while $n = 4h^2 + 11 \geq 10(h + 1)$. Condition \eqref{eq:dimensions} also gives $\log_2 n \leq m$, so $n! \leq n^n \leq 2^{nm} = 2^N$. With $z = 2^{-100N^2}$, we have $500N^3 z < 1/4$ and $2^N z < 1$. Bounding each positive power $z^k$ by $z$ in the binomial expansion of $(1 + z)^N$ yields
\[
  1 \leq Z_B \leq Z \leq Z^n = (1 + z)^N \leq 1 + 2^N z \leq 2.
\]

Because $m - 1 \geq 2r$, one can select $r$ disjoint pairs from $[m - 1]$, and choosing one element from each pair gives $C_r = \binom{m-1}{r} \geq 2^r > 2^{r+1}/h \geq w$. Since $C_r \leq 2^m$, $Z_B \geq 1$, and $2^m z^r \leq 1$, it follows that $0 < \theta = (C_r - w)b_0 \leq 2^m z^{r+1} \leq z < 1/4$. Because $m\theta \leq mz < 1 \leq r - 1$ and $m - r \geq 1$, formula \eqref{eq:tuning} gives $1 \leq \alpha \leq m$.

Using $1 - \varepsilon_0 \geq 1/2$, $1 \leq Z_B \leq 2$, $m > r \geq 2$, and $m 2^m z^r < 1$ in \eqref{eq:basegap} yields
\[
  z^m \leq \frac{z^r}{4} \leq \Delta \leq m 2^m z^r < 1.
\]
Substituting $1 \leq Z \leq 2$, $1 \leq \alpha \leq m$, $\varepsilon_0 = z^{100N}$, $r \leq N$, and $2m^2 z^N \leq 1$ into \eqref{eq:tuning} then gives
\begin{equation}\label{eq:tau-bounds}
  z^{102N} \leq \frac{z^{100N + r}}{2m^2} \leq \tau \leq 2^m z^r \varepsilon_0 \leq z^{100N}.
\end{equation}
In the unit-capacity menu $(\symbf{1}, r)$, the all-high report $\varnothing$ pays $s^1_0 = mb - r\Delta = m + (m - r)\Delta \geq m$ and contributes at least $1/Z \geq 1/2$ to $\gamma$, while every report pays at most $mb$, so $1/2 \leq \gamma \leq b < 2$. Subtracting $\tau \leq z^{100N} < 1/4$ yields $1/4 \leq \rho = \gamma - \tau < 2$, and hence $N\pi \leq N\rho / H < 1/2$.

\subsection{Base Mechanisms and Simultaneous Repair}\label{app:base-repair}

\smallskip
\noindent \textbf{Dual flow and loss decomposition.} We first decompose the expected revenue loss of any IC and IR base menu $Q = (\symbfit{x}, s)$ under $F_0$. For each $L \subseteq [m]$ and $j \in L$, write
\[
  \mathrm{slack}_{L, j} = u(L \mathbin{\backslash} \{j\}) - u(L) - \Delta x_j(L) \geq 0
\]
for the slack in the downward-adjacent IC constraint preventing type $L \mathbin{\backslash} \{j\}$ from misreporting $L$. Following \citet[Sections~2.2 and~3.3]{LLW26}, we define a single-buyer flow in which each type $L \subseteq [m]$ injects $z^{|L|}/Z$ units of mass. At each step, the flow picks one remaining high item uniformly at random and changes it to low until reaching $[m]$.

Every unit of mass injected at a type with fewer than $\ell$ low items crosses a unique edge into layer $\ell$. Symmetry under item permutations divides this total mass equally across all $\ell\binom{m}{\ell}$ edges entering layer $\ell$, so each such edge carries flow
\[
  \lambda_\ell = \frac{\sum_{a=0}^{\ell-1} \binom{m}{a} z^a}{Z\ell\binom{m}{\ell}} \qquad \text{for } 1 \leq \ell \leq m.
\]
Along the edge $(L \mathbin{\backslash} \{j\}, L)$, truthful utility drops by $u(L \mathbin{\backslash} \{j\}) - u(L) = \Delta x_j(L) + \mathrm{slack}_{L, j}$. Telescoping these drops along every path to $[m]$ and averaging over starting types gives
\[
  \mathbb E_{F_0}[u(L)] = u([m]) + \sum_{L \subseteq [m]} \sum_{j \in L} \lambda_{|L|}\bigl(\Delta x_j(L) + \mathrm{slack}_{L, j}\bigr).
\]

Subtracting $\mathbb E_{F_0}[u(L)]$ from expected allocated value $\mathbb E_{F_0}[\symbfit{t}(L) \cdot \symbfit{x}(L)]$ expresses expected revenue through virtual values $\Phi_j(L)$. Every high item $j \notin L$ has $\Phi_j(L) = b$, while a low item $j \in L$ at layer $\ell = |L|$ has coefficient $z^\ell / Z - \Delta\lambda_\ell$ on $x_j(L)$, corresponding to virtual value $\Phi_j(L) = 1 - \Delta Z\lambda_\ell / z^\ell$. Thus
\[
  \mathrm{Rev}_{F_0}(Q) = \sum_{L \subseteq [m]} \frac{z^{|L|}}{Z}\sum_{j=1}^m \Phi_j(L)x_j(L) - u([m]) - \sum_{L \subseteq [m]} \sum_{j \in L} \lambda_{|L|}\mathrm{slack}_{L, j}.
\]
Because $1/(m 2^m) \leq Z\lambda_\ell \leq 2$, our choice of $\Delta$ in \eqref{eq:basegap} implies that for every $j \in L$ with $|L| = \ell$,
\begin{equation}\label{eq:virtual-signs}
  \Phi_j(L) \geq \frac{1}{2} \quad \text{if } \ell < r, \qquad \Phi_j(L) = \varepsilon_0 \quad \text{if } \ell = r, \qquad \Phi_j(L) \leq -1 \quad \text{if } \ell > r.
\end{equation}
Specifically, $\Delta Z\lambda_\ell / z^\ell$ is at most $2m 2^m z^{r-\ell} < 1/2$ when $\ell < r$, equals $1 - \varepsilon_0$ when $\ell = r$ since $Z\lambda_r = Z_B / (r\binom{m}{r})$, and is at least $z^{r-\ell}/(4m 2^m) > 2$ when $\ell > r$.

In the unit-capacity menu $(\symbf{1}, r)$ of Lemma~\ref{lem:menu}, each item is allocated with probability $1$ whenever $\Phi_j(L) > 0$ and probability $0$ whenever $\Phi_j(L) < 0$, while $u([m])$ and all flow slacks $\mathrm{slack}_{L, j}$ vanish. Because that menu earns expected revenue $m\gamma$ and items are symmetric, $\sum_L (z^{|L|}/Z)[\Phi_j(L)]_+ = \gamma$ for every $j \in [m]$, so $\sum_L (z^{|L|}/Z)\sum_{j=1}^m [\Phi_j(L)]_+ y_j = \gamma\|\symbfit{y}\|_1$ for any capacity vector $\symbfit{y}$.

Let $\mathcal I = \{(L, j) : |L| = r,\ j \in L\}$ denote the critical-layer low-item pairs. By \eqref{eq:virtual-signs}, $a_j(L)$ in \eqref{eq:menu} indicates whether $\Phi_j(L) > 0$, so $0 \leq x_j(L) \leq y_j$ gives $[\Phi_j(L)]_+ y_j - \Phi_j(L)x_j(L) = |\Phi_j(L)|\,|x_j(L) - a_j(L)y_j|$. Define
\[
  \mathrm{loss}_0(Q) = u([m]) + \sum_{L \subseteq [m]} \sum_{j \in L} \lambda_{|L|}\mathrm{slack}_{L, j} + \sum_{(L, j) \notin \mathcal I} \frac{z^{|L|}}{Z}|\Phi_j(L)|\,|x_j(L) - a_j(L)y_j|.
\]
Subtracting $\mathrm{Rev}_{F_0}(Q)$ from $\gamma\|\symbfit{y}\|_1$ separates critical-layer rationing from $\mathrm{loss}_0(Q)$:
\begin{equation}\label{eq:loss}
  \mathrm{loss}(Q) = \gamma\|\symbfit{y}\|_1 - \mathrm{Rev}_{F_0}(Q) = \mathrm{loss}_0(Q) + \frac{\varepsilon_0 z^r}{Z}\sum_{(L, j) \in \mathcal I} \bigl(y_j - x_j(L)\bigr),
\end{equation}
where every summand in $\mathrm{loss}_0(Q)$ and in the critical-layer sum is nonnegative.

\smallskip
\noindent \textbf{Provisional menu parameters.} For any IC and IR base menu $Q$ with capacity vector $\symbfit{y}$, define $\Pi(Q) = [\mathrm{Rev}_{F_0}(Q) - \rho\|\symbfit{y}\|_1] / (m\tau)$. Call an $n$-buyer base mechanism $M$ on $\{1, b\}^{mn}$ feasible if it satisfies \eqref{eq:supply} and \eqref{eq:ic-ir} across all base profiles. Letting $M_i(\symbfit{v}_{-i})$ denote buyer $i$'s base menu at $\symbfit{v}_{-i}$ and $\symbfit{y}_i(\symbfit{v}_{-i})$ its capacity vector, we set
\[
  \begin{aligned}
  \mathrm{Cap}(M) &= \sum_{i=1}^n \mathbb E_{\symbfit{v}_{-i}}\bigl[\|\symbfit{y}_i(\symbfit{v}_{-i})\|_1\bigr], \\
  \mathcal V(M) &= \kappa_1\bigl[\mathrm{Rev}_{F_0}(M) - \rho\,\mathrm{Cap}(M)\bigr] \\
  &= \sum_{i, \symbfit{v}_{-i}} z^{\ell(\symbfit{v}_{-i})}\Pi\bigl(M_i(\symbfit{v}_{-i})\bigr),
  \end{aligned}
\]
where the last equality uses $\kappa_1 = Z^{n-1}/(m\tau)$ and the base prior probability $z^{\ell(\symbfit{v}_{-i})}/Z^{n-1}$ of $\symbfit{v}_{-i}$.

When $Q$ has the critical-layer form \eqref{eq:menu}, Lemma~\ref{lem:menu} gives $u([m]) = 0$, $\mathrm{slack}_{L, j} = 0$ for all $j \in L$, and $x_j(L) = a_j(L)y_j$ outside $\mathcal I$, so $\mathrm{loss}_0(Q) = 0$. On each of the $\binom{m}{r}$ critical sets $L$, all $r$ low items have shortfall $y(L) - \eta$, summing to $r\binom{m}{r}(r\bar y - \eta)$. Substituting \eqref{eq:loss} and $\gamma - \rho = \tau$ into $\Pi(Q)$ gives
\[
  \Pi(Q) = \bar y - \frac{\varepsilon_0 z^r r\binom{m}{r}}{Z m\tau}(r\bar y - \eta) = \bar y - \alpha(r\bar y - \eta) = \Pi(\symbfit{y}, \eta),
\]
which proves \eqref{eq:net-menu} and shows that any feasible capacity table $\mathcal Y$ induces a feasible base mechanism $M$ with $\mathcal V(M) = \mathcal V(\mathcal Y)$.

Conversely, take an arbitrary IC and IR base menu $Q$ with actual capacities $\symbfit{y}$, and define provisional parameters $\eta = u(\varnothing)/\Delta$ and $E_Q = z^{-4m}\mathrm{loss}_0(Q)$. In $\mathrm{loss}_0(Q)$, the term $u([m])$ has weight $1$, each $\mathrm{slack}_{L, j}$ has weight $\lambda_{|L|} \geq 1/(2m 2^m)$, and each $(L, j) \notin \mathcal I$ has weight $z^{|L|}|\Phi_j(L)|/Z \geq z^m / 4$ by \eqref{eq:virtual-signs} and $Z \leq 2$. Every weight is therefore at least $z^m / 4$, so each raw deviation is at most $4z^{3m}E_Q$. Using $\Delta \geq z^m$ and $4z^{2m} \leq z$, we obtain
\[
  \begin{aligned}
  0 \leq \frac{u([m])}{\Delta} &\leq z E_Q, \\
  0 \leq \frac{\mathrm{slack}_{L, j}}{\Delta} &\leq z E_Q &&\text{for } j \in L, \\
  \bigl|x_j(L) - a_j(L)y_j\bigr| &\leq z E_Q &&\text{for } (L, j) \notin \mathcal I.
  \end{aligned}
\]

For $|L| < r$, walk from $\varnothing$ to $L$ by adding one element of $L$ at a time. Each step adds some $j$ to reach a set $E$ with $|E| < r$, where $(E, j) \notin \mathcal I$ and $a_j(E) = 1$, so $[u(E \mathbin{\backslash} \{j\}) - u(E)]/\Delta = x_j(E) + \mathrm{slack}_{E, j}/\Delta$ differs from $y_j$ by at most $2z E_Q$. For $|L| \geq r$, walk from $[m]$ to $L$ by removing one item at a time. Each step removes some $j$ from a set $E$ with $|E| > r$, where $(E, j) \notin \mathcal I$ and $a_j(E) = 0$, so $[u(E \mathbin{\backslash} \{j\}) - u(E)]/\Delta$ lies in $[0, 2z E_Q]$. Because each path has at most $m$ steps and $(2m + 1)z \leq 1$, summing along the two paths gives
\[
  \left|\frac{u(L)}{\Delta} - (\eta - y(L))\right| \leq E_Q \quad \text{for } |L| < r, \qquad 0 \leq \frac{u(L)}{\Delta} \leq E_Q \quad \text{for } |L| \geq r.
\]

For any critical-layer low pair $(L, j) \in \mathcal I$, we have $|L \mathbin{\backslash} \{j\}| = r - 1 < r$ and $|L| = r$, so $x_j(L) = [u(L \mathbin{\backslash} \{j\}) - u(L) - \mathrm{slack}_{L, j}]/\Delta$ satisfies
\[
  \bigl|x_j(L) - (\eta - y(L \mathbin{\backslash} \{j\}))\bigr| \leq (2 + z)E_Q \leq 3E_Q.
\]
Because $0 \leq x_j(L) \leq y_j$ and every $(r - 1)$-element set extends to an $r$-element set, $\eta$ violates each bound in \eqref{eq:region} by at most $3E_Q$. We extend \eqref{eq:menu} linearly to the provisional pair $(\symbfit{y}, \eta)$ by keeping its allocation formula and setting provisional utility to $\Delta(\eta - y(L))$ on $B$ and $0$ outside $B$. The resulting provisional allocations and utilities differ from those of $Q$ by at most $3E_Q$ and $\Delta E_Q$. In \eqref{eq:loss}, replacing each critical shortfall $y_j - x_j(L)$ by $y(L) - \eta$ incurs an error of at most $3E_Q$ per term. After division by $m\tau$, the $r\binom{m}{r}$ terms in $\mathcal I$ have total weight $\alpha$, so retaining $\mathrm{loss}_0(Q) = z^{4m}E_Q$ yields
\begin{equation}\label{eq:provisional}
  \Pi(Q) \leq \Pi(\symbfit{y}, \eta) + 3\alpha E_Q - \frac{z^{4m}}{m\tau}E_Q.
\end{equation}

\smallskip
\noindent \textbf{Simultaneous repair.} Repairing provisional menus one by one could still violate supply across buyers. We instead mix the entire provisional table at once with an interior feasible table that leaves slack in every constraint of \eqref{eq:region} and every supply constraint. Even when the largest menu error occurs at a rare opponent profile, the negative loss coefficient in \eqref{eq:provisional} outweighs the global mixing cost.

\begin{lemma}[Simultaneous repair]\label{lem:project}
Over all feasible base mechanisms, $\max_M \mathcal V(M) = \mathcal V^*(w)$. Moreover, for every feasible base mechanism $M$, with $u_0 = \mathcal V^*(w) - \mathcal V(M)$, there exists a feasible capacity table $\mathcal Y'$ satisfying $\mathcal V(\mathcal Y') \geq \mathcal V(M)$. When $u_0 \leq 1$, this table $\mathcal Y'$ satisfies, for every base profile $\symbfit{v}$, buyer $i \in [n]$, and item $j \in [m]$,
\begin{equation}\label{eq:repair}
  \max\Bigl\{\bigl|x^{\mathcal Y'}_{ij}(\symbfit{v}) - x^M_{ij}(\symbfit{v})\bigr|,\; \bigl|s^{\mathcal Y'}_i(\symbfit{v}) - s^M_i(\symbfit{v})\bigr|\Bigr\} \leq 500nm^2 z^{80N} u_0.
\end{equation}
\end{lemma}

\smallskip
\noindent \textbf{Proof.} Form the provisional table $\mathcal Y$ from every menu $M_i(\symbfit{v}_{-i})$ of $M$ as above, and set $E = \max_{i, \symbfit{v}_{-i}} E_{M_i(\symbfit{v}_{-i})}$. Every provisional capacity lies in $[0, 1]$, each bound on $\eta$ in \eqref{eq:region} is violated by at most $3E$, and the provisional allocations sum on each item to at most $1 + 3nE$. Let $\mathcal Y^\circ$ be the table that assigns every menu $y^\circ_j = 1/(2n)$ for all $j \in [m]$ and $\eta^\circ = (r - 1/2)/(2n)$. In $\mathcal Y^\circ$, both bounds on $\eta^\circ$ in \eqref{eq:region} hold with slack $1/(4n)$, and total allocation on each item is at most $n \cdot 1/(2n) = 1/2$. Set
\[
  \beta = 12nE, \qquad \mathcal Y' = \frac{\mathcal Y + \beta\mathcal Y^\circ}{1 + \beta}.
\]
In the numerator $\mathcal Y + \beta\mathcal Y^\circ$, the table $\beta\mathcal Y^\circ$ adds slack $\beta / (4n) = 3E$ to both bounds on $\eta$ in \eqref{eq:region}, while $0 \leq y'_j \leq 1$ holds by convexity. Because the provisional allocation formula is linear in $(\symbfit{y}, \eta)$, total allocation on each item under $\mathcal Y'$ is at most $(1 + 3nE + \beta/2)/(1 + \beta) = (1 + 9nE)/(1 + 12nE) \leq 1$, so $\mathcal Y'$ is feasible.

In \eqref{eq:capacity-lp}, the weights $z^{\ell(\symbfit{v}_{-i})}$ sum to $n Z^{n-1} \leq 2n$ and each weight is at least $z^N$. Summing \eqref{eq:provisional} with these weights, retaining the negative term for a single menu attaining $E$, and using $\alpha \leq m$ gives $\mathcal V(M) \leq \mathcal V(\mathcal Y) + 6nmE - [z^{N+4m}/(m\tau)]E$, where $\mathcal V(\mathcal Y)$ evaluates the linear form \eqref{eq:capacity-lp} on $\mathcal Y$. Since $\Pi(\symbfit{y}^\circ, \eta^\circ) = 1/(2n) - \alpha/(4n)$, we have $|\mathcal V(\mathcal Y^\circ)| \leq 2nm$, while feasibility of $\mathcal Y'$ gives $\mathcal V(\mathcal Y') \leq 2n$. Substituting $\mathcal V(\mathcal Y) = (1 + \beta)\mathcal V(\mathcal Y') - \beta\mathcal V(\mathcal Y^\circ)$ yields
\[
  \mathcal V(M) \leq \mathcal V(\mathcal Y') + \left[12n(2n + 2nm) + 6nm - \frac{z^{N+4m}}{m\tau}\right]E.
\]
The positive coefficients in brackets sum to at most $54N^2$, whereas $\tau \leq z^{100N}$ and $m \leq N$ make $z^{N+4m}/(m\tau) \geq z^{-95N}/m \geq 2z^{-80N}$ and $z^{-80N} \geq 54N^2$ by Appendix~\ref{app:menu-bounds}. Thus
\[
  \mathcal V(M) \leq \mathcal V(\mathcal Y') - z^{-80N}E \leq \mathcal V^*(w) - z^{-80N}E.
\]
Together with \eqref{eq:net-menu}, this proves $\max_M \mathcal V(M) = \mathcal V^*(w)$, $\mathcal V(\mathcal Y') \geq \mathcal V(M)$, and $E \leq z^{80N} u_0$.

Suppose now that $u_0 \leq 1$, so $E \leq 1$. In every provisional menu, IR and the approximate upper bound on $\eta$ give $0 \leq \eta \leq m + 3E \leq m + 3$, so mixing changes each $y_j$ by at most $\beta$ and $\eta$ by at most $(2m + 3)\beta$. Because \eqref{eq:menu} uses $\eta - y(L \mathbin{\backslash} \{j\})$ on critical-layer low items and $a_j(L)y_j$ elsewhere, adding the provisional approximation error $3E$ bounds every allocation difference by $d_x = 3E + (3m + 3)\beta$. Similarly, utility differs by at most $\Delta[E + (3m + 3)\beta] \leq d_x$. Since every coordinate of $\symbfit{t}(L)$ is at most $b < 2$, the identity $s = \symbfit{t} \cdot \symbfit{x} - u$ bounds every payment difference by $(2m + 1)d_x$. Substituting $\beta = 12nE$ gives $d_x \leq 75nmE$ and $(2m + 1)d_x \leq 500nm^2 E \leq 500nm^2 z^{80N} u_0$, proving \eqref{eq:repair}. \qed

\subsection{The Third Value and Binary-Grid Rounding}\label{app:third-grid}

\smallskip
\noindent \textbf{The opportunity cost of capacity.} Following \citet[Section~5.3]{LLW26}, $F_H = (1 - \pi)F_0 + \pi\delta_H$ replaces each base draw independently with $H$ with probability $\pi = \rho / (H + \rho)$, and dividing all values and payments by $H$ produces the three-point market $F_w^{(3)}$. Rescaling values and payments by $1/H$ leaves allocations unchanged and scales every utility inequality by $1/H > 0$, preserving DSIC and ex-post IR.

\begin{lemma}[Revenue bounds for the three-point market]\label{lem:high}
Let $R_3$ be the expected revenue of any feasible DSIC, ex-post IR mechanism under $F_w^{(3)}$, and write $\mathrm{OPT}_3 = \mathrm{OPT}(F_w^{(3)}; n, m)$. Restricting that mechanism to base reports and multiplying payments by $H$ yields a feasible base mechanism $M_0$, and
\begin{equation}\label{eq:high}
  \kappa_0 R_3 - \rho N \leq \frac{\mathcal V(M_0)}{\kappa_1} + \frac{12m N^2}{H}, \qquad \kappa_0 \mathrm{OPT}_3 - \rho N \geq \frac{\mathcal V^*(w)}{\kappa_1} - \frac{12m N^2}{H}.
\end{equation}
\end{lemma}

\smallskip
\noindent \textbf{Proof.} Let $U \subseteq [n] \times [m]$ denote the set of buyer-item coordinates replaced by $H$. Multiplying expected revenue under $F_w^{(3)}$ by $\kappa_0 = H(1 - \pi)^{-N}$ restores unscaled payment units and divides every event probability by $(1 - \pi)^N$. Each set $U$ then receives relative weight $\pi^{|U|}(1 - \pi)^{-|U|} = (\rho / H)^{|U|}$, while the coordinates outside $U$ remain independent draws from $F_0$. In particular, $U = \varnothing$ contributes $\mathrm{Rev}_{F_0}(M_0)$.

To prove the upper bound, suppose $U = \{(i, j)\}$ and fix the base reports $\symbfit{v}_{-i}$ of buyer $i$'s opponents. Buyer $i$ can report a base set attaining item $j$'s capacity $y_{ij}(\symbfit{v}_{-i})$ in $M_0$, paying at most $mb$ by IR, so DSIC gives her utility at least $H y_{ij}(\symbfit{v}_{-i}) - mb$. Because total allocated welfare is at most $H + (m - 1)b$, every other buyer earns nonnegative utility by IR, and $b < 2$, total unscaled payments at this profile are at most $H(1 - y_{ij}(\symbfit{v}_{-i})) + 4m$. Multiplying by $\rho / H < 2/H$, taking expectations over base draws, and summing over all $N$ singletons $(i, j)$ bounds the $|U| = 1$ contribution by $\rho N - \rho\,\mathrm{Cap}(M_0) + 8mN / H$. For $|U| \geq 2$, using $\binom{N}{k} \leq N^k / 2$ for $k \geq 2$ and $N\rho / H < 1/2$ gives
\[
  \sum_{k=2}^N \binom{N}{k}\left(\frac{\rho}{H}\right)^k \leq \frac{1}{2}\sum_{k=2}^\infty \left(\frac{N\rho}{H}\right)^k \leq \left(\frac{N\rho}{H}\right)^2.
\]
Because unscaled total payments never exceed $mH$ and $\rho < 2$, all sets with $|U| \geq 2$ contribute at most $4m N^2 / H$. Adding the three parts and using $\mathrm{Rev}_{F_0}(M_0) - \rho\,\mathrm{Cap}(M_0) = \mathcal V(M_0)/\kappa_1$ gives the first inequality in \eqref{eq:high}.

To prove the lower bound, let $M_0$ be the base mechanism induced by a feasible capacity table attaining $\mathcal V^*(w)$, whose payments are nonnegative by Lemma~\ref{lem:menu}. We extend $M_0$ to $\{1, b, H\}^{mn}$ as follows. Whenever any opponent reports $H$, buyer $i$ is offered only the zero option. When all opponents report base types $\symbfit{v}_{-i}$, we enlarge buyer $i$'s base menu with the zero option and single-item options offering each item $j \in [m]$ alone at price
\[
  p^H_j = \max\bigl\{b,\; H(1 - y_{ij}(\symbfit{v}_{-i})) - mb\bigr\}.
\]
Because $p^H_j \geq b$, every added option yields nonpositive utility to every base type, so base types retain their choices in $M_0$. Assigning each type containing $H$ a utility-maximizing option from her enlarged menu ensures DSIC, ex-post IR, and nonnegative payments. Supply also holds, because at most one buyer receives items whenever any $H$ is reported.

When $U = \{(i, j)\}$ and $H(1 - y_{ij}(\symbfit{v}_{-i})) - mb \geq b$, buying item $j$ alone gives buyer $i$ utility $H y_{ij}(\symbfit{v}_{-i}) + mb$, strictly exceeding both the upper bound $H y_{ij}(\symbfit{v}_{-i}) + (m - 1)b$ on every original base option and the nonpositive utility of every other added option. Buyer $i$ therefore buys item $j$ alone at price $p^H_j$. When $H(1 - y_{ij}(\symbfit{v}_{-i})) - mb < b$, we have $H(1 - y_{ij}(\symbfit{v}_{-i})) < (m + 1)b \leq 4m$, so nonnegativity of payments already gives total payment at least $H(1 - y_{ij}(\symbfit{v}_{-i})) - 4m$. Dropping the nonnegative contributions from $|U| \geq 2$ and summing over $U = \varnothing$ and $|U| = 1$ yields
\[
  \kappa_0 \mathrm{OPT}_3 \geq \mathrm{Rev}_{F_0}(M_0) + \rho N - \rho\,\mathrm{Cap}(M_0) - \frac{8mN}{H} = \rho N + \frac{\mathcal V^*(w)}{\kappa_1} - \frac{8mN}{H},
\]
proving the second inequality in \eqref{eq:high}. \qed

\smallskip
\noindent \textbf{Adding support points and rounding.} We now work in the scaled units where all values lie in $(0, 1]$. We consider mechanisms with nonnegative payments, which include every optimal mechanism by Section~\ref{sec:model-def} and have total payments in $[0, m]$ at every profile. Write $k' = K - 3$. When $k' > 0$, replace each draw from $F_w^{(3)}$ independently with probability $\zeta = \omega / (Nm)$ by a uniform draw from $\{a / ((k' + 1)H) : a \in [k']\}$, all strictly below $1/H$; when $k' = 0$, set $\zeta = 0$. Denote the resulting $K$-point distribution by $F_w^{(K)}$, and write $\mathrm{OPT}_K = \mathrm{OPT}(F_w^{(K)}; n, m)$.

To extend any nonnegative-payment mechanism under $F_w^{(3)}$ to $F_w^{(K)}$, offer only the zero option whenever an opponent reports a new value. When all opponents report old values, keep the original menu on old types, and assign each type containing a new value a utility-maximizing option among the original menu entries and the zero option. By DSIC and ex-post IR, old types keep their original choices, payments stay nonnegative, and supply holds because at most one buyer receives items when any new value appears. Conversely, restricting a mechanism under $F_w^{(K)}$ to the three old values preserves supply, DSIC, ex-post IR, and nonnegative payments. Conditional on no coordinate drawing a new value, the report profile follows $(F_w^{(3)})^N$ and the two mechanisms agree. Because a new value appears with probability at most $N\zeta$ and total payments lie in $[0, m]$ in both markets, expected revenue changes by at most $m N\zeta \leq \omega$ in either direction, giving $|\mathrm{OPT}_K - \mathrm{OPT}_3| \leq \omega$.

Next, let $\delta_g$ be half the minimum distance between distinct points of $\{0\} \cup \operatorname{supp}(F_w^{(K)})$, and write $\pi_a$ for the probability of the $a$-th smallest support point of $F_w^{(K)}$. For an integer $\beta_g \geq 0$, set $q_g = 2^{-\beta_g}$ and $e_g = K q_g$, and require
\begin{equation}\label{eq:grid}
  e_g \leq \frac{1}{2}\min\bigl\{\delta_g,\; \min_{a \in [K]} \pi_a\bigr\}, \qquad L_g = nm^2\left(\frac{2}{\delta_g^2} + K\right)e_g \leq \omega.
\end{equation}
Round every support point and probability of $F_w^{(K)}$ down to an integer multiple of $q_g$, and add the leftover probability mass to the top support point $1$. Because the total leftover mass is less than $K q_g = e_g$, every value and probability changes by at most $e_g$, and all $K$ probabilities stay positive. Pairwise gaps among $\{0\} \cup \operatorname{supp}(\widetilde F_w)$ stay at least $2\delta_g - 2e_g \geq \delta_g$, and the top support point remains $1$. The resulting distribution $\widetilde F_w$ therefore has $K$ distinct support points in $(0, 1]$ with finite binary expansions.

Given a feasible DSIC, ex-post IR mechanism with nonnegative payments on either $F_w^{(K)}$ or $\widetilde F_w$, copy its outcomes to the corresponding report labels on the other support. For fixed opponents' reports, let $\symbfit{t} \in (0, 1]^m$ denote the buyer's value vector on the destination support and write $(\symbfit{x}(\symbfit{t}), s(\symbfit{t}))$ for the copied outcome. Because each coordinate of $\symbfit{t}$ differs from its source value by at most $e_g$ and allocations lie in $[0, 1]$, every IC slack and every IR utility drops by at most $m e_g$. Set $\alpha_0 = 2m e_g / \delta_g^2$ and define the repaired mechanism at each fixed opponent profile by
\begin{equation}\label{eq:round-repair}
  \symbfit{x}'(\symbfit{t}) = \frac{\symbfit{x}(\symbfit{t}) + \alpha_0 \symbfit{t}}{1 + n\alpha_0}, \qquad s'(\symbfit{t}) = \frac{s(\symbfit{t}) + \alpha_0\|\symbfit{t}\|_2^2 / 2}{1 + n\alpha_0}.
\end{equation}
In the quadratic auxiliary menu $(\symbfit{t}, \|\symbfit{t}\|_2^2 / 2)$, true type $\symbfit{t}$ reporting $\symbfit{t}'$ earns $\symbfit{t} \cdot \symbfit{t}' - \|\symbfit{t}'\|_2^2 / 2 = \|\symbfit{t}\|_2^2 / 2 - \|\symbfit{t} - \symbfit{t}'\|_2^2 / 2$, so both truthful utility and the strict gain over any distinct report $\symbfit{t}' \neq \symbfit{t}$ are at least $\delta_g^2 / 2$. Multiplying by $\alpha_0$ adds at least $\alpha_0 \delta_g^2 / 2 = m e_g$ in the numerator of \eqref{eq:round-repair}, restoring DSIC and ex-post IR with nonnegative payments, while supply holds because $(1 + \alpha_0 \sum_{i=1}^n t_{ij}) / (1 + n\alpha_0) \leq 1$.

At fixed report labels, $|t_j - n x_j(\symbfit{t})| \leq n$ bounds each allocation shift $|x'_j(\symbfit{t}) - x_j(\symbfit{t})|$ by $n\alpha_0$. Letting $S \in [0, m]$ denote either one buyer's payment or the total payment before repair and $A \in [0, nm/2]$ the corresponding auxiliary payment, formula \eqref{eq:round-repair} shifts $S$ by $\alpha_0(A - nS)/(1 + n\alpha_0)$, whose magnitude is at most $nm\alpha_0$. We couple the $N$ coordinates independently so that each label matches with its common probability mass under $F_w^{(K)}$ and $\widetilde F_w$. The two coupled profiles then disagree in at least one coordinate with probability at most $N K e_g$. Because total payments on both sides lie in $[0, m]$, expected revenue shifts by at most $nm\alpha_0 + m N K e_g = L_g \leq \omega$, and every allocation and payment at fixed labels also shifts by at most $\omega$. Applying this repair in both directions gives $|\mathrm{OPT}(\widetilde F_w; n, m) - \mathrm{OPT}_K| \leq \omega$.

\subsection{Proof of Theorem~\ref{thm:bridge}}\label{app:bridge}

We first exhibit a single grid exponent $\beta_g$ satisfying \eqref{eq:grid} for every $w \in \mathcal I_w$. In $\{0\} \cup \operatorname{supp}(F_w^{(K)})$, adjacent points up to $1/H$ are spaced $1/((K - 2)H)$ apart, the gap between $1/H$ and $b/H$ is $\Delta / H$, and the gap $1 - b/H$ exceeds $1/H$ because $H > 3$ and $b < 2$. Using $\Delta \geq z^m$ from Appendix~\ref{app:menu-bounds} and $H = z^{-200N}$ gives
\[
  \delta_g = \frac{\min\{1/(K - 2),\; \Delta\}}{2H} \geq \frac{z^{200N + m}}{2(K - 2)} \geq \frac{z^{201N}}{2K}.
\]
Before rounding, $1 - \zeta \geq 1/2$, $\rho \geq 1/4$, and $H + \rho \leq 2H$ give the top label mass at least $1/(16H)$, while $1 - \pi \geq 1/2$ and $p, q \geq z/2$ give each base label mass at least $z/8$. When $K > 3$, each added label has mass $\omega / [Nm(K - 3)]$, so $\min_{a \in [K]} \pi_a \geq \omega / (16NmK)$.

Choose $\beta_g = 100000 N^3 + 3\lceil \log_2 K \rceil = O(N^3 + \log K)$, so $q_g = 2^{-\beta_g} = z^{1000N} 2^{-3\lceil \log_2 K \rceil}$ and $e_g = K q_g \leq z^{1000N} / K^2$. Because $500N^3 z < 1/4$, we have $e_g \leq z^{201N}/(4K) \leq \delta_g / 2$ and $e_g \leq \omega / (32NmK) \leq (\min_a \pi_a)/2$, while
\[
  L_g \leq nm^2\bigl(8K^2 z^{-402N} + K\bigr)\frac{z^{1000N}}{K^2} \leq 9N^2 z^{598N} < z^{500N} = \omega.
\]
Thus \eqref{eq:grid} holds uniformly across $w \in \mathcal I_w$, and for any rational $w$ all values and probabilities of $\widetilde F_w$ can be computed by exact integer division.

Fix now any grid satisfying \eqref{eq:grid}. By Appendix~\ref{app:menu-bounds} and \eqref{eq:tau-bounds}, $Z^n \leq 2$, $z^{102N} \leq \tau \leq z^{100N}$, and $(1 - \pi)^N \geq 1 - N\pi \geq 1/2$, which imply $1 \leq \kappa_1 \leq z^{-110N}$ and $H \leq \kappa_0 \leq 2H$. Applying the upper bound of Lemma~\ref{lem:high} to an optimal mechanism under $F_w^{(3)}$, bounding $\mathcal V(M_0) \leq \mathcal V^*(w)$ by Lemma~\ref{lem:project}, and combining with the lower bound of Lemma~\ref{lem:high} yields
\begin{equation}\label{eq:three-revenue}
  \left|\kappa_0 \mathrm{OPT}_3 - \rho N - \frac{\mathcal V^*(w)}{\kappa_1}\right| \leq \frac{12m N^2}{H}.
\end{equation}
By Appendix~\ref{app:third-grid}, $|\mathrm{OPT}(\widetilde F_w; n, m) - \mathrm{OPT}_3| \leq 2\omega$, so $|\widehat R - \mathrm{OPT}(\widetilde F_w; n, m)| \leq \omega$ implies $|\widehat R - \mathrm{OPT}_3| \leq 3\omega$. Multiplying \eqref{eq:three-revenue} by $\kappa_1$ and using $H = z^{-200N}$, $\omega = z^{500N}$, and $500N^3 z < 1/4$ gives
\[
  \begin{aligned}
  \bigl|\kappa_1(\kappa_0 \widehat R - \rho N) - \mathcal V^*(w)\bigr| &\leq \kappa_1\left(\frac{12m N^2}{H} + 3\kappa_0\omega\right) \\
  &\leq 12m N^2 z^{90N} + 6z^{190N} < \delta,
  \end{aligned}
\]
which proves \eqref{eq:bridge-value}.

Finally, fix any exact optimal mechanism $M$ under $\widetilde F_w$. Repairing $M$ to $F_w^{(K)}$ via \eqref{eq:round-repair} and restricting to the three original labels produces a feasible mechanism under $F_w^{(3)}$ of expected revenue $R_3$. Because both the mechanism's revenue and the market optimum shift by at most $\omega$ at each step, we have $R_3 \geq \mathrm{OPT}_3 - 4\omega$. Restricting further to the two base labels and multiplying payments by $H$ gives a feasible base mechanism $M_0$. Subtracting the upper bound of \eqref{eq:high} for $R_3$ from the lower bound of \eqref{eq:high} for $\mathrm{OPT}_3$ gives
\[
  \begin{aligned}
  0 \leq u_0 = \mathcal V^*(w) - \mathcal V(M_0) &\leq \kappa_1\left(\frac{24m N^2}{H} + 4\kappa_0\omega\right) \\
  &\leq 24m N^2 z^{90N} + 8z^{190N} < \delta < 1.
  \end{aligned}
\]
Applying Lemma~\ref{lem:project} to $M_0$ yields a single feasible capacity table $\mathcal Y$ with $\mathcal V(\mathcal Y) \geq \mathcal V(M_0) \geq \mathcal V^*(w) - \delta$. Between $M$ and $M_0$, only the repair \eqref{eq:round-repair} alters base-profile outcomes, shifting each allocation by at most $\omega$ and each payment after multiplying by $H$ by at most $H\omega$. Combining this shift with \eqref{eq:repair} bounds both differences in \eqref{eq:bridge-point} across all base profiles, buyers, and items by
\[
  H\omega + 500nm^2 z^{80N} u_0 \leq z^{300N} + 500nm^2 z^{80N} < \delta,
\]
completing the proof of Theorem~\ref{thm:bridge}. \qed

\section{Proofs for Section~\ref{sec:stability}}\label{app:stability}

\smallskip
\noindent \textbf{Proof of Lemma~\ref{lem:records}.} Under $F_0$, a base profile $\symbfit{v}$ with low sets $L_1, \dots, L_n$ has probability $z^{\sum_{i=1}^n |L_i|} / Z^n$. For a fixed record $S$, each recorded buyer $i \in S$ contributes $z^{|L_i|}$, while summing over all bundle reports $L_k \in B$ of each unrecorded buyer $k \notin S$ contributes $\sum_{L \in B} z^{|L|} = Z_B$. Independence across buyers gives $\Pr[S(\symbfit{v}) = S] = \mu(S) / Z^n$, and conditional on $S(\symbfit{v}) = S$ the unrecorded buyers' low sets are independent draws from $B$ with probabilities $z^{|L|} / Z_B$.

To see that \eqref{eq:record-average} does not depend on $k \notin S$, take any $k, k' \notin S$ and let $\sigma$ be the transposition swapping $k$ and $k'$. Because $k$ and $k'$ have the same conditional report distribution given $S$ and $\lambda\sigma^{-1}$ remains uniform and independent of $\symbfit{v}$, the map $(\lambda, \symbfit{v}) \mapsto (\lambda\sigma^{-1}, \sigma\symbfit{v})$ preserves their joint conditional law given $S$. Moreover, $(\lambda\sigma^{-1})(\sigma\symbfit{v}) = \lambda\symbfit{v}$ and $(\lambda\sigma^{-1})k' = \lambda k$, so \eqref{eq:record-average} yields the same pair for $k$ and $k'$. Because every menu pair in $\mathcal Y$ satisfies the linear inequalities \eqref{eq:region}, their expectation $(\symbfit{y}(S), \eta(S))$ satisfies \eqref{eq:region} as well, as does $(\symbf{0}, 0)$ when $n_B(S) = 0$.

Next, take any selective buyer $i \in S$. Conditioning on $S(\symbfit{v}) = S$ fixes buyer $i$'s report at $L_i$, whereas conditioning on $S(\symbfit{v}) = S - i$ draws buyer $i$'s report from $B$; in both cases, the opponent profile $\symbfit{v}_{-i}$ has the same distribution. Because $(\lambda\symbfit{v})_{-\lambda i}$ depends only on $\lambda$ and $\symbfit{v}_{-i}$, applying \eqref{eq:record-average} at $S - i$ with $k = i$ gives
\begin{equation}\label{eq:selective-average}
  \mathbb E_{\lambda,\, \symbfit{v} \mid S}\Bigl[\mathcal Y_{\lambda i}\bigl((\lambda\symbfit{v})_{-\lambda i}\bigr)\Bigr] = \bigl(\symbfit{y}(S - i), \eta(S - i)\bigr).
\end{equation}
At the permuted profile $\lambda\symbfit{v}$, buyer $\lambda i$ reports $L_i$, so linearity in Lemma~\ref{lem:menu} gives $\mathbb E_{\lambda, \symbfit{v} \mid S}[x^{\mathcal Y}_{\lambda i, j}(\lambda\symbfit{v})] = x_j(L_i; \symbfit{y}(S - i), \eta(S - i))$. Meanwhile, each unrecorded buyer $k \notin S$ reports in $B$ and receives full capacity in her menu, with conditional mean $y_j(S)$ by \eqref{eq:record-average}. \hypertarget{conditional-total-allocation}{}Summing over all $n$ buyers gives
\[
  \mathbb E_{\lambda,\, \symbfit{v} \mid S}\left[\sum_{i=1}^n x^{\mathcal Y}_{\lambda i, j}(\lambda\symbfit{v})\right] = n_B(S)y_j(S) + \sum_{i \in S} x_j\bigl(L_i; \symbfit{y}(S - i), \eta(S - i)\bigr) \leq 1,
\]
since $\sum_{a=1}^n x^{\mathcal Y}_{aj}(\lambda\symbfit{v}) \leq 1$ at every base profile, including when $n_B(S) = 0$. This proves \eqref{eq:record-supply}.

For the objective \eqref{eq:record-objective}, multiply each $(i, \symbfit{v}_{-i})$ term in \eqref{eq:capacity-lp} by $Z_B = \sum_{L_i \in B} z^{|L_i|}$ to form full base profiles $\symbfit{v}$:
\begin{equation}\label{eq:completed-profiles}
  Z_B \mathcal V(\mathcal Y) = \sum_{\symbfit{v}} z^{\sum_{k=1}^n |L_k|} \sum_{i : L_i \in B} \Pi\bigl(\mathcal Y_i(\symbfit{v}_{-i})\bigr).
\end{equation}
Replacing $\symbfit{v}$ by $\lambda\symbfit{v}$ in \eqref{eq:completed-profiles} leaves the sum unchanged for every permutation $\lambda$, and $(\lambda\symbfit{v})_a \in B$ holds precisely for $a = \lambda i$ with $L_i \in B$. We now average \eqref{eq:completed-profiles} over $\lambda$ and group profiles by $S = S(\symbfit{v})$. Each record $S$ carries total weight $\mu(S)$, and each of its $n_B(S)$ inner terms has conditional expectation $\Pi(S)$ by \eqref{eq:record-average} and the linearity of $\Pi$ in \eqref{eq:score}, which proves \eqref{eq:record-objective}.

Conversely, given any feasible record table, define a capacity table $\mathcal Y$ by setting $\mathcal Y_i(\symbfit{v}_{-i}) = (\symbfit{y}(P), \eta(P))$ for every buyer $i$ and opponent profile $\symbfit{v}_{-i}$, where $P$ is the record of selective buyers in $\symbfit{v}_{-i}$. Every entry of $\mathcal Y$ satisfies \eqref{eq:region}. At any base profile $\symbfit{v}$ with $S(\symbfit{v}) = S$, buyer $i$ sees $P = S$ when $L_i \in B$ and $P = S - i$ when $i \in S$. Item $j$'s total allocation therefore equals the left-hand side of \eqref{eq:record-supply} and is at most $1$. Thus $\mathcal Y$ is feasible, and every inner summand in \eqref{eq:completed-profiles} at $S(\symbfit{v}) = S$ equals $\Pi(S)$, which gives \eqref{eq:record-objective}. \qed

\smallskip
\noindent \textbf{Proof of Corollary~\ref{cor:rev-upper}.} For any record $P$, buyer $i \notin P$, and selective report $L \subseteq [m]$ with $|L| \geq r$, write $P + (i, L) = P \cup \{(i, L)\}$, which satisfies $\mu(P + (i, L)) = \mu(P) z^{|L|} / Z_B$. Summing over all $n_B(P)$ unrecorded buyers $i \notin P$ and all selective low sets $|L| \geq r$ gives
\begin{equation}\label{eq:extension-weight}
  \sum_{i \notin P} \sum_{|L| \geq r} \mu\bigl(P + (i, L)\bigr) = \mu(P) n_B(P) \xi, \qquad \xi = \frac{Z - Z_B}{Z_B} \leq 2^m z^r,
\end{equation}
since $Z_B \geq 1$ and each of the at most $2^m$ selective sets has $z^{|L|} \leq z^r$.

Each summand in $\langle E \rangle = \sum_{S \in \mathcal F} \mu(S) \sum_{i \in S} e(S - i)$ corresponds bijectively to a smaller record $P = S - i \in \mathcal F$, an unrecorded buyer $i \notin P$, and her selective low set $L = L_i$ with $P + (i, L) \in \mathcal F$. Because $e(P) \geq 0$, dropping the restriction $P + (i, L) \in \mathcal F$ and applying \eqref{eq:extension-weight} yields
\begin{equation}\label{eq:summed-error}
  \langle E \rangle = \sum_{P \in \mathcal F} e(P) \sum_{i \notin P} \sum_{\substack{|L| \geq r \\ P + (i, L) \in \mathcal F}} \mu\bigl(P + (i, L)\bigr) \leq \xi\langle n_B e \rangle.
\end{equation}
By the first inequality in \eqref{eq:stability}, $\langle \Delta_\Pi + E \rangle \geq (1 - \theta)\langle c \rangle \geq 0$. Combining \eqref{eq:summed-error} with the second inequality in \eqref{eq:stability} gives $\langle E \rangle \leq \xi\langle n_B e \rangle \leq 2m\xi\langle \Delta_\Pi + E \rangle + \xi\langle E \rangle$. Because $r \geq 2$, $m \leq N$, and $z = 2^{-100N^2}$, we have $4m 2^m z^{r-1} \leq 1$, which implies $4m\xi \leq z$ and $\xi \leq 1/2$. Thus $\langle E \rangle \leq [2m\xi / (1 - \xi)]\langle \Delta_\Pi + E \rangle \leq z\langle \Delta_\Pi + E \rangle$. Applying the first inequality in \eqref{eq:stability} once more together with $\theta \leq z$ from Appendix~\ref{app:menu-bounds} gives
\[
  \langle \Delta_\Pi \rangle = \langle \Delta_\Pi + E \rangle - \langle E \rangle \geq (1 - z)\langle \Delta_\Pi + E \rangle \geq (1 - z)(1 - \theta)\langle c \rangle \geq (1 - 2z)\langle c \rangle.
\]
Expanding $\Delta_\Pi$ from \eqref{eq:record-gaps} and rearranging proves \eqref{eq:revenue-upper}. \qed

\section{Proofs for Section~\ref{sec:revenue}}\label{app:revenue}

Section~\ref{app:completions} proves Lemma~\ref{lem:bottleneck}, derives the crowding-out formula \eqref{eq:load-saving} and increment cap \eqref{eq:increment-cap}, and proves Lemma~\ref{lem:completions} together with the cost-sharing identity across regular completions. Section~\ref{app:lp-w} establishes Theorem~\ref{thm:lp-w}, and Section~\ref{app:prime-encoding} proves Lemma~\ref{lem:reciprocal-encoding} and verifies the rounding error and bit-length bounds in Proposition~\ref{prop:rev-queries}.

\subsection{Tightest Items, Crowding-Out Load, and Completions}\label{app:completions}

\smallskip
\noindent \textbf{Proof of Lemma~\ref{lem:bottleneck}.} We first prove $4/(5n) \leq W(S) \leq 1/n_B(S) \leq 6/(5n)$ by induction on $|S|$ across $\mathcal F$, starting from $W(\varnothing) = 1/n$. Given $S \in \mathcal F$ with $1 \leq |S| \leq h$, suppose $4/(5n) \leq W(S - i) \leq 6/(5n)$ holds for every $i \in S$. Since $n = 4h^2 + 11 \geq 6h$, every item load satisfies $0 \leq L^j(S) \leq 6h/(5n) \leq 1/5$. By \eqref{eq:common-share} and $n - h \leq n_B(S) \leq n$, we obtain
\[
  \frac{4}{5n} \leq W(S) \leq \frac{1}{n_B(S)} \leq \frac{1}{n - h} \leq \frac{6}{5n}.
\]
Under the equal-capacity rule, item $j$ has unused supply $1 - [n_B(S)W(S) + L^j(S)] = \max_{k \in [m]} L^k(S) - L^j(S)$.

Suppose next that $I_{j_0}(S) = \varnothing$ for some $j_0 \in [m]$. Because $I_{j_0}(S - i) \subseteq I_{j_0}(S) = \varnothing$ for every $i \in S$, induction on $|S|$ within this case gives $W(S - i) = 1/n$ for all $i \in S$. Every item $k \in [m]$ therefore has load $L^k(S) = (|S| - |I_k(S)|)/n$, so the maximum load is $|S|/n$, attained precisely when $I_k(S) = \varnothing$. Equation \eqref{eq:common-share} then gives $W(S) = (1 - |S|/n)/(n - |S|) = 1/n$, and every item $k \notin J(S)$ has $|I_k(S)| \geq 1$ and unused supply $|I_k(S)|/n \geq 1/n > 3/(5n)$.

Suppose finally that $I_j(S) \neq \varnothing$ for every $j \in [m]$. As shown in Section~\ref{sec:multigraph-class}, at least $2m - \ell(S) \geq h$ items satisfy $|I_j(S)| = 1$. Whenever $I_j(S) = \{i\}$, we have $I_j(S - i) = \varnothing$, so the previous case gives $W(S - i) = 1/n$ and $L^j(S) = \sum_{k \in S} W(S - k) - 1/n$. By contrast, every item $j$ with $|I_j(S)| \geq 2$ omits at least two terms from $\sum_{k \in S} W(S - k)$, each at least $4/(5n)$, so its load is at most $\sum_{k \in S} W(S - k) - 8/(5n)$. Hence $J(S) = \{j \in [m] : |I_j(S)| = 1\}$ has size at least $h$, and every $j \notin J(S)$ has unused supply at least $8/(5n) - 1/n = 3/(5n)$. \qed

\smallskip
\noindent \textbf{Proof of \eqref{eq:load-saving} and \eqref{eq:increment-cap}.} Whenever $\widehat d(P) > 0$ for some $P \in \mathcal F$, equation \eqref{eq:retained} requires $|J(P)| = 1$. Since $|J(P)| \geq h > 1$ when all $I_j(P)$ are nonempty, Lemma~\ref{lem:bottleneck} implies that $j_*(P)$ is the unique item with $I_j(P) = \varnothing$. We establish \eqref{eq:load-saving} using only $\widehat d(P) \geq 0$ and this implication, so the same formula applies to the prescribed increments $d(P)$ in Section~\ref{app:lp-w}. If some $I_j(S)$ is empty, then for every $j \in J(S)$ and every $i \in S$ we have $I_j(S - i) = \varnothing$. That forces $j_*(S - i) = j$ whenever $\widehat d(S - i) > 0$, and $\beta_j^j(L_i) = 0$ in \eqref{eq:beta} gives $c(S) = 0$.

Assume now that $I_j(S) \neq \varnothing$ for all $j \in [m]$. For any $k \in S$ with $\widehat d(S - k) > 0$, removing $k$ must create a unique empty set $I_{j_*(S-k)}(S - k) = \varnothing$, so $j_*(S - k)$ is the unique item with $I_j(S) = \{k\}$ and $|L_k| > r$. Fix any $j \in J(S)$, so $I_j(S) = \{i\}$ for a unique $i \in S$. Buyer $i$ contributes zero to $\sum_{k \in S} \beta_j^{j_*(S-k)}(L_k)\widehat d(S - k)$ because $a_j(L_i) = 0$ and $|L_i| > r$. Meanwhile, every $k \in S \mathbin{\backslash} \{i\}$ with $\widehat d(S - k) > 0$ has $|L_k| > r$, $j \notin L_k$ because $k \notin I_j(S)$, and $j_*(S - k) \neq j$ because $I_j(S) = \{i\} \neq \{k\}$, so \eqref{eq:beta} gives $\beta_j^{j_*(S-k)}(L_k) = 1$. Item $j$ therefore receives added demand $\sum_{k \in S} \widehat d(S - k) - \widehat d(S - i)$. If $S \in \mathcal R$, every $i \in S$ occurs once as $I_j(S) = \{i\}$, so maximizing over $j \in J(S)$ subtracts $d_*$. Otherwise $S \notin \mathcal R$, and the contrapositive of Section~\ref{sec:multigraph-class}'s equality check yields some $i \in S$ with $I_{j_1}(S) = I_{j_2}(S) = \{i\}$ on two distinct items $j_1, j_2 \in J(S)$. At $S - i$, both items have empty sets, so $|J(S - i)| \geq 2$ and $\widehat d(S - i) = 0$. Evaluating at $j = j_1$ then gives $c(S) = \sum_{k \in S} \widehat d(S - k)$, proving \eqref{eq:load-saving}. Finally, when $S \in \mathcal R$ and $P = S - i$, only $i$'s vertex item has $I_j(P) = \varnothing$ while the other $h - 1$ vertex items have $|I_j(P)| = 1$. The load gap at $P$ is therefore $1/n$, and dividing by $n_B(P) = n - h + 1$ in \eqref{eq:retained} proves \eqref{eq:increment-cap}. \qed

\smallskip
\noindent \textbf{Extension sum, Lemma~\ref{lem:completions}, and cost-sharing identity.} Write $d_*(S) = \min_{i \in S} \widehat d(S - i)$ for $S \in \mathcal R$. Adding $\sum_{S \in \mathcal R} \mu(S) d_*(S)$ to $\langle c \rangle$ in \eqref{eq:load-saving} leaves $\sum_{i \in S} \widehat d(S - i)$ across all $S \in \mathcal F$ having $I_j(S) \neq \varnothing$ for every $j \in [m]$. We group these terms by $P = S - i$. Whenever $\widehat d(P) > 0$, item $j_*(P)$ is the unique item with $I_j(P) = \varnothing$, so $P + (i', L) \in \mathcal F$ has no empty set if and only if $j_*(P) \in L$ and $r + 1 \leq |L| \leq \min\{m, \ell_* - \ell(P)\}$. Summing over all $n_B(P)$ labels $i' \notin P$ and retaining the $|L| = r + 1$ term $\binom{m - 1}{r} z^{r + 1} / Z_B = C_r b_0$ whenever $\ell(P) \leq \ell_0 = \ell_* - (r + 1)$ gives
\begin{equation}\label{eq:extension-cost}
  \langle c \rangle + \sum_{S \in \mathcal R} \mu(S) d_*(S) \geq C_r b_0 \sum_{P \in \mathcal F :\, \ell(P) \leq \ell_0} \mu(P) n_B(P) \widehat d(P),
\end{equation}
with equality whenever $\widehat d(P) = 0$ for all $P \in \mathcal F$ with $\ell(P) \neq \ell_0$, because $|L| = r + 1$ is the sole admissible size at $\ell(P) = \ell_0$.

To prove Lemma~\ref{lem:completions}, fix $S \in \mathcal R$, $G = G(S)$, $P = S - i$, and an unrecorded buyer $i' \notin P$. Forming $P \cup \{(i', L)\} \in \mathcal R$ requires $|L| = r + 1 > r$ so that $i'$ enters $I_j$ on every $j \in L$. Buyer $i'$ must report $i$'s vertex item low so no $I_j$ remains empty, and must report high on every item that already has $|I_j(P)| = 2$. For each $k \in P$, among the $1 + g_{ik}$ items with $I_j(P) = \{k\}$, she must report one item high and $g_{ik}$ items low so $k$ retains one vertex item. Conversely, any such choice yields $|L| = 1 + \sum_{k \in P} g_{ik} = r + 1$, assigns one vertex item to $i'$ and each $k \in P$, and gives $|I_j| = 2$ on all other items, producing a record in $\mathcal R$. There are $\prod_{k \in P} (1 + g_{ik}) = N_i(G)$ such sets $L$, and mapping $i \mapsto i'$ while fixing every $k \in P$ preserves all edge multiplicities and gives an isomorphism with $G$, proving Lemma~\ref{lem:completions}. Finally, let $\mathcal P = \{S - i : S \in \mathcal R,\; i \in S\}$ be the set of records admitting a regular completion, so every $P \in \mathcal P$ has $\ell(P) = \ell_0$. For fixed $P \in \mathcal P$ and $i \notin P$, that isomorphism gives every regular completion $S = P \cup \{(i, L)\} \in \mathcal R$ the same denominator $N_i(G(S))$ equal to the number of such completions. Because each completion has weight $\mu(S) = b_0 \mu(P)$, grouping by $(P, i)$ for any nonnegative function $v$ on $\mathcal P$ gives
\begin{equation}\label{eq:completion-cost}
  b_0 \sum_{P \in \mathcal P} \mu(P) n_B(P) v(P) = \sum_{S \in \mathcal R} \mu(S) \sum_{i \in S} \frac{v(S - i)}{N_i(G(S))}.
\end{equation}

\subsection{Proof of Theorem~\ref{thm:lp-w}}\label{app:lp-w}

By Lemma~\ref{lem:records}, we may optimize \eqref{eq:record-objective} over feasible record tables. Write $\mathcal V$ for the value of \eqref{eq:capacity-lp} associated with a given feasible record table, and set $\mathcal E = n Z_B 2^N z^{\ell_* + 1}$. In the sum below, mark one bundle buyer in $n$ ways with weight $Z_B$. Each of the other $n - 1$ buyers is either unrecorded with weight $Z_B \leq \sum_{k < r} \binom{m}{k}$ or recorded at some selective report $|L| \geq r$ with weight $1$, giving
\begin{equation}\label{eq:record-count}
  \sum_S n_B(S) Z_B^{n_B(S)} = n Z_B\left(Z_B + \sum_{|L| \geq r} 1\right)^{n - 1} \leq n Z_B\, 2^{m(n - 1)}.
\end{equation}
Because every record $S \notin \mathcal F$ has $\ell(S) \geq \ell_* + 1$ and $\Pi(S) \leq \bar y(S) \leq 1$, records outside $\mathcal F$ contribute at most $n Z_B 2^{m(n - 1)} z^{\ell_* + 1} \leq \mathcal E$ to \eqref{eq:record-objective}.

Combining this truncation bound with Corollary~\ref{cor:rev-upper} on $\mathcal F$ gives $Z_B \mathcal V - \mathcal V_0 \leq \theta\langle n_B \widehat d \rangle - (1 - 2z)\langle c \rangle + \mathcal E$. Substituting \eqref{eq:extension-cost} and enlarging the factor $1 - 2z$ on the nonnegative saving $\sum_{S \in \mathcal R} \mu(S) d_*(S)$ to $1$ makes the coefficient of $\mu(P) n_B(P) \widehat d(P)$ for $\ell(P) \leq \ell_0$ equal to $\theta - (1 - 2z)C_r b_0 = (-w + 2z C_r)b_0$. Since $w \geq 1/(2h)$ and $4h z C_r \leq 4h 2^m z < 1$, this coefficient is negative, allowing us to drop all terms with $\ell(P) < \ell_0$. At $\ell(P) = \ell_0$, we keep $-w b_0$ and bound the remainder $2z C_r b_0 z^{\ell_0} \leq 2 \cdot 2^m z^{\ell_* + 1}$, while for $\ell_0 < \ell(P) \leq \ell_*$ we have $\theta z^{\ell(P)} \leq 2^m z^{\ell_* + 1}$. Because those two ranges of $\ell(P)$ are disjoint and $\widehat d(P) \leq 1$, applying \eqref{eq:record-count} once across their union with $2^{m(n - 1)} \cdot 2^m = 2^N$ bounds their combined error by $2\mathcal E$, yielding
\begin{equation}\label{eq:truncated-upper}
  Z_B \mathcal V - \mathcal V_0 \leq \sum_{S \in \mathcal R} \mu(S) d_*(S) - w b_0 \sum_{P \in \mathcal F :\, \ell(P) = \ell_0} \mu(P) n_B(P) \widehat d(P) + 3\mathcal E.
\end{equation}
We now restrict the second sum in \eqref{eq:truncated-upper} to $\mathcal P$ and apply \eqref{eq:completion-cost} with $v = \widehat d$. Applying \eqref{eq:cost-sharing} at each $S \in \mathcal R$ then bounds the first two terms on the right-hand side of \eqref{eq:truncated-upper} by $\sum_{S \in \mathcal R} \mu(S) V[1 - w\sigma(G(S))]_+ = \Lambda\Gamma(w)$, proving the upper bound in \eqref{eq:revenue-approx}.

For the lower bound, set $d(P) = V$ for every $P \in \mathcal P$ whose regular completions have graph $G$ satisfying $w\sigma(G) < 1$, which is well-defined by Lemma~\ref{lem:completions}, and set $d(P) = 0$ for all other records $P$. Whenever $d(P) > 0$, let $j_*(P)$ be the unique item in $J(P)$, and when $d(P) = 0$, choose $j_*(P) \in [m]$ arbitrarily. We substitute $d$ for $\widehat d$ in \eqref{eq:crowding} to compute $c(S)$, set $(\symbfit{y}(S), \eta(S)) = (\symbf{0}, 0)$ for $S \notin \mathcal F$, and define on $\mathcal F$ the two-level record table
\begin{equation}\label{eq:revenue-table}
  y_0(S) = W(S) - \frac{c(S)}{n_B(S)}, \qquad y_j(S) = y_0(S) + \symbf{1}_{\{j \neq j_*(S)\}} d(S), \qquad \eta(S) = r y_0(S) + (r - 1)d(S).
\end{equation}
Since $n \geq 10(h + 1)$, we have $0 \leq c(S) \leq hV < 1/(9n)$, and Lemma~\ref{lem:bottleneck} gives $0 \leq y_0(S) \leq y_0(S) + d(S) \leq 6/(5n) + V \leq 2/n < 1$, so \eqref{eq:region} holds at every record. Moreover, every record with $d(P) > 0$ belongs to $\mathcal P$ and has cap $V$ in \eqref{eq:retained}, so $\widehat d(P) = d(P)$ everywhere on $\mathcal F$.

We now check supply \eqref{eq:record-supply} at every record $S$. When $S \in \mathcal F$, lowering $y_0(S)$ by $c(S)/n_B(S)$ reduces bundle-buyer demand on every item by $c(S)$, while $y_0(S - i) \leq W(S - i)$ ensures that the base portion $a_j(L_i)y_0(S - i)$ in \eqref{eq:beta} is at most $a_j(L_i)W(S - i)$. If $d(S) > 0$, then $S \in \mathcal P$ has $|S| = h - 1$, so $|S - i| = h - 2$ gives $d(S - i) = 0$ for all $i \in S$ and $c(S) = 0$. Item $j_*(S)$ then receives no increment, whereas every $j \neq j_*(S)$ has slack at least $1/n = n_B(S)V$ to absorb $n_B(S)d(S)$. If $d(S) = 0$, increments come only from selective buyers $i \in S$. On $j \in J(S)$ they sum to at most $c(S)$, which the bundle buyers have already freed, and on $j \notin J(S)$ they sum to at most $hV < 3/(5n)$, within the slack of Lemma~\ref{lem:bottleneck}. When $S \notin \mathcal F$, bundle buyers receive zero, and any selective buyer $i \in S$ with nonzero allocation must have $S - i \in \mathcal F$, forcing $|S| \leq h + 1$. At most $h + 1$ buyers then receive at most $2/n$ each on item $j$, and $2(h + 1)/n < 1$. Thus \eqref{eq:revenue-table} is feasible. By \eqref{eq:twoprofit}, $\Pi(S) = W(S) - c(S)/n_B(S) + \theta d(S)$ on $\mathcal F$ and $\Pi(S) = 0$ outside $\mathcal F$. Because $d(P) = 0$ whenever $\ell(P) \neq \ell_0$, equality holds in \eqref{eq:extension-cost}, and combining \eqref{eq:unit-cost}, \eqref{eq:completion-cost}, and equality in \eqref{eq:cost-sharing} yields
\[
  \begin{aligned}
  Z_B \mathcal V - \mathcal V_0
  &= \theta\langle n_B d \rangle - \langle c \rangle \\
  &= \sum_{S \in \mathcal R} \mu(S)\left[\min_{i \in S} d(S - i) - w \sum_{i \in S} \frac{d(S - i)}{N_i(G(S))}\right] \\
  &= \Lambda\Gamma(w),
  \end{aligned}
\]
proving the lower bound in \eqref{eq:revenue-approx} via Lemma~\ref{lem:records}. \qed

\subsection{Prime Encoding and Numerical Recovery}\label{app:prime-encoding}

\smallskip
\noindent \textbf{Proof of Lemma~\ref{lem:reciprocal-encoding}.} Assign a distinct odd prime $q_e$ to each edge $e \in E(D)$, and for every $i \in [h_0]$ set
\begin{equation}\label{eq:edge-primes}
  \delta_i = 1 + \sum_{e \ni i} (q_e - 1), \qquad Q_i = 2 \prod_{e \ni i} q_e, \qquad Q = \max_{i \in [h_0]} Q_i.
\end{equation}
Here $\delta_i$ is the degree at $X_i$ reserved for one matching edge and the incident edges of $D$, and $Q_i$ is their product contribution. Expanding $\prod_{e \ni i} (1 + (q_e - 1))$ gives $1 \leq \delta_i \leq Q_i / 2$, and each $Q_i$ has at most three odd prime factors because $D$ is subcubic. Set $B_0 = (1000 h_0 Q)^2$, choose $h_0$ primes $p_1, \dots, p_{h_0} > B_0^5$ lying in an interval of length less than $B_0 / 2$ with $|p_i - p_k| > 2Q$ for all $i \neq k$, let $r$ be the smallest even integer at least $\max_i p_i + B_0$, and set $b_i = r + 1 - p_i$. Because $B_0$ is a multiple of $4$ and every $p_i$ is odd, we obtain
\begin{equation}\label{eq:vertex-primes}
  r = \max_{i \in [h_0]} p_i + B_0 + 1, \qquad B_0 \leq b_i \leq 2B_0, \qquad |b_i - b_k| > 2Q\ (i \neq k), \qquad p_i > 0.9r.
\end{equation}
Since $h = 2h_0 + 3 \leq 4h_0$, $n = 4h^2 + 11 \leq 70 h_0^2$, and $r > B_0^5$, condition \eqref{eq:dimensions} holds with $r > h$ and $m = h(r + 2)/2 > 162n^2$.

To find these primes deterministically in polynomial time, let $\pi_{\mathrm{pr}}(x)$ count primes up to $x$. For every integer $x \geq 4$, multiplying $(x + j)/j \geq 2$ over $1 \leq j \leq x$, with strict inequality for $j < x$, gives $2^x < \binom{2x}{x}$. Meanwhile, $\lfloor 2x / p^k \rfloor - 2\lfloor x / p^k \rfloor \in \{0, 1\}$ implies that each prime $p \leq 2x$ contributes a prime-power factor at most $2x$ to $\binom{2x}{x}$, so $\binom{2x}{x} \leq (2x)^{\pi_{\mathrm{pr}}(2x)}$ and $\pi_{\mathrm{pr}}(2x) > x / \log_2(2x)$. Setting $x = (10 h_0)^2$ gives $\pi_{\mathrm{pr}}(200 h_0^2) > 10 h_0$, supplying $|E(D)| \leq 3h_0 / 2$ odd primes $q_e \leq 200 h_0^2$ by trial division, so $Q$ and $B_0$ are bounded by a polynomial in $h_0$. Setting $x = B_0^6$ and using $\log_2(2B_0^6) \leq \sqrt{B_0}$ for $\sqrt{B_0} = 1000 h_0 Q \geq 4000$ shows that $(B_0^5, 2B_0^6]$ contains more than $(\sqrt{B_0} - 1)B_0^5$ primes. Partitioning them by the pair $(\lfloor 2p / B_0 \rfloor,\; p \bmod (2Q + 1))$ creates at most $(4B_0^5 + 1)(2Q + 1) \leq 15 Q B_0^5$ classes, and since $\sqrt{B_0} - 1 > 15 h_0 Q$, some class contains at least $h_0$ primes. Its first coordinate bounds their span below $B_0 / 2$, its second separates them by at least $2Q + 1$, and trial division up to $2B_0^6$ constructs them deterministically in time polynomial in $h_0$, giving $r \leq 2B_0^6 + B_0 + 1$.

Introduce now $h = 2h_0 + 3$ named vertices $X_1, \dots, X_{h_0}, Y_1, \dots, Y_{h_0}, H_1, H_2, H_3$, and set $s_0 = \sum_{i=1}^{h_0} (2b_i - \delta_i)$, $a_{\triangle} = (r - s_0)/2$, and $c_{\triangle} = (r + s_0)/2$. Because each $\delta_i$ is odd and $h_0$ is even, $s_0$ is an even integer satisfying $0 < s_0 \leq 4h_0 B_0 < r$, so $a_{\triangle}$ and $c_{\triangle}$ are positive integers. We prescribe the following positive multiplicities, leaving the matching partners in the fourth row of Table~\ref{tab:prime-multiplicities} open:

\par\nobreak\smallskip\nobreak
\noindent\begin{minipage}{\linewidth}
\centering
\captionsetup{type=table,position=above,skip=4pt}
\caption{Prescribed edge multiplicities in the construction of Lemma~\ref{lem:reciprocal-encoding}.}\label{tab:prime-multiplicities}
\small
\renewcommand{\arraystretch}{1.15}
\setlength{\tabcolsep}{5pt}
\begin{tabularx}{\linewidth}{@{}L{.31\linewidth}L{.20\linewidth}Y@{}}
\toprule
\textbf{Vertex pair} & \textbf{Multiplicity} & \textbf{Role in construction} \\
\midrule
$X_i Y_i$ & $p_i - 1$ & Identify the vertex pair for $i \in [h_0]$ \\
$Y_i H_1,\ X_i H_1$ & $b_i,\ b_i - \delta_i$ & Absorb residual degree of $(X_i, Y_i)$ \\
$X_i X_k$ for $e = ik \in E(D)$ & $q_e - 1$ & Fix multiplicities on edges of $D$ \\
One further neighbor of each $X_i$ & $1$ & Reserve one unit of degree for the matching \\
$H_1 H_2,\ H_1 H_3,\ H_2 H_3$ & $a_{\triangle},\ a_{\triangle},\ c_{\triangle}$ & Balance degrees of $H_1, H_2, H_3$ \\
\bottomrule
\end{tabularx}
\end{minipage}\par\smallskip

Under these multiplicities, each $Y_i$ has degree $(p_i - 1) + b_i = r$, each $X_i$ has degree $(p_i - 1) + (b_i - \delta_i) + \delta_i = r$, $H_1$ has degree $s_0 + 2a_{\triangle} = r$, and $H_2, H_3$ have degree $a_{\triangle} + c_{\triangle} = r$. Set $P_i = 1 + b_i$, $T_i = (P_i - \delta_i)Q_i$, $N_{H_1} = (1 + a_{\triangle})^2 \prod_{i=1}^{h_0} P_i(P_i - \delta_i)$, and $N_{H_2} = N_{H_3} = (1 + a_{\triangle})(1 + c_{\triangle})$. Regardless of which non-edge partners fill the \hyperref[tab:prime-multiplicities]{fourth row}, the products in \eqref{eq:completion-counts} at $Y_i$ and $X_i$ equal $p_i P_i$ and $p_i T_i$, so we define $\sigma_*$ and $C$ directly from $D$ by
\begin{equation}\label{eq:target-sum}
  \sigma_* = \sum_{i=1}^{h_0} \frac{1}{p_i}\left(\frac{1}{P_i} + \frac{1}{T_i}\right) + \sum_{j=1}^3 \frac{1}{N_{H_j}},
\end{equation}
\begin{equation}\label{eq:target-multiplicity}
  C = \frac{m!}{(a_{\triangle}!)^2 c_{\triangle}!\, \prod_{i=1}^{h_0} \bigl[(p_i - 1)!\, b_i!\, (b_i - \delta_i)!\bigr] \prod_{e \in E(D)} (q_e - 1)!}.
\end{equation}
Each prescribed product multiplies at most $h - 1$ integers in $\{1, \dots, r + 1\}$ whose decrements sum to $r$, so each divides $(r + 1)!^{h - 1}$ and lies in $[1, 2^r]$, giving $R\sigma_* \in \mathbb Z$ and $h 2^{-r} \leq \sigma_* \leq h$. Together with the $h$ vertex items and $h_0 / 2$ unit matching edges, whose factorials equal $1!$, the factorials in \eqref{eq:target-multiplicity} partition $h + hr/2 = m$ items, so $C$ is a positive integer. Every perfect matching of $\overline D$ fills the \hyperref[tab:prime-multiplicities]{fourth row} to yield multigraphs with $\sigma(G) = \sigma_*$ and $C_G = C$.

Conversely, let $G$ be any loopless $r$-regular multigraph on $[h]$ with $\sigma(G) = \sigma_*$. From \eqref{eq:edge-primes}, \eqref{eq:vertex-primes}, and $B_0 = (1000 h_0 Q)^2$, we have $T_i \geq 2(P_i - Q) > P_i$, $b_i \geq B_0 \geq 2Q$, and $p_i > B_0^5$, which give
\begin{equation}\label{eq:product-bounds}
  P_i < T_i \leq (2B_0 + 1)Q, \qquad 2T_i \leq b_i P_i, \qquad 54 T_i < p_i.
\end{equation}
In \eqref{eq:target-sum}, the two terms containing $p_i$ combine into $(P_i + T_i)/(p_i P_i T_i)$ with $0 < P_i + T_i < p_i$. No other denominator in \eqref{eq:target-sum} is divisible by $p_i$, since the primes $p_k$ are distinct and every factor in $N_{H_j}$ is at most $1 + c_{\triangle} < 0.9r < p_i$. Thus $p_i$ divides the reduced denominator of $\sigma_* = \sigma(G)$, so some edge in $G$ satisfies $p_i \mid (1 + g_{uv})$. Since $1 + g_{uv} \leq r + 1 < 2p_i$, that edge has $g_{uv} = p_i - 1 > r/2$. Selecting one such pair for each $i \in [h_0]$ yields $h_0$ pairwise disjoint pairs and leaves three remaining vertices. Write $t_j$ for the total multiplicity from the $j$th remaining vertex to the $h_0$ pairs and $g'_{jk}$ for the multiplicities among the three remaining vertices. Then $\sum_{j=1}^3 t_j \leq \sum_{i=1}^{h_0} 2b_i \leq 4h_0 B_0$, and $2g'_{12} = r - t_1 - t_2 + t_3$ together with its cyclic permutations and $100(4h_0 B_0 + 2) \leq r$ yields
\begin{equation}\label{eq:triangle-bounds}
  0.49r \leq 1 + g'_{jk} \leq 0.51r \qquad \text{for } 1 \leq j < k \leq 3.
\end{equation}
Hence no edge outside the $h_0$ chosen pairs can have multiplicity $p_i - 1 > 0.9r - 1$, each $p_i - 1$ occurs once, and the three remaining vertices contribute at most $3/(0.49r)^2 < 27/r^2$ to $\sigma(G)$, with \eqref{eq:triangle-bounds} holding for $(1 + a_{\triangle}, 1 + c_{\triangle})$ as well.

Fix now $i \in [h_0]$, write $b = b_i$ and $P = P_i = b + 1$, and let $U, V'$ be the two endpoint products of the $i$th pair after dividing out $p_i$. Each endpoint has remaining degree $b$, and sending all $b$ units to one neighbor gives product $P$. Splitting $b$ across two or more neighbors gives product at least $\min_{1 \leq s \leq b - 1} (1 + s)(1 + b - s) = 2b$, since merging two positive parts $u, v$ lowers $(1 + u)(1 + v)$ to $1 + u + v$. If both endpoints split $b$, then \eqref{eq:product-bounds} gives $1/U + 1/V' \leq 1/b = 1/P + 1/(bP) \leq 1/P + 1/(2T_i)$. Otherwise, one endpoint has product $U = P$. Multiplying $\sigma(G) = \sigma_*$ by $p_i$ and reducing modulo $p_i$ isolates $(1/P + 1/V') \equiv (1/P + 1/T_i) \pmod{p_i}$, since all other denominators are coprime to $p_i$ and every factor of $U, V'$ is at most $P < p_i$. Thus $V' \equiv T_i \pmod{p_i}$, and $0 < T_i < p_i$ forces either $V' = T_i$ or $V' \geq T_i + p_i > 2T_i$. In every case, $1/(p_i U) + 1/(p_i V') \leq 1/(p_i P_i) + 1/(p_i T_i)$, and any pair not attaining $\{U, V'\} = \{P_i, T_i\}$ loses at least $1/(2p_i T_i) > 27/r^2$ by \eqref{eq:product-bounds}, exceeding the entire three-vertex contribution. Equality $\sigma(G) = \sigma_*$ therefore forces $\{U, V'\} = \{P_i, T_i\}$ at every $i \in [h_0]$ and forces the three remaining vertices to match their prescribed reciprocal sum. Since $P_i < T_i$, this uniquely distinguishes $Y_i$ with product $p_i P_i$ and one remaining neighbor at multiplicity $b_i$ from $X_i$ with product $p_i T_i$.

Next, let $w_1, \dots, w_s \geq 1$ be the remaining positive multiplicities at $X_i$, with sum $b$ and largest entry $b - d'$. Using $\sum_j w_j^2 \leq b(b - d')$, we obtain $T_i = \prod_{j=1}^s (1 + w_j) \geq P + \frac{1}{2}(b^2 - \sum_j w_j^2) \geq P + bd'/2$. Since $T_i \leq P(Q_i - 1) + P - Q_i < P Q_i$ and $b > Q_i - 1$, it follows that $d' \leq 2P(Q_i - 1)/b < 2Q_i$. Setting $Q' = T_i / (P - d') \in \mathbb Z$ and using $P > 4Q^2$ gives $P - d' > P/2$ and $Q' < 2Q_i$, so $d'Q' < 4Q^2 < P$ and $\delta_i Q_i < Q^2 < P$. Both subtracted fractions in
\[
  \frac{T_i}{P} = Q' - \frac{d' Q'}{P} = Q_i - \frac{\delta_i Q_i}{P}
\]
therefore lie in $[0, 1)$, so taking ceilings gives $Q' = \lceil T_i / P \rceil = Q_i$ and hence $d' = \delta_i$. The remaining factors at $X_i$ have product $Q_i$ and decrements summing to $\delta_i$. Factoring any composite $uv$ into $u, v > 1$ strictly reduces that decrement sum by $(u - 1)(v - 1)$, whereas the prime factorization of $Q_i$ in \eqref{eq:edge-primes} already has decrement sum $\delta_i$. All remaining factors at $X_i$ are therefore prime, fixing its remaining multiplicities as $b_i - \delta_i$, one $1$, and $\{q_e - 1 : e \ni i\}$.

By \eqref{eq:vertex-primes}, the intervals $[b_i - \delta_i, b_i]$ are pairwise disjoint and lie strictly above every $q_e - 1$ and $1$, so all $2h_0$ edges of multiplicities $b_i$ and $b_i - \delta_i$ must go to the three remaining vertices. Suppose at least two of the three remaining vertices received edges from $\bigcup_{i=1}^{h_0} \{X_i, Y_i\}$. One would receive multiplicity at least $B_0 - Q$ and a second would receive at least $1$, so \eqref{eq:triangle-bounds} would bound their three-vertex reciprocal sum by
\[
  \frac{1 + 1/2 + 1/(1 + B_0 - Q)}{(0.49r)^2} \leq \frac{31/20}{(0.49r)^2} < \frac{2}{(0.51r)^2} \leq \frac{1}{N_{H_2}} + \frac{1}{N_{H_3}},
\]
contradicting equality of the three-vertex totals. Hence a unique vertex $H_1$ among the three meets $\bigcup_{i=1}^{h_0} \{X_i, Y_i\}$, saturating $g_{Y_i H_1} = b_i$, $g_{X_i H_1} = b_i - \delta_i$, and the triangle multiplicities $(a_{\triangle}, a_{\triangle}, c_{\triangle})$. Because every $Y_k$ now has full degree $r$ and no further edge from $X_k$ can meet $\{H_1, H_2, H_3\}$, all remaining edges at $X_1, \dots, X_{h_0}$ lie inside $\{X_1, \dots, X_{h_0}\}$. For each $e = ik \in E(D)$, the even multiplicity $q_e - 1$ appears only at $X_i$ and $X_k$, forcing $g_{X_i X_k} = q_e - 1$. The single remaining unit at each $X_i$ must then join pairs along non-edges of $D$, so the unit edges of $G$ determine a perfect matching of $\overline D$. Conversely, each perfect matching of $\overline D$ and each bijection from $\{X_1, \dots, Y_{h_0}, H_1, H_2, H_3\}$ to $[h]$ produces a labeled multigraph with $\sigma(G) = \sigma_*$ and $C_G = C$. Because $G$ recovers the matching and every vertex name except the order of $H_2$ and $H_3$, each such labeled multigraph arises twice, proving \eqref{eq:matching-weight}. Since $r$ is polynomial in $h_0$, both $\sigma_*$ and $C$ are computed in deterministic polynomial time. \qed

\smallskip
\noindent \textbf{Rounding error and polynomial time in Proposition~\ref{prop:rev-queries}.} Because $h, r$, and $F_0$ are identical at $w_-$ and $w_+$, both markets share the same $Z_B, \mathcal V_0$, and $\Lambda$. Applying \eqref{eq:bridge-value} and \eqref{eq:revenue-approx} at each $w \in \{w_-, w_+\}$ gives $|Y(w) - \mathcal V_0 - \Lambda\Gamma(w)| \leq 3n Z_B 2^N z^{\ell_* + 1} + Z_B \delta$. Since $V \geq 1/n^2$ and $1 \leq Z_B \leq 2$, equation \eqref{eq:graph-profit} gives $\Lambda \geq z^{\ell_*} / n^2$, while $\ell_* = 2m - h < 2N$ implies $\delta = z^{2N} \leq z^{\ell_* + 1}$. Using $R \leq 2^{N^2}$, $T^2 = 2^{8N^2}$, and $z = 2^{-100N^2}$, we bound the pre-rounding error in \eqref{eq:revenue-recovery} relative to the integer in \eqref{eq:integer-difference} by
\[
  \frac{2 R T^2}{\Lambda}\bigl(3n Z_B\, 2^N z^{\ell_* + 1} + Z_B \delta\bigr) \leq 4n^2 R T^2 (3n 2^N + 1)z \leq 16n^3\, 2^{10N^2} z < \frac{1}{2}.
\]
Finally, because $r$, $n$, $m$, and $N$ are bounded by polynomials in $h_0$, the integers $R, T, R\sigma_*, C$ and every power $z^{\pm k}$ for $0 \leq k \leq 500N$ have numerators and denominators of bit length $O(N^3)$. The finite sums and $N$-fold powers defining $\kappa_0(w), \kappa_1(w), \rho(w), \Lambda$, and $\omega$ at $w \in \{w_-, w_+\}$ therefore have bit length polynomial in $h_0$. Appendix~\ref{app:bridge} supplies one common binary-grid exponent $\beta_g = O(N^3 + \log K)$ constructing $\widetilde F_{w_-}$ and $\widetilde F_{w_+}$ in polynomial time. Because the oracle answers have polynomial bit length by Section~\ref{sec:model-def}, evaluating \eqref{eq:rescaled-revenue} and \eqref{eq:revenue-recovery} takes deterministic polynomial time. \qed

\section{Proofs for Section~\ref{sec:mechanism}}\label{app:mechanism}

Section~\ref{app:mech-pointwise} proves Proposition~\ref{prop:mech-pointwise} by combining local equal-capacity menu replacement with atom bounds on permutation averages. Section~\ref{app:poly-readout} proves Lemma~\ref{lem:four-ties} and Proposition~\ref{prop:poly-readout}, and Section~\ref{app:stopping-diff} proves Lemmas~\ref{lem:measure} and~\ref{lem:stopping-diff}.

\subsection{Proof of Proposition~\ref{prop:mech-pointwise}}\label{app:mech-pointwise}

For each $S \in \mathcal F$, abbreviate $p_S = n_B(S) \geq 5$ and $q_S = q_{\max}(S) \leq 4$. We first prove by induction on $|S|$ that
\begin{equation}\label{eq:share-band}
  \frac{p_S - 1}{p_S(p_S + q_S - 1)} \leq W(S) \leq \frac{p_S + 2}{p_S(p_S + q_S + 2)}.
\end{equation}
When $q_S = 0$, including at $S = \varnothing$, all loads vanish and both bounds in \eqref{eq:share-band} equal $1/p_S = W(S)$. When $q_S \geq 1$, deleting any $i \in S$ gives $p_{S - i} = p_S + 1$ and $q_{S - i} \in \{q_S - 1, q_S\}$, so applying \eqref{eq:share-band} at $S - i$ yields
\begin{equation}\label{eq:child-share-band}
  \frac{p_S}{p_S + q_S} \leq (p_S + 1)W(S - i) \leq \frac{p_S + 3}{p_S + q_S + 2}.
\end{equation}
Because $p_S \geq 5$ and $q_S \leq 4$ imply $p_S \geq q_S$ and $p_S + 5 \geq 2q_S$, cross-multiplying in \eqref{eq:child-share-band} gives $1/(p_S + q_S + 2) \leq W(S - i) \leq 1/(p_S + q_S - 1)$. A list of size $q_S$ gives $\max_j L^j(S) \geq q_S/(p_S + q_S + 2)$, while every list has at most $q_S$ members and gives $\max_j L^j(S) \leq q_S/(p_S + q_S - 1)$. Substituting both bounds into $W(S) = (1 - \max_j L^j(S))/p_S$ proves \eqref{eq:share-band}, in particular $0 < W(S) \leq 1/p_S$. Moreover, when $q_S \geq 1$, comparing any list of size $q_S$ against any list of size at most $q_S - 1$ via \eqref{eq:child-share-band} gives
\[
  \frac{q_S p_S}{p_S + q_S} > \frac{(q_S - 1)(p_S + 3)}{p_S + q_S + 2} \quad \Longleftrightarrow \quad p_S(p_S + 3) > 3q_S(q_S - 1),
\]
which holds because $p_S(p_S + 3) \geq 40 > 36 \geq 3q_S(q_S - 1)$. Thus every item in $J(S)$ has $|A_j(S)| = q_S$.

Now form the feasible record table $(\symbfit{y}(\cdot), \eta(\cdot))$ from $\mathcal Y$ via \eqref{eq:record-average}, whose objective \eqref{eq:record-objective} is at least $Z_B(\mathcal V^*(w) - \delta)$. Fix $S \in \mathcal F$, set $e_0 = \max_{i \in S} e(S - i)$ with $e_0 = 0$ at $S = \varnothing$, and set $D_j(S) = \sum_{i \in A_j(S)} y_j(S - i)$ and $Y = (1 - \max_j D_j(S))/p_S$. By \eqref{eq:menu} and \eqref{eq:record-supply}, $D_j(S)$ is the selective demand on item $j$ at $S$ and $0 \leq Y \leq 1/p_S$. By \eqref{eq:tied-loads} at each $S - i \in \mathcal F$, we have $|D_j(S) - L^j(S)| \leq 4e_0$, which yields
\begin{equation}\label{eq:replacement-share}
  |Y - W(S)| \leq \frac{4e_0}{p_S} \leq e_0.
\end{equation}
Modify the record table by replacing the menu at $S$ with $(Y\symbf{1}, rY)$ and replacing the menu at every direct extension $S' = S + (i, L)$ with $i \notin S$ and $|L| \geq r$ by $(\symbf{0}, 0)$. Both replacements satisfy \eqref{eq:region}, and supply \eqref{eq:record-supply} holds at $S$ by definition of $Y$. At each direct extension $S'$, bundle buyers receive zero, while buyer $i$ faces $(Y\symbf{1}, rY)$ at $S$ and receives at most $Y \leq 1/p_S$ on item $j$. Meanwhile, each $k \in S$ faces the unchanged menu at $S' - k$, which has $p_S$ bundle buyers and therefore satisfies $y_j(S' - k) \leq 1/p_S$ by \eqref{eq:record-supply}. Because only the at most four buyers in $A_j(S)$ among $k \in S$ report item $j$ high, total allocation on item $j$ at $S'$ is at most $5/p_S \leq 1$. At all other records, zeroing $S'$ can only decrease selective allocations, so the modified record table is feasible.

This modification changes \eqref{eq:record-objective} at $S$ by $\mu(S)p_S[Y - \Pi(S)]$ and loses at most $\mu(S') (p_S - 1)$ at each direct extension $S'$, whose total weight is $\mu(S)p_S \xi$ by \eqref{eq:extension-weight}. By Lemma~\ref{lem:records}, the net gain cannot exceed $Z_B \delta$. Using \eqref{eq:replacement-share}, $\mu(S)/Z_B = Z_B^{p_S - 1} z^{\ell(S)} \geq z^N$, $\delta = z^{2N}$, and $\xi \leq 2^m z^r$ yields
\begin{equation}\label{eq:replacement-gain}
  W(S) - \Pi(S) \leq e_0 + (p_S - 1)\xi + \frac{Z_B \delta}{p_S \mu(S)} \leq e_0 + R_0, \qquad R_0 = (n + 1)2^m z.
\end{equation}
Substituting $E(S) \leq n e_0$ and \eqref{eq:replacement-gain} into \eqref{eq:tied-loads} gives $e(S) \leq 6mn(e_0 + R_0)$, and $\bar y(S) - \Pi(S) \leq [\bar y(S) - W(S)] + [W(S) - \Pi(S)] \leq e(S) + e_0 + R_0$. Setting $a = 8mn \leq 2^m$ and inducting on $j = |S| < n$ from $e_0 = 0$ gives
\begin{equation}\label{eq:local-stability}
  \max\bigl\{e(S),\; \bar y(S) - \Pi(S),\; \max_{k \in [m]} |y_k(S) - W(S)|\bigr\} \leq R_0 \sum_{\ell=1}^{j + 1} a^\ell \leq 2 a^n R_0 \leq 2^{-96N}.
\end{equation}
In any individual menu $(\symbfit{y}, \eta)$ of $\mathcal Y$, Lemma~\ref{lem:decomp} and \eqref{eq:gap} give $\max_j |y_j - \bar y| \leq d + E_y \leq 2m(\bar y - \Pi)$, while \eqref{eq:menu} and \eqref{eq:score} express its all-high payment as
\begin{equation}\label{eq:high-payment}
  s^{\mathcal Y}(\varnothing) = mb\bar y - \Delta\eta = s^1_0 \bar y + \frac{\Delta}{\alpha}(\bar y - \Pi).
\end{equation}
Let $\symbfit{v}$ be any base profile with $S(\symbfit{v}) = S$ in which every buyer $k \notin S$ reports all-high. Under the conditional law $(\lambda, \widetilde{\symbfit{v}}) \mid S$ in \eqref{eq:record-average}, the atom $(\lambda = \mathrm{id}, \widetilde{\symbfit{v}} = \symbfit{v})$ has probability $1/(n!\, Z_B^{p_S}) \geq 1/(2n!)$ because $Z_B^n \leq Z^n \leq 2$. Because $\bar y - \Pi$ is linear and nonnegative, its conditional mean is $\bar y(S) - \Pi(S) \leq 2^{-96N}$ for an unrecorded buyer by \eqref{eq:record-average} and $\bar y(S - i) - \Pi(S - i) \leq 2^{-96N}$ for $i \in S$ by \eqref{eq:selective-average}. Every buyer's menu at $\symbfit{v}$ therefore satisfies $\bar y_i(\symbfit{v}_{-i}) - \Pi(\mathcal Y_i(\symbfit{v}_{-i})) \leq 2n!\, 2^{-96N} = \gamma_0$. For $j \in J(S)$, the \hyperlink{conditional-total-allocation}{conditional allocation identity} in Appendix~\ref{app:stability} and supply exhaustion under $W$ give
\[
  \mathbb E_{\lambda,\, \widetilde{\symbfit{v}} \mid S}\left[1 - \sum_{a=1}^n x^{\mathcal Y}_{aj}(\lambda\widetilde{\symbfit{v}})\right] = 1 - p_S y_j(S) - \sum_{i \in A_j(S)} y_j(S - i) \leq n\, 2^{-96N},
\]
where the inequality uses \eqref{eq:local-stability}. Because unused supply is nonnegative at every base profile, unused supply in $\mathcal Y$ at $\symbfit{v}$ is at most $2n!\, n\, 2^{-96N} = n\gamma_0$.

For the second bound in \eqref{eq:mechanism-payment}, fix an all-high buyer $i \notin S$ at $\symbfit{v}$. Under $(\lambda, \widetilde{\symbfit{v}}) \mid S$, buyer $i$'s own report does not enter $(\lambda\widetilde{\symbfit{v}})_{-\lambda i}$, and with probability $Z_B^{-(p_S - 1)}$ all other $p_S - 1$ unrecorded buyers also draw all-high so that $(\lambda\widetilde{\symbfit{v}})_{-\lambda i} = (\lambda\symbfit{v})_{-\lambda i}$. Since $0 \leq Y_{\lambda i} \leq 1$ and $\mathbb E_{\lambda, \widetilde{\symbfit{v}} \mid S}[Y_{\lambda i}((\lambda\widetilde{\symbfit{v}})_{-\lambda i})] = \bar y(S)$, conditioning shifts that mean by at most $1 - Z_B^{-(p_S - 1)} \leq Z_B^n - 1 \leq 2^N z$, and \eqref{eq:local-stability} bounds $|\mathbb E_\lambda[Y_{\lambda i}((\lambda\symbfit{v})_{-\lambda i})] - W(S)|$ by $2^{-96N} + 2^N z$. Finally, combining $\max_j |y_{ij}(\symbfit{v}_{-i}) - Y_i(\symbfit{v}_{-i})| \leq 2m\gamma_0$, unused supply $\leq n\gamma_0$, and \eqref{eq:high-payment} with \eqref{eq:bridge-point} bounds the remaining errors in \eqref{eq:mechanism-allocation} and \eqref{eq:mechanism-payment} by $2m\gamma_0 + \delta$, $n(\gamma_0 + \delta)$, and $(\Delta\gamma_0 / \alpha + \delta)/s^1_0$. Since $n!, m, n \leq 2^N$, $\Delta < 1 \leq \alpha$, $s^1_0 \geq m$, and $\delta = z^{2N}$, all four bounds are strictly below $2^{-92N} = \varepsilon$. \qed

\subsection{Proofs of Lemma~\ref{lem:four-ties} and Proposition~\ref{prop:poly-readout}}\label{app:poly-readout}

\smallskip
\noindent \textbf{Proof of Lemma~\ref{lem:four-ties}.} By Section~\ref{sec:set-family}, the three-version construction uses at most $162(n^2 - 1) \leq m - 2$ paired items, leaves unused lists empty, and gives every version more than $2m/3 > r$ low items. In a temporary profile, the two buyers sharing a role use distinct versions $v \neq v'$ and match disjoint sets of maps $\ell$. Every item therefore retains at most $|C| \leq 4$ selective high reporters while five all-high buyers remain, and switching any subset of selective buyers to all-high preserves \eqref{eq:sparse-lists}. When at most one buyer occupies each active role in $S_0 \subseteq \mathcal A$, some map $\ell$ on each $C \in \mathcal C$ matches all active versions on $C \cap S_0$. Because $W > 0$ by Proposition~\ref{prop:mech-pointwise}, that full match dominates any partial match, proving \eqref{eq:role-share} by induction on $|S_0|$.

Returning to buyer-labeled records $S$ obtained from standard or temporary profiles, we prove by induction on $|S|$ that any two four-buyer high-reporter lists $A$ and $A'$ at $S$ have equal load. The claim is immediate when $A = A'$. If $A \cap A' = \varnothing$, deleting any $i \in A$ leaves $A'$ of size $4$ at $S - i$. At $S - i$, Proposition~\ref{prop:mech-pointwise} places a maximum-load item on a four-buyer list, and the induction hypothesis gives $A'$ that same maximum load, so \eqref{eq:common-share} yields
\[
  \sum_{i \in A} W(S - i) = \frac{4 - \sum_{i \in A}\sum_{k \in A'} W(S - i - k)}{p_S + 1},
\]
which is symmetric in $A$ and $A'$. Finally, because the four-role groups in $\mathcal C$ are disjoint and $|C| \leq 3$ otherwise, two distinct intersecting four-buyer lists $A$ and $A'$ must come from the same four-role group in a temporary profile. They share three members $\{u_2, u_3, u_4\}$ and differ only between the two buyers $k$ and $i$ holding the duplicated role. Their load difference reduces to $W(S - k) - W(S - i)$, and because both $S - k$ and $S - i$ leave at most one buyer per role with the identical active role set, \eqref{eq:role-share} gives $W(S - k) = W(S - i)$. Whenever $q_{\max}(S) = 4$, Proposition~\ref{prop:mech-pointwise} places at least one four-buyer list in $J(S)$, so every four-buyer list belongs to $J(S)$. \qed

\smallskip
\noindent \textbf{Proof of Proposition~\ref{prop:poly-readout}.} Keep the oracle-selected mechanism $M$ and its table $\mathcal Y$ fixed. In the temporary profile with group member $k$ at version $v$ and designated buyer $i$ at version $v' \neq v$, let $Q$ sum the buyer-specific shares of the other three group members and five all-high buyers. On the item matching $v$ in Table~\ref{tab:version-swap}, buyer $k$ reports high facing buyer $i$'s version $v'$, so the share approximation in \eqref{eq:mechanism-allocation} sums to $Q + Y_{i, k}(v')$. On the item matching $v'$, buyer $i$ reports high facing buyer $k$'s version $v$, giving total $Q + Y_{k, i}(v)$. Each sum differs from $M$'s total allocation on its item by at most $n\varepsilon$. Because Lemma~\ref{lem:four-ties} places both items in $J(S)$, equation \eqref{eq:mechanism-allocation} places both actual totals in $[1 - \varepsilon, 1]$, so $|Y_{k, i}(v) - Y_{i, k}(v')| \leq (2n + 1)\varepsilon = \varepsilon_1$. Applying this bound along the three steps of \eqref{eq:role-cycle} gives $|Y_{k, i}(0) - Y_{i, k}(0)| \leq 3\varepsilon_1$ without querying any temporary profile.

View each buyer permutation $\lambda$ as assigning buyer labels to the $4g + 5$ roles in $\mathcal A$, the designated all-high position, and the five other all-high positions. Fixing the ordered $5$-tuple of labels on $\{\mathsf a_1, \mathsf a_2, \mathsf c_1, \mathsf c_2, \mathsf c_3\}$ and the unordered $5$-element set of labels on the five non-designated all-high positions partitions all $n!$ permutations into $(n)_5 \binom{n - 5}{5} \leq n^{10}$ classes of size $5!\,(4g + 1)!$ each. Permuting the five non-designated all-high positions leaves the profile and designated buyer unchanged. Any rearrangement of the $4g$ group positions and the designated position decomposes into at most $4g < n$ transpositions, each realized by at most three exchanges with the designated position via \eqref{eq:role-cycle}. Thus the designated share varies by at most $9n\varepsilon_1$ within each class.

Pick one representative per class by filling the $4g + 1$ free positions in increasing label order. Query the designated buyer's item-$1$ allocation with tolerance $5!/(4n!)$, or query her payment with tolerance $5! s^1_0 / (4H n!)$ and multiply by $H / s^1_0$, and average the answers into $\widehat W$. Combining the oracle tolerance, \eqref{eq:mechanism-allocation} or \eqref{eq:mechanism-payment}, the within-class variation $9n\varepsilon_1$, and the permutation-average error $\varepsilon$ in \eqref{eq:mechanism-payment} gives
\[
  \bigl|\widehat W - W(\mathcal A)\bigr| \leq \frac{5!}{4n!} + 2\varepsilon + 9n\varepsilon_1 = \frac{5!}{4n!} + \bigl[2 + 9n(2n + 1)\bigr]2^{-92N} < \frac{5!}{2n!},
\]
since $n! \leq 2^N$ and $2 + 9n(2n + 1) \leq 30n^2 \leq 30 \cdot 2^{2N}$. Multiplying by $n!/5!$ leaves error strictly below $1/2$, proving \eqref{eq:integer-recovery}. \qed

\subsection{Proofs of Lemmas~\ref{lem:measure} and~\ref{lem:stopping-diff}}\label{app:stopping-diff}

\smallskip
\noindent \textbf{Proof of Lemma~\ref{lem:measure}.} Each perfect matching of $G_D$ uniquely specifies the two removed roles in every vertex group, and each of the $g - k$ non-vertex groups independently offers $\binom{4}{2} = 6$ two-role choices, so $|\Omega| = 6^{g - k}\mathrm{PM}(G_D)$. By construction, every $I^* \in \Omega$ contains two roles per four-role group, excludes $\mathsf a_1$ and $\mathsf a_2$, and contains one role from each added three-role list. Specifically, it selects $d_u$ in the first row of Table~\ref{tab:triples} and the matched edge role in $Z_u$ in the second row; for $u \to v$, setting $b_{uv} = \symbf{1}_{\{z_{uv} \in I^*\}}$ gives $b_{uv} = b_{vu}$ and selects $b_{uv} + (1 - b_{vu}) = 1$ role. At a stopping prefix $I$ with $|I| = 2g + t$, Section~\ref{sec:cancellation} showed that $t = 0$ implies $I \in \Omega$. Because every set in $\Omega$ has size $2g$, $I$ itself is the unique member of $\Omega$ containing $I$ when $t = 0$, whereas no member of $\Omega$ contains $I$ when $t \geq 1$. Since $|I| \geq 2g > g$ at stopping, \eqref{eq:compatible-removals} gives $\nu(I) = \symbf{1}_{\{t = 0\}}$.

Before stopping, fix any longest remaining list $C \mathbin{\backslash} I$ and any $I^* \in \Omega$ containing $I$. If $|I| < g$, then $C \mathbin{\backslash} I$ is an untouched four-role group, so $|(C \mathbin{\backslash} I) \cap I^*| = 2$ and each of those two choices contributes weight $2^{g - |I| - 1}$, summing to $2^{g - |I|}$. If $|I| \geq g$, then $C \mathbin{\backslash} I$ has size $3$ and is either a four-role group that has already lost one element of $I^*$ or an intact three-role list, so in both cases $|(C \mathbin{\backslash} I) \cap I^*| = 1$ with weight $1$. Summing over all $I^* \in \Omega$ containing $I$ proves \eqref{eq:list-conservation}. \qed

\smallskip
\noindent \textbf{Proof of Lemma~\ref{lem:stopping-diff}.} Once all remaining lists have size at most $2$, all singletons remain present and further removals take induced subgraphs of $(K_{x'} \sqcup K_{y'}) \vee K_{a'}$, where we allow $x' = 0$ or $y' = 0$. A single role has value $(n)_1 - 1 = n - 1$, two nonadjacent roles have value $(n)_2 - (n - 1) = (n - 1)^2 = B_2$, and two adjacent roles have value $(n)_2 - 2(n - 1) = B_2 - (n - 1)$, matching \eqref{eq:clique-transform} at $j = 2$. Whenever $j = x' + y' + a' \geq 3$, the graph has at least one edge, so Proposition~\ref{prop:mech-pointwise} restricts the maximum in \eqref{eq:role-recursion} to edges $uv$. Write $\psi_u$ and $\psi_v$ for the values after deleting $u$ or $v$. Substituting \eqref{eq:clique-transform} into $(n)_j - P(S - u) - P(S - v)$ gives $B_j - (-2)^{j - 2}(n - 1)(\psi_u + \psi_v)/2$, so minimizing over edges maximizes $(\psi_u + \psi_v)/2$ for even $j$ and minimizes it for odd $j$. Exchanging the two cliques gives $\psi_{a'}(x', y') = \psi_{a'}(y', x')$, while base values in $\{0, 1\}$ and edge averaging keep $0 \leq \psi_{a'} \leq 1$. Moreover, $\psi_{a'}(0, y') = 1$ because the graph is complete, and $\psi_0(x', y') = 0$ whenever $x', y' \geq 1$ because deleting either endpoint of any edge keeps both cliques nonempty.

We prove by induction on $x' + y'$ that for $x' \leq y'$,
\begin{equation}\label{eq:clique-formulas}
  \begin{aligned}
  \psi_1(x', y') &= 2^{-x' - \symbf{1}_{\{x' < y',\, x' + y'\ \mathrm{even}\}}} && \text{for } x' \geq 1, \\
  \psi_2(x', y') &= 2^{-x' + \symbf{1}_{\{x' + y'\ \mathrm{even}\}}} && \text{for } x' \geq 2.
  \end{aligned}
\end{equation}
For $a' = 1$, we have $j = x' + y' + 1$, so we minimize when $x' + y'$ is even and maximize when $x' + y'$ is odd. Write $p_X = \psi_1(x' - 1, y')$ and $p_Y = \psi_1(x', y' - 1)$: an internal $X$-edge gives $p_X$ when $x' \geq 2$, an edge from the global role to $X$ gives $p_X / 2$ because $\psi_0(x', y') = 0$, and $Y$ offers $p_Y$ for $y' \geq 2$ together with $p_Y / 2$. When $x' = y'$, symmetry gives $p_X = p_Y$, equal to $2^{1 - x'}$ by induction for $x' > 1$ and by $\psi_1(0, 1) = 1$ at $x' = 1$, giving minimum $p_X / 2 = 2^{-x'}$. When $x' < y'$ and $x' + y'$ is even, $y' \geq x' + 2$ gives $p_X = 2^{1 - x'}$ and $p_Y = 2^{-x'}$, with minimum $p_Y / 2 = 2^{-x' - 1}$. When $x' + y'$ is odd, $x' < y'$: if $x' = 1$, the global-to-$X$ edge gives $1/2 \geq p_Y$, whereas if $x' \geq 2$, we have $p_X = 2^{-x'} \geq p_Y$ and an internal $X$-edge attains the maximum $2^{-x'}$. This proves the first formula in \eqref{eq:clique-formulas}.

For $a' = 2$, we have $j = x' + y' + 2$, so we maximize when $x' + y'$ is even and minimize when $x' + y'$ is odd; write $p_U = \psi_1(x', y')$, $p_X = \psi_2(x' - 1, y')$, and $p_Y = \psi_2(x', y' - 1)$. We first check the boundary $\psi_2(1, y') \geq 1/2$ for $y' \geq 1$, with equality for even $y'$. When $y'$ is odd, maximizing over the global-to-$X$ edge gives at least $(p_U + 1)/2 > 1/2$. When $y'$ is even, $p_U = 1/2$, $p_X = 1$, and $p_Y = \psi_2(1, y' - 1) \geq 1/2$ by the odd case, so the edge between the two global roles attains the minimum $1/2$.

Now let $2 \leq x' \leq y'$, so all three parts $U, X, Y$ have internal edges and cross-edge averages lie between $\min\{p_U, p_X, p_Y\}$ and $\max\{p_U, p_X, p_Y\}$. If $x' + y'$ is odd, then $x' < y'$, $p_U = 2^{-x'}$, $p_Y = 2^{1 - x'}$, and $p_X$ equals $2^{2 - x'}$ for $x' > 2$ and is at least $1/2$ for $x' = 2$, giving minimum $2^{-x'}$. If $x' + y'$ is even, then $p_X = 2^{1 - x'}$, using $\psi_2(1, y') = 1/2$ at $x' = 2$, while $p_Y \in \{2^{-x'}, 2^{1 - x'}\}$ and $p_U \leq 2^{-x'}$, giving maximum $2^{1 - x'}$ and proving \eqref{eq:clique-formulas}.

At any stopping prefix $I$ with $|I| = 2g + t$, deducting two roles per four-role group leaves $g - 1$ group roles on $X$ and $g + 1$ on $Y$. Including $\mathsf a_1, \mathsf a_2$ and the $t$ extra removals on $X$ together with the pairing roles from Table~\ref{tab:pairing-roles} gives $(x, y, 1)$ in $\mathcal C_0$ and $(x + 1, y - 2, 2)$ in $\mathcal C_1$, where $x = g + 1 - t$ and $y = g + 3$. Because $g > 2k + 2$ and $0 \leq t \leq 2k + 2$, we have $2 \leq x < y$ and $y - 2 = g + 1 \geq 2$. Moreover, $x + y$ and $(x + 1) + (y - 2) = x + y - 1$ have opposite parities, so their two parity indicators in \eqref{eq:clique-formulas} sum to $1$, and symmetry of $\psi_2$ yields
\begin{equation}\label{eq:clique-ratio}
  \frac{\psi_2(x + 1, y - 2)}{\psi_1(x, y)} = 2^{x + 1 - \min\{x + 1,\, y - 2\}} = 2^{[1 - t]_+}.
\end{equation}
For $t \geq 1$, the ratio in \eqref{eq:clique-ratio} equals $1$ and \eqref{eq:clique-transform} gives $P_1(\mathcal A \mathbin{\backslash} I) = P_0(\mathcal A \mathbin{\backslash} I)$. At $t = 0$, $x + y = 2g + 4$ is even, $\psi_1(g + 1, g + 3) = 2^{-g - 2}$, $\psi_2(g + 2, g + 1) = 2^{-g - 1}$, and $j = 2g + 5$ is odd, so \eqref{eq:clique-transform} gives $P_1(\mathcal A \mathbin{\backslash} I) - P_0(\mathcal A \mathbin{\backslash} I) = 2^{2g + 3}(n - 1)2^{-g - 2} = (n - 1)2^{g + 1}$, proving \eqref{eq:stopping-difference}. \qed

\section{Encoding Lengths and Running Time}\label{app:complexity}

Given a $d \times d$ zero-one matrix with $d \geq 1$, Appendix~\ref{app:common-pm} constructs $a + 1$ subcubic simple graphs $D_t$ for $0 \leq t \leq a$, where $2a = 2d(4d - 1)$ and each $D_t$ has even order $h_0 = 2(a + t) \leq 4a$. For each graph $D = D_t$, Lemma~\ref{lem:reciprocal-encoding} and Appendix~\ref{app:prime-encoding} construct $r$, $\sigma_*$, and $C$ in deterministic polynomial time with $r$ bounded by a polynomial in $h_0$. Hence $n$ and $m$ in \eqref{eq:dimensions} are polynomial in $d$ and are written in unary in polynomial time. Appendix~\ref{app:prime-encoding} bounds the bit lengths of $w_-, w_+$ and the market parameters at $w_\pm$ polynomially in $h_0$, and Appendix~\ref{app:bridge} provides one common binary-grid exponent $\beta_g = O(N^3 + \log K)$. For every fixed $K \geq 3$, the $K$ support points and probabilities of $\widetilde F_{w_-}$ and $\widetilde F_{w_+}$ together with the revenue tolerance $\omega = z^{500N}$ therefore have bit length polynomial in $d$ and are constructed in polynomial time.

For the allocation and payment reductions on $(\widetilde F_{w_-}, n, m)$, Lemma~\ref{lem:deg3} constructs $G_D$ on $k = h_0(2h_0 - 1)$ vertices in polynomial time. Each family $\mathcal C_0$ and $\mathcal C_1$ has fewer than $n^2$ lists, and each list uses at most $162$ item positions in Section~\ref{sec:set-family}. Each class representative profile specifies $N$ support indices in $[K]$, and enumerating the $(n)_5 \binom{n - 5}{5} \leq n^{10}$ class representatives in Appendix~\ref{app:poly-readout} produces at most $2n^{10}$ queries per graph $D_t$. The queried tolerances are
\[
  e_x = \frac{5!}{4n!}, \qquad e_s = \frac{5! s^1_0}{4H n!}.
\]
Because $\log_2(n!) \leq n\log_2 n$, $H = z^{-200N}$, and $s^1_0 = m + (m - r)\Delta$, both $e_x$ and $e_s$ have bit length polynomial in $d$, and all queries depend only on the input matrix.

By Section~\ref{sec:model-def}, every approximate oracle answer in Theorem~\ref{thm:main} has bit length polynomial in its query length and hence polynomial in $d$. In the revenue reduction, Appendix~\ref{app:prime-encoding} verifies that \eqref{eq:rescaled-revenue} and \eqref{eq:revenue-recovery} compute $\mathrm{PM}(\overline{D_t})$ in polynomial time. In the allocation and payment reductions, multiplying the denominators of the at most $n^{10}$ answers for a family gives a common denominator of bit length at most the sum of their bit lengths. Exact rational averaging and nearest-integer rounding in \eqref{eq:integer-recovery} therefore run in polynomial time without evaluating recursion \eqref{eq:role-recursion} over subsets of $\mathcal A$. For each family, $0 < W(\mathcal A) \leq 1$ gives $0 < P(\mathcal A) = (n!/5!)W(\mathcal A) \leq n!/5!$, and the denominator $(n - 1)2^{2g + 1} 6^{g - k}$ in \eqref{eq:matching-recovery} uses $O(g + \log n)$ bits. Dividing in \eqref{eq:matching-recovery} therefore recovers $\mathrm{PM}(\overline{D_t})$ in polynomial time, and Appendix~\ref{app:common-pm} interpolates the permanent from $\{\mathrm{PM}(\overline{D_t})\}_{t=0}^a$ in deterministic polynomial time.

\end{appendices}
\end{document}